\documentclass[aps,prl,reprint,10pt,amsmath,amssymb,superscriptaddress,longbibliography,floatfix]{revtex4-2}
\usepackage{graphicx,booktabs,amsthm,needspace}
\usepackage{dsfont}
\usepackage[hidelinks]{hyperref}
\newtheorem{theorem}{Theorem}

\newcommand{\F}{\mathbb{F}_2}
\newcommand{\FF}{\mathbb{F}}
\newcommand{\ket}[1]{|#1\rangle}
\newcommand{\bra}[1]{\langle#1|}

\newcommand{\rmGHZ}{\mathrm{GHZ}}

\newcommand{\one}{\boldsymbol{1}}
\newcommand{\id}{I}
\newcommand{\E}{\mathbb{E}}

\DeclareMathOperator{\Tr}{Tr}

\DeclareMathOperator{\supp}{supp}
\newtheorem{proposition}{Proposition}
\newtheorem{lemma}{Lemma}
\newtheorem{corollary}{Corollary}

\newcommand{\indic}{\mathbf{1}}
\newcommand{\rmCZ}{\mathrm{CZ}}
\newcommand{\R}{\mathbb{R}}

\newcommand{\rmi}{\mathrm{i}}
\newcommand{\rme}{\mathrm{e}}

\newcommand{\braket}[1]{\langle #1\rangle}
\newcommand{\lsp}{\mkern 2mu}
\newcommand{\abs}[1]{\left\lvert #1\right\rvert}
\newcommand{\norms}[1]{\left\lVert #1\right\rVert}

\newcommand{\aref}[1]{Appendix~\ref{#1}}

\newcommand{\coref}[1]{Corollary~\ref{#1}}

\newcommand{\eref}[1]{Eq.~\textup{(\ref{#1})}}
\newcommand{\Eref}[1]{Equation~\textup{(\ref{#1})}}
\newcommand{\eqsref}[2]{Eqs.~\textup{(\ref{#1})} and \textup{(\ref{#2})}}

\newcommand{\fref}[1]{Fig.~\ref{#1}}

\newcommand{\lref}[1]{Lemma~\ref{#1}}
\newcommand{\lsref}[2]{Lemmas~\ref{#1} and \ref{#2}}
\newcommand{\pref}[1]{Proposition~\ref{#1}}

\newcommand{\sref}[1]{Sec.~\ref{#1}}

\newcommand{\srange}[2]{Secs.~\ref{#1}--\ref{#2}}
\newcommand{\tref}[1]{Table~\ref{#1}}

\newcommand{\thref}[1]{Theorem~\ref{#1}}
\newcommand{\thsref}[2]{Theorems~\ref{#1} and \ref{#2}}

\newcommand{\Tref}[1]{Table~\ref{#1}}
\DeclareMathOperator{\wt}{wt}
\DeclareMathOperator{\diag}{diag}

\DeclareMathOperator{\Bin}{Bin}

\usepackage{mathtools,mleftright}
\usepackage{xcolor}
\mleftright
\usepackage{tabularx}

\newcommand{\caA}{\mathcal{A}}

\newcommand{\caL}{\mathcal{L}}

\newcommand{\caT}{\mathcal{T}}

\newcommand{\sfT}{\mathsf{T}}
\newcommand{\caK}{\mathcal{K}}
\newcommand{\caN}{\mathcal{N}}
\newcommand{\rmK}{\mathrm{K}}
\newcommand{\caW}{\mathcal{W}}
\DeclareMathOperator{\poly}{poly}

\newcommand{\setappendixequation}[1]{\setcounter{equation}{0}\renewcommand{\theequation}{#1\arabic{equation}}\renewcommand{\theHequation}{#1\arabic{equation}}}
\providecommand{\caO}{\mathcal{O}}

\begin{document}
\title{Optimal Verification of Graph States with Minimal Measurement Settings}
\author{Chaoxu Li}
\thanks{These authors contributed equally to this work.}
\affiliation{School of Physical Science and Technology, ShanghaiTech University, Shanghai 201210, China}

\author{Yiwen Wu}
\thanks{These authors contributed equally to this work.}
\affiliation{State Key Laboratory of Surface Physics, Department of Physics, and Center for Field Theory and Particle Physics, Fudan University, Shanghai 200433, China}
\affiliation{Institute for Nanoelectronic Devices and Quantum Computing, Fudan University, Shanghai 200433, China}
\affiliation{Shanghai Research Center for Quantum Sciences, Shanghai 201315, China}

\author{Zihao Li}
\affiliation{QICI Quantum Information and Computation Initiative, School of Computing and Data Science, The University of Hong Kong, Pokfulam Road, Hong Kong, China}

\author{Huangjun Zhu}
\email{zhuhuangjun@fudan.edu.cn}
\affiliation{State Key Laboratory of Surface Physics, Department of Physics, and Center for Field Theory and Particle Physics, Fudan University, Shanghai 200433, China}
\affiliation{Institute for Nanoelectronic Devices and Quantum Computing, Fudan University, Shanghai 200433, China}
\affiliation{Shanghai Research Center for Quantum Sciences, Shanghai 201315, China}
\affiliation{Hefei National Laboratory, Hefei 230088, China}

\date{\today}
\begin{abstract}
Efficient verification of graph states is crucial for quantum computation and networks. Two key figures of merit in verification are the number of copies and the number of measurement settings. The former scales inversely with the spectral gap, which cannot exceed $2/3$ for entangled graph states under separable measurements. We show that nonadaptive Pauli measurements attain this bound for every entangled graph state, and the bound $1/2$ with only $X$ and $Z$ measurements. This resolves two conjectures. At the maximum gap $2/3$, the minimum number of Pauli settings for entangled $n$-qubit graph states ranges from three to \mbox{$2^{n-1}+1$}. Up to local Clifford transformations, the extremes are attained precisely by self-dual Calderbank--Shor--Steane states on the nonisolated qubits and Greenberger--Horne--Zeilinger states. For typical graph states, the minimum scales as $\sqrt n$ with a sharp coefficient. Sacrificing a small fixed amount of gap, however, reduces the worst-case setting cost from exponential to linear. We also give polynomial-time algorithms for constructing linear-setting protocols, attaining the maximum gap for typical graph states and gap at least $1/3$ for all graph states.
\end{abstract}

\maketitle

\emph{Introduction}---Graph states are central to the study of multipartite entanglement and provide resources for measurement-based quantum computation, quantum error correction, and quantum networks~\cite{Hein,Raussendorf}. Many applications require preparing a prescribed graph state faithfully. As the number of qubits grows, full state tomography rapidly becomes impractical. This motivates certification methods tailored to a known target~\cite{EisertReview,KlieschRoth,MorrisReview,Review}, including direct fidelity estimation~\cite{FlammiaLiu,daSilva} as well as entanglement detection and fidelity bounding with few measurement settings~\cite{TothGuhne,GuhneToolbox}. Recent work addresses certification of typical and arbitrary pure states with local or few-qubit measurements~\cite{HuangPreskill,GuptaFewMeasurements,LiUniversalVerification,ColadangeloTwoBases}, and localizable properties with constant sample complexity~\cite{DuLocalizable}.

In quantum state verification, we know the intended state and ask whether a device prepares it with high fidelity~\cite{Hayashi2006,Pallister,ZhuHayashiAdvPRL,ZhuHayashiAdvPRA,MorrisReview,Review}. Instead of reconstructing the state, we perform a randomly chosen test on each copy. The target always passes, so a run with no failures indicates high fidelity. The spectral gap $\nu$ is the smallest rejection probability for states orthogonal to the target. To rule out an infidelity of at least $\varepsilon$ at a given significance level, the number of copies scales as $1/(\nu\varepsilon)$~\cite{Pallister,Review}. Determining the maximum gap under local measurements, however, is often nontrivial for multipartite targets. Known optima include Greenberger--Horne--Zeilinger (GHZ) states~\cite{GHZ}, antisymmetric basis states~\cite{PhasedDicke}, and stabilizer states on up to seven qubits~\cite{Dangniam}. For entangled graph states, the gap is at most $2/3$ under separable measurements and $1/2$ under fixed $X,Z$ measurements~\cite{MES,WuHDE,Dangniam}. Dangniam \emph{et al.} conjectured that nonadaptive Pauli measurements attain both bounds~\cite{Dangniam}.

Besides the number of copies, the number of distinct measurement settings is a key figure of merit in verification, both in theory~\cite{LiMinimalSettings} and in experiments~\cite{SaggioExp,ZhangExp,JiangExp}. For graph-state certification~\cite{HayashiMorimae,TakeuchiMorimae,ZhuHayashiAdvPRA,MarkhamKrause,UnnikrishnanMarkham,LiRobust,KalevCert,ZhuHayashi,XuTwoColor}, two standard approaches illustrate the tradeoff between copy and setting costs. Testing a uniformly chosen nonidentity stabilizer gives a gap slightly above $1/2$ but involves exponentially many stabilizer tests~\cite{Pallister}. A proper $k$-coloring needs only $k$ settings but gives gap $1/k$~\cite{HayashiMorimae,ZhuHayashi}. Neither approach guarantees a size-independent gap with polynomially many settings on every graph.

Here, we clarify the copy and setting complexities of graph-state verification. In particular, we prove both conjectures of Ref.~\cite{Dangniam}: nonadaptive Pauli measurements attain the maximum spectral gap for every entangled graph state, with or without the restriction to $X$ and $Z$ measurements. The optimal copy cost is thus universal, whereas the setting cost at the maximum gap $2/3$ depends strongly on the target. Up to local Clifford (LC) transformations, it ranges from three settings for self-dual Calderbank--Shor--Steane (CSS) states~\cite{CalderbankShor,Steane} on the nonisolated qubits to \mbox{$2^{n-1}+1$} for GHZ states. For typical graph states, it scales as $\sqrt n$ with a sharp leading coefficient. A small fixed gap deficit, however, reduces the worst-case setting cost from exponential to linear. We also give efficient algorithms for constructing optimal or near-optimal protocols with linearly many settings. Detailed proofs are given in the End Matter and the Supplemental Material (SM), which includes Refs.~\cite{Cunningham,DanielsenParker,Ascoli,HayashiGeometric,isotropic,Schrijver,tower,encoder,Code74}.

\emph{Verification model}---Given a pure target $\ket\Psi$, the source supplies independent copies of an unknown state $\rho$. For each copy, we select a binary test, indexed by $\mu$, with probability $p_\mu$. Its pass probability is $\Tr(\Pi_\mu\rho)$, where the test operator satisfies $0\le\Pi_\mu\le I$ and $\Pi_\mu\ket\Psi=\ket\Psi$, so the target always passes. The verification operator and its spectral gap are
\begin{equation}
 \Omega\coloneqq\sum_\mu p_\mu \Pi_\mu,\quad \nu\coloneqq1-\lambda_2(\Omega),
 \label{eq:verification}
\end{equation}
where $\lambda_2(\Omega)$ is the second largest eigenvalue of $\Omega$, i.e., the largest acceptance probability on states orthogonal to $\ket\Psi$. If the fidelity $\bra\Psi\rho\ket\Psi$ is at most $1-\varepsilon$ ($0<\varepsilon<1$), all $N$ independent tests pass with probability at most $(1-\nu\varepsilon)^N$. For $\nu>0$, to make this probability no greater than a significance level $0<\delta<1$, choose
\begin{equation}
 N=\left\lceil\frac{\ln\delta}{\ln(1-\nu\varepsilon)}\right\rceil\approx\frac{\ln(1/\delta)}{\nu\varepsilon}.
 \label{eq:copies}
\end{equation}
If all tests pass, the low-fidelity hypothesis is rejected at significance level $\delta$.

For graph states, the stabilizer formalism makes such tests explicit. Consider a simple graph $G$ on $n$ vertices. Its graph state $\ket G$ is the unique joint $+1$ eigenstate of the stabilizer generators $K_i\coloneqq X_i\prod_{j\sim i}Z_j$, where $j\sim i$ means that vertices $j$ and $i$ are adjacent and $X,Y,Z$ are the Pauli operators. The stabilizers are $K^x\coloneqq\prod_{i=1}^n K_i^{x_i}$ for $x\in\F^n$, where $\F$ is the binary field.

We focus on nonadaptive Pauli measurements: a Pauli measurement setting $\mu\in\{X,Y,Z\}^n$ specifies the local basis at each qubit before any outcomes are observed. In the fixed-$X/Z$ model, only $X$ and $Z$ measurements are allowed. A setting can determine the eigenvalues of several stabilizers simultaneously. A stabilizer is compatible with a setting if each local factor is either the identity or the measured Pauli operator, up to sign. For example, measuring $X$ on odd sites and $Z$ on even sites of an open chain determines the eigenvalues of all stabilizer generators at odd sites. The canonical test~\cite{Dangniam} accepts precisely when every compatible stabilizer has the predicted eigenvalue $+1$. Write $\caK_\mu\subseteq\F^n$ for the subspace of labels $x$ of compatible stabilizers. A canonical protocol is a probability distribution over canonical tests; its setting count is the number of distinct settings with positive probability. Replacing a general test by the canonical test for the same setting cannot decrease the spectral gap (\aref{app:readout}).

All canonical test projectors are diagonal in the graph basis $\left\{Z^w\ket G\right\}_{w\in\F^n}$, where $Z^w\coloneqq\prod_iZ_i^{w_i}$. The label $w$, also called the syndrome, records the generator eigenvalues $(-1)^{w_i}$; $w=0$ labels the target. The eigenvalue of $K^x$ is $(-1)^{w\cdot x}$, so for a canonical protocol the spectral gap is
\begin{equation}
 \nu=1-\max_{0\ne w\in\F^n}\sum_{\mu:\,w\in\caK_\mu^\perp}p_\mu,
 \label{eq:syndrome}
\end{equation}
where $\perp$ denotes the binary orthogonal complement. Since grouping tests by setting at the prescribed frequencies does not weaken the copy guarantee (SM \sref{sm:sec:model}), we count distinct Pauli measurement settings rather than individual stabilizer tests.

\emph{Maximum spectral gap}---For an edgeless graph state, measuring $X$ on all qubits gives gap one. To bound the achievable gap for an entangled graph state, we allow separable verification operators, i.e., positive sums of tensor products of local positive operators.

\begin{theorem}\label{thm:ordinary}
For every graph with an edge, the maximum spectral gap over separable verification operators is
\begin{equation}
 \nu_{\max}=\frac23 .
 \label{eq:gaps}
\end{equation}
Nonadaptive Pauli measurements attain this bound. If only $X$ and $Z$ measurements are allowed, the maximum is $1/2$.
\end{theorem}

Across the cut separating a nonisolated vertex from the rest, the graph state is maximally entangled with Schmidt rank two. The bound for separable measurements on such a state gives $\nu\le2/3$~\cite{MES,WuHDE,Dangniam}, which also covers adaptive local strategies. The bound $1/2$ for fixed $X,Z$ measurements was obtained in Ref.~\cite{Dangniam}. Each error $X_i$, $Y_i$, or $Z_i$ on a nonisolated qubit maps $\ket G$ to an orthogonal state. It escapes every setting that measures the same Pauli operator on this qubit. An optimal Pauli measurement protocol must therefore measure each nonisolated qubit along each of the three Pauli axes with probability $1/3$.

The conditional construction in \aref{app:gap} attains both bounds. Thus, adaptive local measurements cannot improve on nonadaptive Pauli measurements, even if arbitrary local bases are allowed. Since LC transformations permute the Pauli bases and every pure qubit stabilizer state is LC equivalent to a graph state~\cite{VanDenNestLC}, the maximum gap $2/3$ extends to all entangled pure qubit stabilizer states.

\begin{figure}[!tbp]
\centering
\includegraphics[width=0.85\columnwidth]{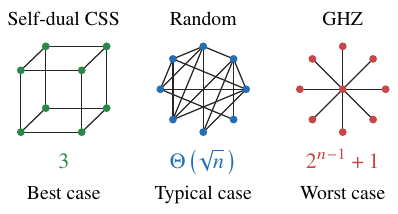}
\caption{Minimum setting counts at the maximum gap $2/3$ for entangled $n$-qubit graph states. Up to LC transformations, self-dual CSS states on the nonisolated qubits, random graphs, and GHZ states illustrate the best, typical, and worst cases, respectively (\thsref{thm:worst}{thm:square}).}
\label{fig:scales}
\end{figure}

\emph{Worst-case setting complexity}---For $0<\nu\le2/3$, denote by $s(G,\nu)$ the minimum number of Pauli measurement settings attaining gap at least $\nu$, and write $s(G)\coloneqq s(G,2/3)$. For edgeless graphs, $s(G)=1$. Both $s(G,\nu)$ and $s(G)$ are LC invariant, and \fref{fig:scales} illustrates their contrasting scales across graph families. Two features govern these scales: how many independent stabilizer eigenvalues one setting determines, and how evenly the settings must reject all errors. The lower extreme involves CSS states, whose stabilizer group is generated by products of $X$ operators and products of $Z$ operators, up to signs. The binary vectors marking the nonidentity sites of the pure-$X$ and pure-$Z$ stabilizers form two codes that are orthogonal complements of each other. For a self-dual CSS state, the two codes coincide.

\begin{theorem}\label{thm:worst}
For every $n$-vertex graph with an edge,
\begin{equation}
 3\le s(G)\le 2^{n-1}+1.
 \label{eq:worst}
\end{equation}
Equality in the upper bound holds precisely for the $n$-qubit GHZ LC class. Equality in the lower bound holds precisely when the graph state on the nonisolated vertices is LC equivalent to a self-dual CSS state.
\end{theorem}

\begin{figure}[!tbp]
\centering
\includegraphics[width=0.85\columnwidth]{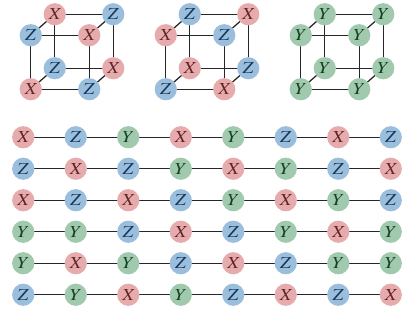}
\caption{Optimal verification protocols for two eight-qubit graph states. Top: the cube, which is equivalent to a self-dual CSS state under local Hadamards. Its three settings, namely the two $X/Z$ checkerboards and all-$Y$, attain the minimum possible setting count. Bottom: a six-setting protocol for the open chain. Each drawing or row represents an equally weighted setting; any two cube settings or any three chain settings jointly determine the eigenvalues of all eight stabilizer generators (\aref{app:readout}).}
\label{fig:protocols}
\end{figure}

For $n=2$, both bounds equal three; the Bell pair can be regarded as both a GHZ state and a self-dual CSS state. The lower bound in \eref{eq:worst} follows from local axis balance: every nonisolated qubit must be measured along all three axes. For a self-dual CSS state, the global settings all-$X$, all-$Y$, and all-$Z$ each determine the eigenvalues of $n/2$ independent stabilizers. Any two of them determine all eigenvalues, so three equally weighted settings attain gap $2/3$ (\aref{app:css}). For a connected bipartite graph with an edge, let $B$ be the binary matrix of edges between its two color classes. Three settings suffice if and only if $B$ is square and $BB^{\sf T}=\mathds{1}$ over $\F$ (\pref{pro:cssfour}). The eight-qubit cube satisfies this criterion and becomes the CSS state of the extended Hamming code under local Hadamards on one color class (\fref{fig:protocols}). More generally, every self-dual binary code, such as the extended Golay code on 24 qubits, yields an optimal three-setting protocol.

At the opposite extreme, the GHZ state $\ket{\rmGHZ_n}=\left(\ket0^{\otimes n}+\ket1^{\otimes n}\right)/\sqrt{2}$ can be verified with gap $1/2$ using only all-$X$ and all-$Z$. Attaining the maximum gap $2/3$, however, requires all-$Z$ together with all $2^{n-1}$ transverse settings, which measure each qubit in $X$ or $Y$ with an even number of $Y$'s~\cite{GHZ}. Each transverse setting tests only one global parity. At gap $2/3$, the all-$Z$ setting must have probability $1/3$, and the transverse settings must share the remaining probability uniformly (\aref{app:ghz}). For the universal upper bound and its equality condition, see SM \sref{sm:sec:worst}.

Optimality can be costly even for two-colorable graphs. The star, open chain, and cube are all two-colorable; the star belongs to the GHZ LC class. Two settings thus suffice for gap $1/2$. Raising the gap to $2/3$ saves one quarter of the asymptotic copy cost but requires exponentially many settings for GHZ states. By contrast, six settings suffice for the eight-qubit chain (\fref{fig:protocols}), as the spanning criterion in \aref{app:readout} confirms. The chromatic number alone thus does not capture the cost of optimal verification. Cluster states on larger chains and lattices are investigated in a companion paper~\cite{Cluster}.

\emph{Relaxing the gap}---Does exponential worst-case setting complexity persist at suboptimal gaps? For a gap deficit $\gamma\coloneqq2/3-\nu$ with $0\le\gamma<2/3$, denote by $S(n,\gamma)$ the maximum of \mbox{$s(G,2/3-\gamma)$} over all $n$-vertex graphs.

\begin{theorem}\label{thm:threshold}
For $n\ge2$ and $0<\gamma<2/3$,
\begin{equation}
 S(n,\gamma)\le\min\left\{2^{n-1}+1,\left\lceil\frac{n}{3\gamma^2}\right\rceil\right\}.
 \label{eq:threshold}
\end{equation}
If $0<\gamma<1/6$, then $S(n,\gamma)\ge n+1$ and
\begin{equation}
 \log_2 S(n,\gamma)=\min\left\{n,2\log_2\gamma^{-1}\right\}+\caO(\log n).
 \label{eq:thresholdrate}
\end{equation}
If $0\le\gamma<2/\left[3\left(3\times2^{n-1}-2\right)\right]$, then \mbox{$S(n,\gamma)=2^{n-1}+1$}, attained only by the $n$-qubit GHZ LC class.
\end{theorem}

\begin{figure}[!tbp]
\centering
\includegraphics[width=0.85\columnwidth]{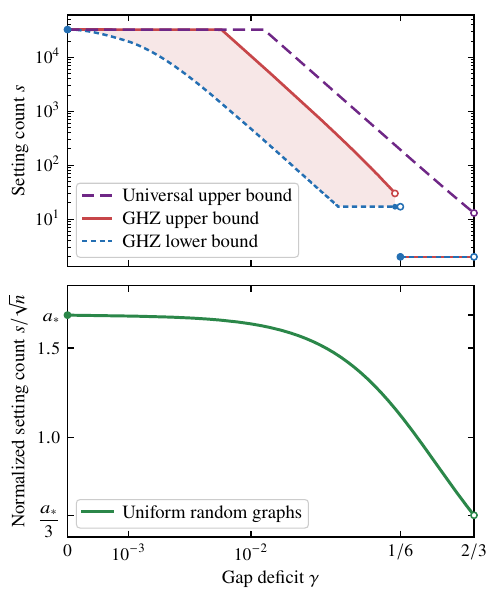}
\caption{Gap--setting tradeoff as a function of the gap deficit $\gamma=2/3-\nu$. Upper panel: GHZ setting bounds (shaded) and the universal upper bound at $n=16$ (\thref{thm:threshold}; SM \pref{sm:pro:ghzdeficit}); the GHZ minimum drops to two at $\gamma=1/6$. Lower panel: limiting normalized minimum setting count $s(G,2/3-\gamma)/\sqrt n\to a_*/(1+3\gamma)$ for uniform random graphs, where $a_*=3/\sqrt{2\log_2 3}$ (\thref{thm:square}). Open endpoints indicate one-sided limits rather than included points.}
\label{fig:deficit}
\end{figure}

We obtain the second upper bound in \eref{eq:threshold} by sampling settings according to an optimal protocol (SM \sref{sm:sec:threshold}). Setting $\gamma=1/6$, for instance, shows that every graph state admits a protocol with gap at least $1/2$ and at most $12n$ settings. The lower bounds in \thref{thm:threshold}, including the exact small-deficit threshold, follow from the GHZ tradeoff (\aref{app:ghz}). They require a gap above $1/2$, since two settings suffice for GHZ states at gap $1/2$. Exponential worst-case setting cost thus persists only for exponentially small $\gamma$. Reducing the gap from $2/3$ to $3/5$, for example, increases the asymptotic copy cost by a factor of $10/9$ but reduces the setting count from exponential to linear (\fref{fig:deficit}, upper panel).

\emph{Typical graph states}---Let $G(n,1/2)$ denote the random graph in which each possible edge on $n$ labeled vertices is present independently with probability $1/2$.

\begin{theorem}\label{thm:square}
Let $G\sim G(n,1/2)$. For every fixed tolerance $\tau>0$, with probability at least $1-C_\tau\exp(-c_\tau n)$ for constants $C_\tau,c_\tau>0$,
\begin{equation}
 \left|\frac{(1-\nu)s(G,\nu)}{\sqrt{n}}-\frac{1}{\sqrt{2\log_2 3}}\right|\le\tau\quad\forall\,0<\nu\le\frac23 .
 \label{eq:square}
\end{equation}
\end{theorem}

In particular, $s(G)/\sqrt{n}$ converges in probability to $a_*\coloneqq3/\sqrt{2\log_2 3}\approx1.685$. The $\sqrt n$ scaling reflects how few independent stabilizers a single setting can test. This number is at most $[1+o(1)]\sqrt{2n\log_2 3}$ with high probability (SM \lref{sm:thm:typicalmaxrank}). Settings with total probability above $1-\nu$, however, must jointly determine all $n$ eigenvalues; otherwise, some orthogonal graph-basis state passes all of them. This yields the lower bound $(1-\nu)s(G,\nu)\gtrsim\sqrt{n/(2\log_2 3)}$ in \eref{eq:square} (SM \lref{sm:lem:ranksetting}). To establish a matching upper bound, we construct blocks of equally weighted settings with balanced local axes, each testing nearly the maximum number of independent stabilizers. We then bound their joint acceptance on every nonzero syndrome (SM \sref{sm:sec:typical}).

By \eref{eq:square}, for typical graph states, attaining the maximum gap $2/3$ asymptotically requires three times as many settings as merely attaining a positive gap. At a fixed gap deficit $0\le\gamma<2/3$, the normalized minimum setting count converges in probability to $a_*/(1+3\gamma)$ (\fref{fig:deficit}, lower panel). Equivalently, given a setting budget $s\sim a\sqrt{n}$ with $a>0$, the maximum gap converges in probability to
\begin{equation}
 \nu_\infty(a)\coloneqq\max\left\{0,\min\left\{\frac23,1-\frac{a_*}{3a}\right\}\right\}.
 \label{eq:budgetlimit}
\end{equation}
For $a<a_*/3$, with probability tending to one, no positive gap is attainable.

\emph{Construction of optimal and near-optimal protocols}---Practical applications call for optimal or near-optimal protocols that can also be constructed efficiently. \Tref{tab:algorithms} compares known and new protocols, including their classical construction cost.

\begin{table}[!tbp]
\caption{Verification protocols for $n$-qubit graph states with $n\ge2$ (Det.: deterministic; Rand.: randomized). Gaps are lower bounds. Here, $a_*=3/\sqrt{2\log_2 3}$, $\poly(n)$ is a polynomial factor, and $\gamma,\xi>0$ are fixed deficits below gaps $2/3$ and $1/2$, respectively. Times are bit complexities for constructing the settings and their exact probabilities, except $\dagger$ (per draw). For randomized algorithms, times are expected values. Row 2 assumes a given proper coloring. Bounds on the number of settings for random graphs hold with high probability. Dashes indicate existence without an efficiency guarantee. The bound $12n$ is thus established constructively at gap $1/3$ and by an existence argument at gap $1/2$.}
\label{tab:algorithms}
\centering
\setlength{\tabcolsep}{3.6pt}
\renewcommand{\arraystretch}{1.04}
\begin{tabular}{@{}lcccl@{}}
\toprule
Graph & Gap $\nu$ & Settings & Type & Time \\
\midrule
Any~\cite{Pallister} & $>1/2$ & $\le2^n-1$ & Det. & $2^n\poly(n)$ \\
$k$-colored~\cite{ZhuHayashi} & $1/k$ & $k$ & Det. & $\poly(n)$ \\
\midrule
Any & $2/3$ & $\le2^{n-1}+1$ & Det. & $3^{\caO(n)}$ \\
Any & $2/3$ & $\le3^{n-1}$ & Det. & $3^{n-1}\poly(n)$ \\
Any & $2/3$ & implicit & Rand. & $(3/2)^n\poly(n)^\dagger$ \\
$G(n,1/2)$ & $2/3$ & $2n+o(n)$ & Rand. & $\poly(n)$ \\
Any & $1/3$ & $\le12n$ & Det. & $\poly(n)$ \\
Any & $1/2-\xi$ & $\caO_\xi(n)$ & Det. & $\poly(n)$ \\
\midrule
$G(n,1/2)$ & $2/3$ & $\sim a_*\sqrt{n}$ & -- & -- \\
Any & $1/2$ & $\le12n$ & -- & -- \\
Any & $2/3-\gamma$ & $\caO_\gamma(n)$ & -- & -- \\
\bottomrule
\end{tabular}
\end{table}

\begin{proposition}\label{pro:exactsynthesis}
For every $n$-vertex graph ($n\ge2$), a randomized algorithm draws settings exactly from an optimal protocol, using polynomial space and expected $(3/2)^n\poly(n)$ bit operations per draw. For $G\sim G(n,1/2)$, the expected bit complexity per draw is polynomial.
\end{proposition}

Each draw outputs a setting with exactly its probability in an optimal protocol, without listing the protocol. This cost is far below that of optimizing directly over all $3^n$ settings. Alternatively, all settings and their exact probabilities can be listed deterministically in $3^{n-1}\poly(n)$ bit operations (SM \sref{sm:sec:exactsampler}). Neither approach guarantees a short list of distinct settings, the goal of the next proposition.

\begin{proposition}\label{pro:typicalsampler}
For $G\sim G(n,1/2)$ ($n\ge2$), a randomized polynomial-time algorithm constructs an optimal protocol with at most $2n+\lceil25n/\log_2 n\rceil$ settings, with failure probability at most $\exp(-cn^{3/4})$ for some constant $c>0$ and sufficiently large $n$.
\end{proposition}

Unlike the exact sampler, this algorithm may fail with small probability over the graph and its internal randomness (SM \sref{sm:sec:algorithms}).

\begin{proposition}\label{pro:prlgrouped}
For every $n$-vertex graph ($n\ge2$), a deterministic polynomial-time algorithm constructs a protocol with gap at least $1/3$ and at most $12n$ settings. For any fixed $0<\xi<1/2$, another such algorithm constructs a protocol with gap at least $1/2-\xi$ and $\caO_\xi(n)$ settings.
\end{proposition}

We construct the protocols in \pref{pro:prlgrouped} from classical error-correcting codes. A test of $K^x$ rejects the graph-basis state with syndrome $w$ exactly when \mbox{$w\cdot x=1$}. The outcomes of a list of such tests thus encode $w$ in a binary linear code. For equally weighted tests, the gap is at least the relative minimum distance of this code, the smallest fraction of nonzero entries in a nonzero codeword. Using explicit codes whose nonzero codewords all have relative weight near $1/2$~\cite{TaShma}, we obtain $\caO\left(n/\xi^{2+o(1)}\right)$ settings for gap at least $1/2-\xi$ as $\xi\to0$. For gap $1/3$, we group compatible stabilizers into joint tests and encode them with algebraic-geometric codes. This yields the $12n$ bound (SM \sref{alg:sec:arbitrary}).

\emph{Discussion}---We have shown that nonadaptive Pauli measurements attain the maximum spectral gap $2/3$ for every entangled graph state. The optimal copy cost at fixed significance and infidelity is thus independent of the target. By contrast, the setting cost at this gap ranges from three to \mbox{$2^{n-1}+1$} and is about $3\sqrt{n/(2\log_2 3)}$ for typical graph states. A small fixed gap deficit reduces the worst-case setting cost from exponential to linear at a modest increase in the copy cost. Our efficient constructions use linearly many settings and achieve the maximum gap for typical graph states and gap at least $1/3$ for all graph states. The maximum-gap result also extends to stabilizer states with prime local dimensions (SM \thref{thm:quditgap}).

Our verification protocols are well suited to photonic, trapped-ion, superconducting, and neutral-atom experiments because they require only nonadaptive single-qubit Pauli measurements. Copies can also be grouped by setting at the prescribed frequencies. Gap relaxation offers a route to scalable verification, while the three-setting cube and six-setting chain in \fref{fig:protocols} provide concrete copy-optimal benchmarks. Two problems remain open: efficient construction of optimal protocols with order $\sqrt n$ settings for typical graph states, and of linear-setting protocols with a fixed gap above $1/2$ for all graph states.

\emph{Acknowledgments}---This work is supported by the Shanghai Science and Technology Innovation Action Plan (Grant No.\ 24LZ1400200), the National Natural Science Foundation of China (Grant No.\ 92576101), the Quantum Science and Technology--National Science and Technology Major Project (Grant No.\ 2024ZD0300101), and the National Key Research and Development Program of China (Grant No.\ 2022YFA1404204). Z.L. is supported by the National Natural Science Foundation of China (NSFC)/Research Grants Council (RGC) Joint Research Scheme via Project N\_HKU7107/24.

\emph{AI Use Disclosure}---During the preparation of this work, the authors used several large language models (primarily ChatGPT and Gemini) to assist with proofs and manuscript drafting.

\let\originaladdcontentsline\addcontentsline
\renewcommand{\addcontentsline}[3]{}

\section*{End Matter}
\let\addcontentsline\originaladdcontentsline

\makeatletter\phantomsection\def\@currentlabel{A}\label{app:gap}\makeatother
\emph{Appendix A: Proof of \thref{thm:ordinary}}\setappendixequation{A}---The upper bounds are known~\cite{MES,WuHDE,Dangniam}; here we prove attainability.

\begin{proof}[Proof of \thref{thm:ordinary}]
We proceed by induction on the number of qubits. For Pauli measurements along all three axes, we allow arbitrary pure stabilizer states. For fixed $X,Z$ measurements, we allow stabilizer states with real amplitudes in the computational basis. Write $m=3$ or $2$ for the number of allowed axes. A one-qubit stabilizer state can be tested with gap one in its eigenbasis, which is allowed in either model. A qubit whose one-qubit marginal is pure, called a product site, can be tested separately in its eigenbasis. A syndrome that is nonzero on such a qubit is then rejected with certainty, and the protocol on the remaining qubits handles all other nonzero syndromes. It thus suffices to consider a qubit with a maximally mixed marginal, called a maximally mixed site. Measuring a local Pauli operator $P$ on this qubit leaves a conditional state on the remaining qubits, called a child state. Here, $P\in\{X,Y,Z\}$, or $P\in\{X,Z\}$ in the real model. By induction, each child state admits a canonical protocol with gap at least $1-1/m$. The child settings can be chosen independently of the outcome: only the signs of the conditional stabilizers change, which affects neither their unsigned labels nor the gap.

\emph{Binary representation.} The label $(u,v)\in\F^{2n}$ represents the Pauli operator $\bigotimes_i X^{u_i}Z^{v_i}$ up to phase. The symplectic pairing $[(u,v),(u',v')]=u\cdot v'+v\cdot u'$ gives the commutation bit. For a graph state with binary adjacency matrix $A$, the stabilizer $K^x$ has label $(x,Ax)$. Each Pauli measurement axis $P\in\{X,Y,Z\}$ is represented by the binary line spanned by the label of $P$. The unsigned stabilizer group is an $n$-dimensional subspace $\caL\subseteq\F^{2n}$ with $\caL=\caL^\perp$ for this pairing; such a subspace is called Lagrangian. For a graph state, the syndrome $w$ defines the linear functional $(x,Ax)\mapsto w\cdot x$ on $\caL$. In general, a syndrome is a linear functional on $\caL$ recording sign flips of stabilizer eigenvalues. Every syndrome is induced by a Pauli error via the pairing (SM \sref{sm:sec:model}).

\emph{Conditional tests.} At a maximally mixed site, no nonidentity stabilizer is supported only there. The local projection of $\caL$ therefore has dimension two. Otherwise, a nonzero local vector symplectically orthogonal to the image would lie in $\caL^\perp=\caL$ and give a local stabilizer. For a provisional local Pauli operator $P$, the stabilizers commuting with $P$ at the chosen qubit form a subspace of dimension $n-1$. Their restriction to the remaining qubits is injective, again because there is no single-qubit stabilizer. The image is the child stabilizer group. Restricting syndromes to this subgroup has a one-dimensional kernel, spanned by the syndrome of the local error $P$. Thus, only the zero syndrome and that error syndrome restrict to zero.

\emph{Refining the local axis.} Fix a setting on the remaining qubits, and let $\caT$ be the direct sum of its local axes, with zero component at the chosen qubit. Thus, $\dim\caT=n-1$. The pairing between $\caL$ and $\caT$ has kernel $\caT\cap\caL^\perp=\caT\cap\caL$ on the $\caT$ side and therefore rank $\dim\caT-\dim(\caT\cap\caL)$. Its kernel in $\caL$ is $\caL\cap\caT^\perp$, so
\begin{equation}
 \dim(\caL\cap\caT^\perp)=1+\dim(\caL\cap\caT).
 \label{eq:refineaxis}
\end{equation}
Elements of $\caL\cap\caT^\perp$ are stabilizers compatible with the setting on the remaining qubits, with arbitrary factors at the chosen qubit. Because $\caT$ is Lagrangian on the remaining qubits, any element of $\caT^\perp$ trivial at the chosen qubit lies in $\caT$. The local projection of $\caL\cap\caT^\perp$ at the chosen qubit therefore has kernel $\caL\cap\caT$, so its image is a single axis, denoted by $Q$. In the real model, $Q$ is $X$ or $Z$, since conditioning a real state on real product eigenvectors leaves a real Pauli eigenstate.

Now draw a setting on the remaining qubits from the child protocol for $P$. The compatible child checks lift bijectively to the parent checks compatible with the provisional setting, whose factor at the chosen qubit is $I$ or $P$. Hence, the provisional parent test has exactly the acceptance probability of the child test for the restricted syndrome. If $Q\ne P$, these lifted checks act trivially at the chosen qubit, because their local factors lie along both $P$ and $Q$. Replacing $P$ by $Q$ therefore retains all of them, so this refinement cannot increase any acceptance probability.

A local Pauli error anticommuting with $P$ has a nonzero restricted syndrome. It passes the provisional test exactly when $Q\ne P$. In that case, all compatible checks act trivially at the chosen qubit; otherwise, a compatible check with local factor $P$ detects the error. Since the child protocol accepts this syndrome with probability at most $1/m$, the axis changes with probability at most $1/m$.

\emph{Balancing the axes.} Let $M_{QP}$ denote the probability that branch $P$ is refined to axis $Q$. The matrix $M$ is column stochastic, with diagonal entries at least $1-1/m$ and off-diagonal entries at most $1/m$. With $J$ the $m\times m$ all-one matrix, define
\begin{equation}
 M'\coloneqq I+\frac{J}{m}-M .
 \label{eq:balanceAppendix}
\end{equation}
The entrywise bounds make $M'$ nonnegative, and its columns sum to one. By the Perron--Frobenius theorem, $M'$ has a stationary probability vector $\pi$. Since $J\pi=\one$, the equation $M'\pi=\pi$ gives $M\pi=\one/m$. Drawing branch $P$ with probability $\pi_P$ therefore makes the refined axes uniform.

A nonzero syndrome not induced by a local error at the chosen qubit restricts to a nonzero child syndrome in every branch. Its acceptance is at most $1/m$ before refinement and cannot increase. A local error along an allowed axis passes exactly when the refined axis is that axis, which occurs with probability $1/m$. In the real model, a local $Y$ error anticommutes with every nonidentity factor along $X$ or $Z$ and is always rejected. These cases exhaust all nonzero syndromes and establish the required gap, completing the induction.
\end{proof}

\makeatletter\phantomsection\def\@currentlabel{B}\label{app:readout}\makeatother
\emph{Appendix B: Readout and outcome rules}\setappendixequation{B}---For a setting $\mu$, recall that $\caK_\mu$ is the subspace of labels of compatible stabilizers. Its dimension $r_\mu\coloneqq\dim\caK_\mu$ is the number of independent compatible stabilizers (SM \sref{sm:sec:model}). The canonical test projector is
\begin{equation}
 \Pi_\mu=2^{-r_\mu}\sum_{x\in\caK_\mu}K^x .
 \label{eq:canonical}
\end{equation}
Averaging over the compatible stabilizer subgroup projects onto its common $+1$ eigenspace. In the local measurement basis, the diagonal entries of $\ket G\bra G=2^{-n}\sum_x K^x$ receive contributions only from compatible stabilizers. They equal $2^{r_\mu-n}$ for the product-basis vectors in the range of $\Pi_\mu$ and vanish on the other product-basis vectors. Accepting the target with certainty therefore requires accepting at least these outcomes. Any such test with setting $\mu$ thus has a test operator at least $\Pi_\mu$. Hence, the canonical test minimizes every acceptance probability and cannot decrease the gap. On $Z^w\ket G$, the eigenvalue of $\Pi_\mu$ is the average of the character $(-1)^{w\cdot x}$ over $\caK_\mu$. This equals one if the character is trivial and zero otherwise, giving \eref{eq:syndrome}.

\emph{Certifying a verification protocol}---\Eref{eq:syndrome} gives an exact spanning criterion. A canonical protocol has gap at least $\nu$ if and only if every collection of settings of total weight exceeding $1-\nu$ has compatible spaces $\caK_\mu$ jointly spanning $\F^n$. Indeed, failure to span leaves a nonzero syndrome orthogonal to every space in the collection. Conversely, any syndrome accepted with probability above $1-\nu$ identifies such a collection. For $s$ equally weighted settings, it suffices to verify the joint span of all subsets of size $s-\lceil\nu s\rceil+1$. At gap $2/3$, these are pairs for the three-setting cube and triples for the six-setting chain. Small protocols are thus certified without enumerating all $2^n-1$ syndromes.

\makeatletter\phantomsection\def\@currentlabel{C}\label{app:css}\makeatother
\emph{Appendix C: Self-dual CSS graph states}\setappendixequation{C}---The pure-$X$ and pure-$Z$ stabilizers of a CSS state have binary support codes $C$ and $C^\perp$, respectively. If $C=C^\perp$, the stabilizer contains $X^x$ and $Z^x$ for every $x\in C$, with appropriate signs. Their product has only $Y$ factors on the support of $x$, so the all-$Y$ setting determines it. Any two of the all-$X$, all-$Y$, and all-$Z$ families generate the stabilizer, so equal weights give gap $2/3$ by the spanning criterion. Isolated qubits can be added by measuring them in their stabilizer bases in all three settings.

Conversely, suppose that three settings attain gap $2/3$. Restricting them to the nonisolated qubits yields a protocol with gap at least $2/3$ for the graph state on these qubits. We may therefore assume that no qubit is isolated. By axis balance, the three settings measure different axes at every qubit, each with probability $1/3$. After LC transformations, they become all-$X$, all-$Y$, and all-$Z$. Any two settings carry total weight $2/3>1/3$ and therefore jointly determine the stabilizer. Applied to all-$X$ and all-$Z$, this shows that the state is a CSS state with support codes $C$ and $C^\perp$. The two conditions involving all-$Y$ then force $C\subseteq C^\perp$ and $C^\perp\subseteq C$, i.e., self-duality (SM \sref{sm:sec:cssframes}). Self-duality is thus required only on the nonisolated qubits.

Suppose $G$ is bipartite, i.e., its vertices split into two color classes $V_1$ and $V_2$ with no edge inside either class. Applying Hadamards on $V_2$ converts the graph state to CSS form. Let $B$ be the binary matrix of edges between the two classes, called the biadjacency matrix, with rows indexed by $V_1$ and columns by $V_2$. The pure-$X$ support code is $C=\bigl\{(x,B^{\sfT}x):x\in\F^{|V_1|}\bigr\}$, and the pure-$Z$ code is $C^\perp$.

\begin{proposition}\label{pro:cssfour}
For a connected bipartite graph $G$ on at least two vertices with biadjacency matrix $B$, $s(G)=3$ if and only if $B$ is square and
\begin{equation}
 BB^{\sfT}\equiv\mathds{1}\pmod{2}.
 \label{eq:csscriterion}
\end{equation}
Moreover, no entangled graph state has $s(G)=4$.
\end{proposition}
The proof is given in SM \sref{sm:sec:cssframes}. In the original graph-state representation, the three settings are the two checkerboards, which measure $X$ on one color class and $Z$ on the other, and all-$Y$. Examples include the Bell pair, with $B=(1)$, and the cube, with $B=J+\mathds{1}$; here, the $4\times4$ all-one matrix $J$ satisfies $J^2=0$ over $\F$. The support code of the cube is the extended Hamming code of length eight.

\makeatletter\phantomsection\def\@currentlabel{D}\label{app:ghz}\makeatother
\emph{Appendix D: Exact GHZ tradeoff}\setappendixequation{D}---Write $\nu(\rmGHZ_n,s)$ for the maximum spectral gap attainable on $\ket{\rmGHZ_n}$ with at most $s$ Pauli measurement settings. By LC invariance, the same maximum gap holds for an $n$-vertex star graph state. This gap--setting tradeoff reduces directly to binary Fourier bias. For integers $d,k\ge1$, define the minimum Fourier bias by
\begin{equation}
 B_d(k)\coloneqq\min_{p:\abs{\supp(p)}\le k}\max_{0\ne u\in\F^d}\abs{\sum_{x\in\F^d}p(x)(-1)^{u\cdot x}},
 \label{eq:ghzbias}
\end{equation}
where $p$ ranges over probability distributions on $\F^d$ supported on at most $k$ points, and $\supp(p)$ is its support.

\begin{proposition}[Exact gap--setting tradeoff for GHZ]\label{pro:ghztradeoff}
For integers $n,s\ge2$,
\begin{equation}
 \nu(\rmGHZ_n,s)=\frac{2}{3+B_{n-1}(s-1)}.
 \label{eq:ghztradeoff}
\end{equation}
In particular, attaining gap $2/3$ requires \mbox{$2^{n-1}+1$} settings.
\end{proposition}
The proof and the finite-size bounds plotted in the upper panel of \fref{fig:deficit} are given in SM \sref{sm:sec:threshold}.


\onecolumngrid
\clearpage
\hypertarget{supplemental-material}{}
\begin{center}
{\large\bfseries Supplemental Material for}\\[4pt]
{\large\bfseries Optimal Verification of Graph States with Minimal Measurement Settings}\\[6pt]
Chaoxu Li, Yiwen Wu, Zihao Li, and Huangjun Zhu
\end{center}

\setcounter{section}{0}
\setcounter{subsection}{0}
\setcounter{subsubsection}{0}
\setcounter{equation}{0}
\setcounter{figure}{0}
\setcounter{table}{0}
\setcounter{theorem}{0}
\setcounter{lemma}{0}
\setcounter{proposition}{0}
\setcounter{corollary}{0}
\setcounter{conjecture}{0}
\setcounter{secnumdepth}{3}
\setcounter{tocdepth}{2}
\renewcommand{\thesection}{S\arabic{section}}
\renewcommand{\thesubsection}{\thesection.\arabic{subsection}}
\renewcommand{\thesubsubsection}{\thesubsection.\arabic{subsubsection}}
\makeatletter\def\p@subsection{}\def\p@subsubsection{}\makeatother
\renewcommand{\theequation}{S\arabic{equation}}
\renewcommand{\thefigure}{S\arabic{figure}}
\renewcommand{\thetable}{S\arabic{table}}
\renewcommand{\thetheorem}{S\arabic{theorem}}
\renewcommand{\thelemma}{S\arabic{lemma}}
\renewcommand{\theproposition}{S\arabic{proposition}}
\renewcommand{\thecorollary}{S\arabic{corollary}}
\renewcommand{\theHsection}{S\arabic{section}}
\renewcommand{\theHsubsection}{\theHsection.\arabic{subsection}}
\renewcommand{\theHsubsubsection}{\theHsubsection.\arabic{subsubsection}}
\renewcommand{\theHequation}{S\arabic{equation}}
\renewcommand{\theHfigure}{S\arabic{figure}}
\renewcommand{\theHtable}{S\arabic{table}}
\providecommand{\theHtheorem}{}
\providecommand{\theHlemma}{}
\providecommand{\theHproposition}{}
\providecommand{\theHcorollary}{}
\renewcommand{\theHtheorem}{S\arabic{theorem}}
\renewcommand{\theHlemma}{S\arabic{lemma}}
\renewcommand{\theHproposition}{S\arabic{proposition}}
\renewcommand{\theHcorollary}{S\arabic{corollary}}

\begingroup\small\tableofcontents\endgroup
\bigskip

We use the conventions of the main text. In particular, $s(G,\nu)$ is the minimum setting count at gap at least $\nu$, $s(G)\coloneqq s(G,2/3)$, and $S(n,\gamma)$ is the worst-case count at gap $2/3-\gamma$ among $n$-vertex graphs. Write $\xi\coloneqq1/2-\nu$ for the deficit below gap $1/2$. The construction failure probability $\zeta$ differs from the verification significance level $\delta$. Unless otherwise stated, we use nonadaptive Pauli measurement settings that allow all three axes $X,Y,Z$. We do not require equal acceptance probabilities for all states orthogonal to the target. In asymptotic probability estimates, $\exp[-\Omega(f(n))]$ denotes an upper bound of the form $\exp[-cf(n)]$ for some constant $c>0$ and sufficiently large $n$.

We describe canonical tests and their coding interpretation in \sref{sm:sec:model}, extend the maximum-gap result to qudits in \sref{sm:sec:lift}, prove the setting bounds in \srange{sm:sec:worst}{sm:sec:typical}, and construct protocols in \srange{sm:sec:exactsampler}{alg:sec:arbitrary}.

\section{Verification framework and classical codes}\label{sm:sec:model}
\subsection{Pauli settings and canonical projectors}

Let $G=(V,E)$ be a finite simple graph on $n\ge1$ vertices, indexed by $[n]=\{1,\ldots,n\}$. Write $A$ for its binary adjacency matrix and $j\sim i$ for adjacency. Let $X,Y,Z$ be the Pauli matrices, $I$ the Hilbert-space identity, and $\ket{+}=(\ket0+\ket1)/\sqrt{2}$. The graph state is $\ket G=\prod_{\{i,j\}\in E}\rmCZ_{ij}\ket{+}^{\otimes n}$, where $\rmCZ_{ij}$ multiplies $\ket{11}$ on the two sites by $-1$. Put $\rho_G\coloneqq\ket G\bra G$. For a subset $S\subseteq V$ write $\bar S=V\setminus S$. Write $\FF_q$ for the finite field of order $q$; in the qubit case, vector dot products and matrix arithmetic on binary labels are modulo two. Write $\mathds{1}$ for a binary identity matrix. The vector $e_i$ has a single one at site $i$, $\one$ is the all-one vector, and $\indic_E$ is the indicator of an event or set $E$. Boolean indicators are treated as $\{0,1\}$-valued integers.

The stabilizer generators are $K_i\coloneqq X_i\prod_{j\sim i}Z_j$. Write $K^x\coloneqq\prod_iK_i^{x_i}$ for $x\in\F^n$. Here $Z^w\coloneqq\prod_iZ_i^{w_i}$, and $\supp$ and $\wt$ denote support and weight, respectively. The graph-basis state $Z^w\ket G$ has syndrome $w$ and satisfies $K^xZ^w\ket G=(-1)^{w\cdot x}Z^w\ket G$. In particular,
\begin{equation}
\rho_G=2^{-n}\sum_{x\in\F^n}K^x,\quad \wt\left(K^x\right)=\abs{\supp(x)\cup\supp(Ax)} .
\label{sm:eq:stabilizer}
\end{equation}

The signs of the measured products matter. For $S=\supp(x)$, let $E(G[S])$ be the edges having both endpoints in $S$. Put $t=|S\cap\supp(Ax)|$ (necessarily even); the signed stabilizer is
\begin{equation}\label{sm:eq:physicalchecks}
 K^x=(-1)^{|E(G[S])|+t/2}\bigotimes_{i=1}^n P_{x_i,(Ax)_i},
\end{equation}
where $(P_{00},P_{10},P_{11},P_{01})=(I,X,Y,Z)$. This follows by commuting the generator factors into the order $X^xZ^{Ax}$ and using $XZ=-\rmi Y$. For a compatible stabilizer the product of observed eigenvalues on its nonidentity sites must equal the sign in \eref{sm:eq:physicalchecks}. More generally, the labels $x,w$ of a pure stabilizer state specify its stabilizer and character spaces.

For a Pauli setting (or word) $\mu\in\{X,Y,Z\}^n$, let
 $\caK_\mu\subseteq\F^n$ be the space of stabilizer labels diagonal in its local product basis. Their eigenvalues in a product outcome are the compatible parities. The canonical test requires all these parities to have their predicted eigenvalues. Its projector is $\Pi_\mu=2^{-\dim\caK_\mu}\sum_{x\in\caK_\mu}K^x$, as in \eref{eq:canonical}. The verification operator for setting probabilities $p_\mu$ and test operators $\Pi_\mu$ is $\Omega\coloneqq\sum_\mu p_\mu \Pi_\mu$; its gap is $\nu\coloneqq1-\lambda_2(\Omega)$, where $\lambda_2(\Omega)$ is the second largest eigenvalue of $\Omega$. A subgroup test checks only a chosen subspace of $\caK_\mu$ and rejects when any of its checked parities fails. In particular, the stabilizer test for $K^x$ has test operator $\left(\id+K^x\right)/2$. A decision rule may also accept probabilistically conditional on the outcomes. Its test operator is diagonal in the measurement basis. Perfect completeness requires accepting every outcome in the support of the target distribution, so its test operator is at least the canonical projector (\aref{app:readout}).

Identify unsigned Pauli labels with $(u,v)\in\F^{2n}$ (the local labels of $I,X,Y,Z$ are $(0,0),(1,0),(1,1),(0,1)$). The symplectic pairing is $[(u,v),(u',v')]\coloneqq u\cdot v'+v\cdot u'$, which is zero precisely for commuting labels. Thus the stabilizer label $x$ used in the Letter represents the Pauli label $(x,Ax)$. These labels form the $n$-dimensional subspace $\caL\coloneqq\bigl\{(x,Ax):x\in\F^n\bigr\}$, with $\caL=\caL^\perp$ for the symplectic pairing. Such a subspace is called Lagrangian. The graph-state syndrome $w$ corresponds to the functional $(x,Ax)\mapsto w\cdot x$ on $\caL$. This notation lets us express compatible checks and syndromes for conditional stabilizer states without repeatedly converting them back to graph form.

Let $r_\mu\coloneqq\dim\caK_\mu$ be the compatible rank of $\mu$, namely the number of independent compatible stabilizers, and write $r_{\max}(G)\coloneqq\max_\mu r_\mu$ for the maximum compatible rank. The canonical projector has rank $2^{n-r_\mu}$, since only the identity stabilizer has nonzero trace. In the product measurement basis, only the compatible stabilizers in \eref{sm:eq:stabilizer} contribute to the diagonal entries of $\rho_G$; their sum is $2^{r_\mu}$ on the accepted outcomes and zero otherwise, by character orthogonality. The target outcome distribution is thus uniform on $2^{n-r_\mu}$ product outcomes, and its largest outcome probability is $2^{r_{\max}(G)-n}$ after optimizing over words~\cite{Dangniam}. A product setting also defines a Lagrangian: $\caT_\mu$ is the direct sum of the lines generated by its local unsigned Pauli factors. Thus $\caK_\mu=\{x:(x,Ax)\in \caL\cap \caT_\mu\}$. For a general binary Lagrangian $\caL$, the compatible rank is likewise $\dim(\caL\cap \caT_\mu)$. A word is active at a site if a compatible stabilizer is nonidentity there, and fully active if it is active at every site.

In what follows, a stabilizer code is the common eigenspace with eigenvalue one of its code checks; a code syndrome records their sign flips as binary bits. For a general unsigned stabilizer $\caL$, a syndrome is the linear functional $w\in \caL^*$ (the binary dual space) given by $w(g)=[e,g]$, where $e$ is an unsigned Pauli error representative. All representatives of $w$ form the coset $e+\caL$, since $\caL$ is Lagrangian.

In generator coordinates the compatible label space $\caK_\mu$ of a setting $\mu$ is determined by
\begin{equation}
 \begin{cases}
 x_i=0,&\mu_i=Z,\\
 (Ax)_i=0,&\mu_i=X,\\
 x_i=(Ax)_i,&\mu_i=Y.
 \end{cases}
 \label{sm:eq:compat}
\end{equation}
The graph-basis state labeled by $w$ passes the canonical test precisely when $w\in\caK_\mu^\perp$, where $\perp$ denotes ordinary binary orthogonality in generator coordinates and symplectic orthogonality for subspaces of the physical Pauli-label space. Local Clifford (LC) operations are products of single-qubit Clifford unitaries. They permute the axes and preserve the model allowing all three Pauli axes. Local complementation (toggling edges among the neighbors of a vertex) generates graph-state LC equivalence.

Throughout, $s(G,\nu)$ is the minimum number of Pauli settings defined in the Letter. The binary entropy is $H_2(t)\coloneqq-t\log_2t-(1-t)\log_2(1-t)$, with endpoint values defined by continuity. We refer to a stabilizer operator whose eigenvalue is tested as a stabilizer check. Its parity test multiplies the relevant local outcome signs and compares the product with the predicted sign.

\thref{thm:ordinary} establishes gap $2/3$ as the maximum over separable verification operators for every graph with an edge and proves attainability with nonadaptive Pauli measurements. If only $X$ and $Z$ measurements are allowed, the maximum is $1/2$ (the upper bound also holds for adaptive tests, as explained in \sref{sm:sec:lift}); for edgeless graphs the maximum is one. For measurements allowing all three Pauli axes, at every entangled site every positive-weight setting in an optimum is active (some compatible stabilizer acts nontrivially there); otherwise the sum of the acceptance probabilities for the three single-site errors would exceed one. The three local axis marginals are exactly $1/3$. The fixed-$X/Z$ restriction uses the axes of the defining graph representation; unlike the model allowing all three Pauli axes, it need not be preserved by LC transformations.

For identically prepared independent copies in state $\rho$, the all-pass probability for a fixed schedule with integer counts $N_\mu=Np_\mu$ is $\prod_\mu[\Tr(\Pi_\mu\rho)]^{N_\mu}$. The weighted arithmetic--geometric mean inequality bounds it by $[\sum_\mu p_\mu\Tr(\Pi_\mu\rho)]^N$, the all-pass probability with independent random setting choices. Thus the copy guarantee is retained when tests with the same setting are performed consecutively at the exact prescribed frequencies.

For readout, compute a basis of $\caK_\mu$ by binary elimination. Write each corresponding stabilizer as $K^x=\sigma_x\bigotimes_iP_i$ with $\sigma_x=\pm1$ and $P_i\in\{I,\mu_i\}$ (SM \eref{sm:eq:physicalchecks}). Accept precisely when the local outcomes $o_i=\pm1$ obey $\prod_{i:P_i\ne I}o_i=\sigma_x$ for every basis vector.

\subsection{Classical codes and block distance}\label{app:codes}
The parities measured in a verification protocol define a classical error-correcting code. For a list of $s$ settings $\mu_1,\ldots,\mu_s$ with positive gap, for each $i$ let $\Gamma_{\mu_i}$ be a binary matrix whose rows form a basis of $\caK_{\mu_i}$. It has $r_{\mu_i}$ rows and $n$ columns. The map $w\mapsto(\Gamma_{\mu_1}w,\ldots,\Gamma_{\mu_s}w)$ is injective by the spanning criterion in \aref{app:readout} and encodes the graph-basis label $w$ in a binary linear code with blocks of $r_{\mu_i}$ bits. For equally weighted settings the verification gap is its minimum relative block distance (the number of nonzero blocks divided by $s$), not its relative bit distance. For such lists, the spanning criterion gives $n\le r_{\max}(G)[s-\lceil\nu s\rceil+1]$. This is the block version of the Singleton bound. The equally weighted asymptotically minimum lists in \thref{thm:square} saturate it in probability: $n/[s r_{\max}(G)]\to1-\nu$ at any fixed positive gap.

\section{Attaining the maximum spectral gaps}\label{sm:sec:lift}
\subsection{Conditional protocols and prime-power extension}
For prime local dimension $q$, a pure stabilizer state on $n$ qudits has an unsigned stabilizer represented by an $n$-dimensional Lagrangian subspace of $\FF_q^{2n}$. The $q+1$ local Pauli eigenbases correspond to the lines of $\FF_q^2$.

\begin{theorem}\label{thm:quditgap}
Every entangled pure stabilizer state of prime local dimension $q$ has maximum gap $q/(q+1)$ over separable verification operators, attained with the $q+1$ local Pauli bases. Every fully product stabilizer state has maximum gap one. For pure real qubit stabilizer states using only $X,Z$, the corresponding maxima are $1/2$ and one.
\end{theorem}

The proof also covers prime-power $q$ if the unsigned stabilizer is an $n$-dimensional Lagrangian subspace over $\FF_q$.

\begin{lemma}[Lifting conditional protocols]\label{lem:refinement}
In either measurement model above, including the prime-power extension, let $m$ be the number of local axes. At a site with a maximally mixed reduced state, canonical protocols of gap at least $1-1/m$ for each conditional target obtained by measuring along an allowed axis can be lifted to a protocol of that gap, preserving or increasing each setting's compatible rank.
\end{lemma}

\begin{proof}[Proof of \lref{lem:refinement}]
The conditional-test and refinement arguments in \aref{app:gap} establish the qubit cases. Refinement retains all lifted child checks, which remain independent, so the compatible rank cannot decrease. For prime or prime-power local dimension $q$, use spaces over $\FF_q$ and axes given by lines of $\FF_q^2$. The conditional stabilizer is again obtained by restricting the subgroup of dimension $n-1$ whose local label lies on $P$, with zero kernel on deletion at a maximally mixed site. Here a full local line means the commuting family of all $q$ Pauli labels on that line. The field trace pairing for additive characters ensures that an error transverse to the provisional line $P$ induces a nontrivial character on $P$. The kernel of syndrome restriction consists precisely of local errors on $P$, by nondegeneracy of this pairing. The rank argument in \eref{eq:refineaxis} is unchanged, so changing $P$ to the line $Q$ preserves all child checks. The balancing step uses the column-stochastic matrix $M'$ in \eref{eq:balanceAppendix} and its stationary probability vector $\pi$ to give uniform refined axes. Any error on a local line passes only the setting with that line, while any syndrome without a local representative has a nonzero child syndrome in every branch. The same proof thus gives gap at least $1-1/m$ for $m=q+1$.
\end{proof}

\begin{proof}[Proof of \thref{thm:quditgap}]
Let $m$ be the number of allowed bases.

\textit{Upper bound and product sites.} A one-site marginal is obtained by retaining only the stabilizers supported on that site in the stabilizer expansion of the target projector. In the field-linear model their unsigned labels are either zero or a full local line. In the first case the marginal is $I/q$; in the second it is a rank-one Pauli eigenprojector. Thus a nonpure one-site marginal is maximally mixed. Across the cut separating a maximally mixed site from the rest, the Schmidt rank is $q$. Compress a separable verification operator onto the tensor product of the two Schmidt supports. It has eigenvalue one on the target; in a positive weighted sum of normalized product-state projectors, each squared target overlap is at most $1/q$, so the sum of the weights, namely the trace, is at least $q$. Its target eigenvalue is one, so its largest eigenvalue orthogonal to the target is at least $(q-1)/\left(q^2-1\right)=1/(q+1)$. Only separability across this cut is needed. For fixed $X,Z$, consider the two states orthogonal to the target obtained by applying $X$ and $Z$ to a maximally mixed site. Even for an adaptive test, the effect for each accepting sequence of outcomes commutes with the first measured Pauli at that site (or both if it is unmeasured). Its contribution to acceptance on at least one of the two error states equals its contribution on the target. Summing the accepting effects, the error-state acceptances sum to at least one, so the gap is at most $1/2$. Product sites can be verified separately in their eigenbases, detecting every nonzero local syndrome with certainty.

Induct on the number of sites. The single-site case uses its eigenbasis; product sites of a larger target can be treated separately. At a maximally mixed site the conditional targets belong to the same measurement model on fewer sites, and hence admit protocols of gap at least $1-1/m$ by induction. \lref{lem:refinement} lifts them without losing the gap. This proves the theorem and its prime-power extension.
\end{proof}

\section{Worst-case setting complexity of optimal verification protocols}\label{sm:sec:worst}
To prove \thref{thm:worst}, we join protocols across rank-one splits and compress their support using a normalized trace bound. The reduced split tree separates prime bags from GHZ bags; the trace estimate for large prime bags follows inductively from their children after measuring one site. Split-prime graphs on five to eight vertices supply the finite starting cases, and prescribed axis pairs for graphs of orders five and six handle their attachments to GHZ bags. For trees of GHZ bags alone, a small-subtree estimate suffices. The final support bound and CSS equality condition then give \thref{thm:worst}.

\subsection{Joining and compressing verification protocols}\label{sm:sec:structurealgo}

\paragraph{Rank-one splits.}
In split decomposition~\cite{Cunningham}, a split partitions a connected graph into sets $A,B$ of size at least two with a binary cross-adjacency matrix of rank one. Its cross-edges form $A_*\times B_*$ for some nonempty $A_*,B_*$. A connected graph with no split is split-prime. Form smaller graphs $G_A$ and $G_B$ by adding one marker to each induced side and connecting it to $A_*$ or $B_*$. Append a Hadamard to the axis on one of the markers when matching the two, so $X$ is matched with $Z$ and $Y$ with $Y$ up to sign. An exact protocol on the original graph consists of drawing a uniform marker axis, sampling settings independently from optimal protocols on the two factors conditional on the matched axes, discarding the markers and applying the canonical test.

To verify the joining rule, encode one qubit on each side by $E_A\ket s=Z_{A_*}^s\ket{G[A]}$ for $s\in\{0,1\}$, where $Z_{A_*}$ is the product of $Z$ operators on $A_*$. Define $E_B$ analogously. Each image is a two-dimensional stabilizer code. Expanding the cross-edge controlled phases in the two binary parities on $A_*$ and $B_*$ gives the state $(E_A\otimes E_B H)\ket{\Phi^+}$, where $\ket{\Phi^+}=(\ket{00}+\ket{11})/\sqrt{2}$. Each marker state is the corresponding encoded Bell pair. The stabilizer characters of the joined state are specified by the syndromes of the two side codes and two independent bits of the logical Bell syndrome. The former record sign flips of the encoder checks, and the latter record the logical Bell parities. Optimality implies a uniform marker marginal and that each positive-weight setting checks a parity on the marker. For a fixed code syndrome on each side, write $a_P^h,t_P^h$ for the conditional acceptance probabilities of the two factor tests given their matched marker axes and Bell syndrome bit $h\in\F$ in axis $P\in\{X,Y,Z\}$. Because every factor word is active on the marker, at most one value of this bit can pass all its compatible checks, so $a_P^0+a_P^1\le1$ and $t_P^0+t_P^1\le1$. On a zero code syndrome, the corresponding pair is $(1,0)$. Otherwise the side optimum and the uniform marker distribution give $\sum_Pa_P^{c_P}\le1$ and the analogous inequality for $t$, for every allowed Bell bit vector $c$. These vectors are the four even triples: the signed Bell stabilizer checks satisfy the product relation between the three axes.

Write $b=(b_X,b_Y,b_Z)$ for the global Bell syndrome, also an even triple in matched axes. The checks on a side with identity at the marker must pass, and a check with a nonidentity marker factor fixes the one remaining Bell bit on that side. Combining matched marker checks cancels their marker factors and imposes the sum of the two side bits equal to $b_P$ (in $\F$). If the joined canonical test passes, these constraints all pass. Conditional independence of the two side settings thus bounds the global acceptance by $(1/3)\sum_{P,h}a_P^h t_P^{b_P+h}$. We now bound this quantity from above.

If both code syndromes are zero and $b\ne0$, at most one bit of $b$ is zero, so the sum before the factor $1/3$ is at most one. If only one code syndrome is nonzero, the other side fixes $h$ (or $b_P+h$) to zero, reducing the sum to the side inequality for the even triple $b$. If both are nonzero, either six-entry array $v=a,t$ has sum at most two (sum the four even-triple inequalities), and any two entries sum to at most one (by activity at the same axis, or an even-triple inequality at distinct axes). Writing $m=\max_i v_i$, one obtains $\norms{v}^2\le2m\le1$ if $m\le1/2$, and $\norms{v}^2\le m^2+(1-m)(2-m)\le1$ otherwise. Thus Cauchy--Schwarz gives $\sum_{P,h}a_P^h t_P^{b_P+h}\le1$, proving optimality of the joined protocol.

The reduced split tree is obtained by recursively separating rank-one cuts into marked factors. Terminate when the connected factors are split-prime (no rank-one cut with both sides of order at least two) or have order two or three, which are LC-equivalent to GHZ. Merge adjacent GHZ factors if their repetition axes match at a link: joining their two repetition encoders is a larger repetition encoder. Thus on any remaining GHZ--GHZ link the repetition axes are distinct under the matching. The marked factors are called bags; their orders include both physical and marker vertices. A cut has cross-adjacency rank $r$ exactly when the Schmidt rank of the graph state is $2^r$: the dimension of the stabilizer supported on a side $S$ is $|S|-r$, by the equations $x_{\bar S}=0$, $A[\bar S,S]x_S=0$. Partial tracing the stabilizer expansion leaves the normalized projector of this supported subgroup, which has rank $2^r$.

\begin{proposition}[Trace and support compression]\label{sm:pro:tracecompression}
If a canonical optimum has normalized trace $t=2^{-n}\Tr\Omega$, then there is an optimum on a subset of the given settings with
\begin{equation}
 s(G)\le1+\lfloor3\left(2^nt-1\right)\rfloor .
 \label{sm:eq:tracecompression}
\end{equation}
\end{proposition}
\begin{proof}[Proof of \pref{sm:pro:tracecompression}]
Minimize trace over the feasible weights on the given settings at gap $2/3$ and take a vertex of that minimizing face. With $l$ tight nonzero-syndrome inequalities at the vertex, the sum of nonzero-syndrome acceptances is at least $l/3$, and at most the original $2^nt-1$. The number of positive probabilities is at most $l+1$, since otherwise a two-sided nonzero perturbation preserves normalization and all tight rows. Both perturbations are feasible for sufficiently small steps, and trace minimization forces their traces to coincide with the minimum, contradicting extremality. Each canonical test of compatible rank $k$ has normalized trace $2^{-k}$, so the original $t$ is the weighted mean of these numbers.
\end{proof}

For a GHZ bag, the repetition axis is the axis of its repetition checks ($Z_iZ_j$ in the computational GHZ frame); the other two axes are transverse. A GHZ bag of order $k$ has one conditional word on its repetition marker axis and $2^{k-2}$ on either transverse marker axis. Joining an optimal protocol with $s$ settings to it therefore uses at most $1+2^{k-2}(s-1)$ words: at least one factor word has the repetition axis, and a generic word has at most $2^{k-2}$ completions. Two adjacent GHZ bags of orders $r,k$ with distinct matched repetition axes admit a joined protocol with fewer settings. Both orders are at least three because each side of a split contains at least two vertices before adding its marker. Put $u=2^{r-2}$ and $v=2^{k-2}$. In the common transverse branch couple the two uniform mask lists (powers of two) by shared fair bits, using $\max\{u,v\}$ words; the other branches use $u$ and $v$ words, respectively. When both code syndromes are nonzero, a repetition word on either side already detects the error on that side through the repetition parities without the marker. The two repetition branches are therefore rejected, and only the one common transverse branch can pass. When at least one code syndrome vanishes, the exact conditional marginals alone suffice by the preceding joining argument. Thus this optimal protocol uses $u+v+\max\{u,v\}$ words. Let $n_0=r+k-2$ be the order after joining this pair. Assuming $u\ge v\ge2$, we have $(2u+v-1)/(uv)\le2/v+(v-1)/v^2\le5/4$. Hence the pair has at most $1+5\times2^{n_0-4}$ settings. When a GHZ bag of order $m$ is attached, the order increases by $m-2$ and the excess of the setting count over one increases by at most a factor $2^{m-2}$, by the attachment bound just proved. Induction over the remaining bags gives $s(G)\le1+5\times2^{n-4}$ for the reduced all-GHZ tree.

For the rest of this subsection, an optimum means gap $2/3$ on a connected entangled graph. On $m$ qubits let $t(\Omega)=2^{-m}\Tr\Omega$ be its normalized trace. In particular $t(\Omega)$ is the mean of $2^{-k}$ over its compatible ranks $k$. For each bag word of rank $k_v$ put $z_v=2^{-(k_v-1)}$. The normalized trace of the protocol obtained by independent conditional joining along matched marker axes satisfies
\begin{equation}
 t(\Omega)\le\frac12\E\prod_v z_v .
 \label{sm:eq:joinnormalizedtrace}
\end{equation}
Indeed each bag distribution is supported on fully active settings. The compatible groups of the bag words admit matched tuples of rank $\sum_v k_v-e$, where $e$ is the number of links. On a tree the $e$ matching equations on marker bits are independent: any putative nonzero linear combination has a leaf in its selected subforest, where the sole selected marker bit is a nonzero linear functional. Their projection onto the physical sites is injective. A tuple projecting to zero gives a stabilizer on the unique marker of a leaf bag, hence zero there, and successive removal of the leaves proves injectivity. The resulting checks all belong to the global canonical group. Since $e$ is one less than the number of bags, \eref{sm:eq:joinnormalizedtrace} follows. The marginal distribution on any connected subset of bags is the same conditional joining of their original distributions, by summing out the branches outside the subset. In particular $t(\Omega)$ is at most the normalized trace of any one factor.

For GHZ bags of order $m_v$, the repetition word has $z_v=2^{-(m_v-2)}\le1/2$ with probability $1/3$. The transverse words have $z_v=1$. On a link between two GHZ bags of a reduced split tree, the matched repetition axes are different. Thus the two repetition events are disjoint, each of probability $1/3$. For these adjacent bags,
\begin{equation}
 \E(z_v z_u)=\frac{1+2^{-(m_v-2)}+2^{-(m_u-2)}}3\le\frac23.
 \label{sm:eq:ghzlinktrace}
\end{equation}

We need two elementary structural facts about the children in the one-site optimality induction.

\begin{lemma}[Children of split-prime graphs]\label{sm:lem:primechild}
After a local Pauli measurement on any site of a split-prime graph state of order $n\ge5$, the conditional stabilizer is connected up to local Clifford equivalence, and no three of its sites carry pairwise repetition checks. Consequently every GHZ bag of the conditional target has at most two physical sites.
\end{lemma}
\begin{proof}[Proof of \lref{sm:lem:primechild}]
The restriction of the checks commuting with the measured axis is an isomorphism onto the conditional stabilizer, as the measured site of the original connected graph is entangled. The factor at the measured site of a lifted check is either the identity or that axis, and its bit is linear in the label of the child check.

If the child factors into several components, select a union of components of size $j$ with $2\le j\le n-2$ (the child has at least four sites). Its $j$ independent supported stabilizers lift to checks of which at least $j-1$ independent ones are trivial at the measured site. The original cut thus has rank at most one, by the identity between supported stabilizer dimension and cut rank. Connectedness makes the rank one, contradicting split primality. If three sites have the unsigned pair checks $P_iP_j,P_jP_k,P_iP_k$ for respective local axes, their three labels sum to zero. Their lifted bits on the measured site sum to zero, so at least one of the three lifts is itself supported on a pair. This also gives a rank-one cut of two sites from the rest of the parent. Finally the repetition parities between physical sites of a GHZ bag act trivially on its markers and therefore lift directly to supported stabilizers on those sites through every joining step. This proves the claim.
\end{proof}

\subsection{Trace certificates for small graphs}\label{sm:app:tracecert}

\begin{lemma}[Trace on small prime bags and GHZ subtrees]\label{sm:lem:tracebase}
The following finite bounds hold.
\begin{enumerate}
\item A split-prime graph of order five or six has an optimum supported on words of compatible rank at least two. For any prescribed two distinct sites and one specified axis at each, such an optimum can be chosen with zero probability on the simultaneous specified axes. Without the axis-pair constraint, at most $2^{p-1}$ settings suffice for a bag of order $p\in\{5,6\}$.
\item A split-prime graph of order seven or eight has an optimum of normalized trace at most $1/6$.
\item In a reduced tree consisting of GHZ bags, a connected subtree of six bags contributes at most $61/384$ to the right-hand side of \eref{sm:eq:joinnormalizedtrace}, when all other factors are dropped. If the whole tree consists of four or five GHZ bags, each with at most two physical sites, and has at least eight physical qubits, the bound is $31/192$.
\end{enumerate}
\end{lemma}

\begin{proof}[Proof of \lref{sm:lem:tracebase}]
The finite verification uses the connected local-Clifford catalog through order eight, which has respectively $1,1,2,4,11,26,101$ classes at orders two through eight \cite{DanielsenParker}. We check connectivity of the representatives and enumerate their disjoint local-complementation orbits up to graph isomorphism. The published class counts then certify completeness. The connected classes on two and three sites are GHZ, and neither connected class on four sites is split-prime. The numbers of split-prime classes at orders five through eight are $1,2,4,15$: for each representative test the binary cross-adjacency ranks of the cuts with both sides of size at least two.

\paragraph{Prime-bag certificates.}
Enumerate all Pauli settings and compute their compatible groups using the binary equations in \sref{sm:sec:model}. Retain the fully active words of rank at least two. For each small split-prime class, we use one optimal protocol. The local-complementation and vertex-relabeling orbit of every forbidden pair is checked on the labeled graphs together with its two marked site-axis labels. A local complementation exchanges $Y,Z$ at its vertex and $X,Y$ at its neighbors. It suffices that each orbit returning to the representative contains a pair absent from the support of the chosen distribution. At orders seven and eight the protocols have normalized trace at most $1/6$. We verify positive rational weights, normalization, every nonzero-syndrome inequality, compatible rank, pair coverage, and normalized trace using only exact arithmetic.

\begin{table}[htbp]
\caption{Finite prime-bag certificates for \lref{sm:lem:tracebase}. At orders five and six the protocols and their LC-relabeling orbits exclude every prescribed axis pair. The protocols are verified using exact rational arithmetic.}\label{sm:tab:tracebase}
\centering
\begin{tabular}{cccc}
\toprule
Order & Prime classes & Verified protocols & Unconstrained small supports\\
\midrule
5 & 1 & 1 & 6\\
6 & 2 & 2 & 6, 9\\
7 & 4 & 4 & ---\\
8 & 15 & 15 & ---\\
\bottomrule
\end{tabular}
\end{table}

The 22 certificates counted in \tref{sm:tab:tracebase} contain 258 positive probabilities, and we verify 4490 nonzero-syndrome constraints using exact rational arithmetic. The cut-rank conditions and the local-Clifford reduction are invariant under site relabeling and local axis changes, so the axis-pair certificates cover every graph in each class.

\paragraph{Trace bound for joined GHZ bags.}
Root the selected subtree at a centroid (a bag whose removal leaves components of at most half the subtree size). Let $R,T$ bound the conditional expectation of the product of factors in a branch given its incoming marker's repetition or transverse axis. Given child bounds $R_i\le T_i$, one can take
\begin{equation}
 R=2^{-(m-2)}\prod_i T_i,\quad
 T=\prod_i\frac{T_i+R_i}{2}+\chi\prod_i\frac{T_i-R_i}{2},
 \label{sm:eq:ghztracefactor}
\end{equation}
where $m$ is the bag order. A repetition axis forces transverse axes at all children. On a transverse branch the child-axis bits are independent and fair unless all marker axes of the bag are specified, in which case one parity constraint is possible ($\chi=1$ rather than zero). To see the second expression, the unconditional average of the product is $\prod_i[(T_i+R_i)/2]$. Multiplication by the sign of the parity replaces each sum by a difference, giving $\prod_i[(T_i-R_i)/2]$. Conditioning on even or odd parity adds or subtracts this term; the displayed expression bounds both. If at least one transverse bit is unspecified, summing over that bit removes the parity constraint. For example, a root with two specified outgoing axes in a bag of order at least three has $\chi=0$. At the root the word is the repetition word with probability $1/3$ and transverse with probability $2/3$; use the same formulas there with no incoming marker and average $(R+2T)/3$.

For six bags the branches have sizes at most three, with bounds $(R,T)=(1/2,1),(1/2,3/4),(1/2,5/8)$ for sizes one, two, three by \eref{sm:eq:ghztracefactor}. The centroid-branch partitions of five are $(2,3),(1,1,3),(1,2,2),(1,1,1,2),(1,1,1,1,1)$. Substituting gives bounds $5/16,61/192,7/24,23/96,77/384$, respectively, on $\E\prod_v z_v$.

For the four- and five-bag whole trees, every leaf has two physical sites and there are at most $2b-8$ missing sites relative to two per bag. A two-bag branch has bounds $\left(2^{-p},3/4\right)$, where $p\in\{1,2\}$ is its nonleaf physical count. With these constraints, the partitions $(1,2),(1,1,1)$ for four bags give $5/16,31/96$; the partitions $(2,2),(1,1,2),(1,1,1,1)$ for five give $59/192,31/96,19/64$. Multiplying by $1/2$ in \eref{sm:eq:joinnormalizedtrace} proves the stated bounds. Larger trees contain a connected six-bag subtree; the other factors are at most one.
\end{proof}

\subsection{Upper support bound and GHZ uniqueness}

\begin{lemma}[Normalized trace of large split-prime graphs]\label{sm:thm:primetrace}
Every split-prime graph on $n\ge7$ vertices admits an optimal protocol with
\begin{equation}
 2^{-n}\Tr\Omega\le\frac16 .
 \label{sm:eq:primetrace}
\end{equation}
The bound also holds on any connected graph with a reduced prime bag of order at least seven.
\end{lemma}
\begin{proof}[Proof of \lref{sm:thm:primetrace}]
Use induction from the base orders seven and eight in \lref{sm:lem:tracebase}. For a split-prime parent of order $n\ge9$, every child obtained by measuring one site is connected, has order at least eight, and satisfies the physical-site constraint of \lref{sm:lem:primechild}. We show that it has an optimum with normalized trace at most $1/6$.

If its reduced split tree has a prime bag of order at least seven, that bag has order smaller than the parent. Apply the induction hypothesis to it and \eref{sm:eq:joinnormalizedtrace} to the joined distribution. If there are at least two prime bags and all have order five or six, choose item~1 of \lref{sm:lem:tracebase} on them. Their factors $z_v$ are at most $1/2$, which bounds the normalized trace by $1/8$.

Suppose there is just one prime bag, of order five or six. If it has only one GHZ neighbor and no other bags, the latter is a leaf bag of order at most three (at most two physical sites), giving fewer than eight physical sites. Hence there are at least two GHZ bags. If two of them are adjacent, \eref{sm:eq:ghzlinktrace} and the prime factor at most $1/2$ give normalized trace at most $1/6$. Otherwise all GHZ bags are directly adjacent to the prime bag in the split tree. Specify its two marker axes matched to the repetition axes of any two neighboring GHZ bags. Item~1 permits a prime distribution excluding their simultaneous occurrence. Their repetition events are again disjoint, so the same trace bound follows.

If there are no prime bags, each GHZ bag has at most two physical sites, so there are at least four bags. Item~3 of \lref{sm:lem:tracebase}, on the whole tree or a connected subtree of six bags, gives the desired bound in \eref{sm:eq:joinnormalizedtrace}. This completes the child argument.

Apply \lref{lem:refinement} to these child optima. Each output setting has compatible rank at least its child rank. The exact balanced protocol on the parent has normalized trace at most the maximum normalized trace of the children. Thus it satisfies \eref{sm:eq:primetrace}. The assertion for a graph with a large prime bag follows once more from \eref{sm:eq:joinnormalizedtrace}.
\end{proof}

\begin{proposition}[Exact worst-case setting count]\label{sm:thm:ghzmaxsupport}
For every $n\ge2$,
\begin{equation}
 \max_{|V(G)|=n}s\left(G,\frac23\right)=2^{n-1}+1.
 \label{sm:eq:ghzmaxsupport}
\end{equation}
For $n\ge4$, every graph state outside the $n$-qubit GHZ LC class satisfies the stronger bound $s(G)\le2^{n-1}-2$. Only the $n$-qubit GHZ LC class attains the maximum.
\end{proposition}
\begin{proof}[Proof of \pref{sm:thm:ghzmaxsupport}]
The lower bound is \pref{pro:ghztradeoff}. Consider the following cases for a connected graph.

\emph{A large prime bag.} If $G$ has a prime bag of order at least seven, \eref{sm:eq:primetrace} and \pref{sm:pro:tracecompression} give $s(G)\le 2^{n-1}-2$.

\emph{Several small prime bags.} If there are two or more prime bags, all of orders five or six, use the stronger trace bound $1/8$ from their protocols with compatible ranks at least two; the support is at most $3\times2^{n-3}-2\le2^{n-1}-2$.

\emph{One small prime bag.} Use the certified support $s_p\le6$ or $9$ for the sole prime bag of order $p=5$ or $6$, respectively (\tref{sm:tab:tracebase}). Each successive GHZ attachment multiplies the support minus one by at most $2^{m-2}$ while increasing the order by $m-2$. Thus $s(G)\le1+(s_p-1)2^{n-p}\le1+5\times2^{n-5}\le2^{n-1}-2$.

\emph{Only GHZ bags.} The remaining connected graphs have only GHZ bags. With one bag they are exactly GHZ states up to local Clifford equivalence. For at least two bags, the coupling count in \sref{sm:sec:structurealgo} already gives $s(G)\le1+5\times2^{n-4}\le2^{n-1}-2$. The single edge and the three-site connected state are GHZ.

\emph{Disconnected graphs.} Let $m_i\ge2$ be the orders of the nontrivial components and $s_i$ their minimum setting counts at gap $2/3$. Couple their optimal distributions by using a common uniform variable on $[0,1)$ and refining the cumulative-probability intervals. This preserves all marginals and requires at most $1+\sum_i(s_i-1)$ settings. For a nonzero syndrome some component syndrome is nonzero, so the joint protocol is optimal. Isolated qubits are verified in their eigenbases. Since $s_i-1\le2^{m_i-1}$ and the sum of two numbers at least two is no greater than their product,
\begin{equation}
 s(G)\le1+2^{\sum_i(m_i-1)}\le1+2^{n-2}.
\end{equation}
The exponent bound holds because a disconnected graph with an edge has either at least two nontrivial components or an isolated vertex. For $n\ge4$ the bound is at most $2^{n-1}-2$; for $n=3$ it is below the GHZ count. Edgeless graphs need one setting.

For completeness, this support bound gives a deterministic exponential-time construction. Find each split by enumerating cuts and testing its binary rank. The connected factors have smaller order and the resulting tree has at most $n-2$ internal bags when $n\ge3$. Use the finite distributions of \lref{sm:lem:tracebase} for orders five and six and GHZ distributions for the repetition bags. On each prime bag of order at least seven solve a trace-minimizing rational LP over all its Pauli settings, using \eref{sm:eq:primetrace} for feasibility. Join and compress as in the proof; trace compression is implemented by taking an optimal LP vertex. Every such LP has at most $3^n$ variables and $2^n$ syndrome constraints; the rational data have at most exponentially many bits. The joins, exact probability arithmetic and LPs thus take $3^{\caO(n)}$ bit operations. This constructs a list meeting the support bound, not necessarily a minimum list for the given graph.
\end{proof}

\subsection{Proof of \thref{thm:worst}: exact setting bounds}

\begin{proof}[Proof of \thref{thm:worst}]
The upper bound $s(G)\le 2^{n-1}+1$ and the uniqueness of the $n$-qubit GHZ LC class for equality are proved in \pref{sm:thm:ghzmaxsupport}. For $n=2$, both bounds equal three, and the Bell pair belongs to both equality classes. The lower bound $s(G)\ge 3$ on any graph with an edge follows from the local-axis balance requirement of \thref{thm:ordinary}, since every entangled site must be measured along all three axes $X,Y,Z$ with positive probability $1/3$.

For equality in the lower bound, suppose three settings attain gap $2/3$. For a binary code $C$, write $C_X$ and $C_Z$ for the pure-$X$ and pure-$Z$ Pauli subspaces with support masks in $C$. Restrict the settings to the nonisolated qubits. The graph state factors into the graph state on these qubits and single-qubit states on isolated vertices. A syndrome supported on the nonisolated qubits has exactly the same canonical acceptance probability after restriction, since compatible spaces split as direct sums across these factors. Thus the restricted protocol has gap at least $2/3$. At three settings the axes on every remaining site are distinct and the weights are $1/3$. Rotate the first two words to global $X,Z$; their checks must span since their total weight exceeds $1/3$. Thus the unsigned stabilizer on the entangled sites is $C_X\oplus\left(C^\perp\right)_Z$. The third word measures $Y$ throughout, so its checks have masks in $C\cap C^\perp$. Spanning with each of the first two words requires this intersection to equal both spaces. Conversely self-duality makes every pair span; measure each isolated qubit in its stabilizer basis in all three settings. In particular, Bell pairs and any disjoint union of them with isolated qubits realize $s(G)=3$; an odd number of nonisolated qubits cannot do so.

A binary self-dual code has no zero coordinate: otherwise the corresponding unit vector would belong to the code, contradicting self-orthogonality. Its CSS state therefore has no isolated qubit. For the cube, the generator matrix $(\mathds{1}\;J+\mathds{1})$ defines the self-dual code of length eight with nonzero weights four and eight. This is the extended Hamming code. The self-dual extended Golay code of length 24 provides another example.
\end{proof}

\subsection{CSS frames and proof of \pref{pro:cssfour}}\label{sm:sec:cssframes}

\begin{lemma}[Self-duality in CSS frames]\label{sm:lem:cssframes}
If a pure qubit stabilizer state has a self-dual CSS frame, it is self-dual in every CSS frame.
\end{lemma}
\begin{proof}
For a binary code $C$, let $C_X$ and $C_Z$ denote its pure-$X$ and pure-$Z$ Pauli subspaces. In the self-dual frame the unsigned stabilizer $C_X\oplus C_Z$ is invariant under the simultaneous three-cycle of the Pauli axes. Conjugating by any LC transformation to another CSS frame yields a product of local three-cycles preserving the new unsigned stabilizer. Both order-three matrices in $\operatorname{GL}(2,\F)$ have both off-diagonal entries one. If the new support codes are $C',C'^\perp$, the image of any pure-$X$ check therefore has $Z$ support in $C'^\perp$ equal to its original $X$ support. Similarly for pure-$Z$ checks. Thus $C'\subseteq C'^\perp$ and $C'^\perp\subseteq C'$.
\end{proof}

\begin{proof}[Proof of \pref{pro:cssfour}]
In an optimal four-setting protocol the total probability of each axis at every nonisolated site is $1/3$. With four positive weights, two of the three axis classes must be singletons, each of weight $1/3$. Exactly two setting weights equal $1/3$, because all four are positive and sum to one. At every nonisolated site the singleton classes must therefore consist of these two settings. The remaining two settings agree on all such sites. Isolated qubits can always be measured in their eigenbases without decreasing the gap, since their stabilizers are independent of the other checks. Merging the two settings gives an optimal protocol with three settings.

For the bipartite criterion, the generator matrix $(\mathds{1}\;B)$ of $C$ has Gram matrix $\mathds{1}+BB^{\sfT}$. Self-duality therefore holds exactly when $B$ is square and the Gram matrix vanishes. By \lref{sm:lem:cssframes}, self-duality is independent of the CSS frame, so \thref{thm:worst} establishes both directions.
\end{proof}

\section{Gap--setting tradeoff}\label{sm:sec:threshold}

Throughout this section set $d=n-1$ when discussing $n$-qubit GHZ states.
We first establish the GHZ tradeoff of \pref{pro:ghztradeoff}, which supplies the worst-case lower bounds. Sampling from an optimal protocol then gives the universal upper bound in \thref{thm:threshold} on the entire gap range.

\subsection{Proof of \pref{pro:ghztradeoff}: exact GHZ tradeoff}

Recall the minimum Fourier bias $B_d(k)$ in \eref{eq:ghzbias}. For a distribution $p$, write $\widehat p(u)\coloneqq\sum_{x\in\F^d}p(x)(-1)^{u\cdot x}$ for its Fourier coefficient.

\begin{proof}[Proof of \pref{pro:ghztradeoff}]
Note that $B_d(k)=0$ for $k\ge2^d$, while $B_d(k)=1$ for $k\le d$ because any support of size at most $d$ has a proper affine span.
In the computational GHZ frame, any canonical setting containing $Z$ checks only repetition parities and is dominated by all-$Z$, while a setting without $Z$ checks the full signed transverse parity if its $Y$ mask has even weight and checks nothing otherwise. It therefore suffices to combine all-$Z$ (weight $1-\alpha$) with a distribution $p$ on the $d$-dimensional group of even-weight transverse masks (total weight $\alpha$). The phase-flipped state $\left(\ket0^{\otimes n}-\ket1^{\otimes n}\right)/\sqrt{2}$ passes all-$Z$ and fails every transverse test, while every other orthogonal GHZ-basis pair fails all-$Z$ and has transverse acceptance $(1\pm\widehat p(u))/2$ for a nontrivial character $u$, where $\widehat p(u)$ is the Fourier coefficient. Indeed, a bit-flip mask $a$ modulo the all-ones vector changes the signed transverse parity for mask $x$ by $(-1)^{a\cdot x}$.

Setting $b=\max_{u\ne0}\abs{\widehat p(u)}$, the gap is therefore
\begin{equation}
 \nu=\min\left\{\alpha,\,1-\frac{\alpha(1+b)}{2}\right\}\le\frac{2}{3+b},
 \label{eq:ghzopt}
\end{equation}
with equality at $\alpha=2/(3+b)$. Omitting all-$Z$ gives gap at most $1/2\le 2/(3+b)$, while including it leaves at most $s-1$ transverse masks, proving \eref{eq:ghztradeoff}. By Fourier inversion, $B_d(k)=0$ if and only if $k\ge2^d$, and $B_d(k)=1$ for $k\le d$, yielding both the exact threshold $2^{n-1}+1$ and the linear lower bound for any fixed gap above $1/2$.
\end{proof}

\paragraph{Fixed-$X/Z$ model.}
In the defining graph-state representation, the worst-case setting count at gap $1/2$ with only $X,Z$ measurements is $2^{n-1}$ for $n\ge2$, attained only by the complete graph $\rmK_n$. Indeed, the two-branch induction of \aref{app:gap} gives this upper bound for any real stabilizer state, starting from a single qubit. On a connected noncomplete graph, deleting a vertex outside a nonadjacent pair gives a noncomplete $Z$-child, which by induction needs strictly fewer than $2^{n-2}$ settings. The other child needs at most $2^{n-2}$. A disconnected graph with $c$ components needs at most $2^{n-c}$ settings by taking product distributions. On $\rmK_n$, the compatible kernel on the $X$-set is that of $\mathds{1}+J$, where $J$ is the all-one matrix. An odd $X$-mask therefore reads its single stabilizer parity, and even masks read none and can be discarded. For a probability distribution $p$ on odd masks, the acceptance of syndrome $w$ is $(1+\widehat p(w))/2$, with $\widehat p(w+\one)=-\widehat p(w)$ and $\widehat p(\one)=-1$. Thus the maximum gap using at most $s\ge1$ settings is $(1-B_{n-1}(s))/2$, by identifying odd masks with an affine hyperplane. Fourier inversion forces all $2^{n-1}$ masks at gap $1/2$. This contrasts with the LC-equivalent star, which needs two fixed-$X/Z$ settings.

\subsection{Sampling bounds for prescribed gap deficits}

The binary relative entropy is
\begin{equation}
 D_2(x\Vert y)\coloneqq x\log_2\frac{x}{y}+(1-x)\log_2\frac{1-x}{1-y}.
 \label{sm:eq:relent}
\end{equation}

\begin{lemma}[Sampling a near-optimal list]\label{sm:lem:empirical}
For $n\ge2$, $0<\gamma<2/3$, and $0<\zeta<1$, given an optimal probability distribution on an $n$-qubit graph, take
\begin{equation}
 s=\left\lceil\frac{\log_2[(2^n-1)/\zeta]}
 {D_2(1/3+\gamma\Vert1/3)}\right\rceil
 \label{eq:explicitlist}
\end{equation}
independent draws. The uniformly weighted empirical list, with repetitions merged, has gap at least $2/3-\gamma$ with probability at least $1-\zeta$.
\end{lemma}
\begin{proof}[Proof of \lref{sm:lem:empirical}]
For each nonzero syndrome its acceptance probability under the optimal distribution is at most $1/3$. The probability that its empirical acceptance exceeds $1/3+\gamma$ is at most $2^{-sD_2(1/3+\gamma\Vert1/3)}$ by the binomial Chernoff bound. Summing over the $2^n-1$ nonzero syndromes gives a failure probability at most $\zeta$ by \eref{eq:explicitlist}.
\end{proof}

\subsection{Proof of \thref{thm:threshold}: worst-case bounds}

\begin{proof}[Proof of \thref{thm:threshold}]
For the upper bound, take $\zeta=1-2^{-n}$ in \lref{sm:lem:empirical}. Since $\left(2^n-1\right)/\zeta=2^n$, there exists a list of $\lceil n/D_2(1/3+\gamma\Vert1/3)\rceil$ settings for each $0<\gamma<2/3$. We claim that
\begin{equation}
 D_2(1/3+\gamma\Vert1/3)\ge3\gamma^2\quad(0<\gamma<2/3),
 \label{sm:eq:entropyconstant}
\end{equation}
with equality only at $\gamma=1/3$. To prove this, put $x=1/3+\gamma$ and $h(t)=H_2((1+\sqrt t)/2)$. The derivative $h'(t)=-\operatorname{artanh}(\sqrt t)/(2\sqrt t\ln2)$ strictly decreases, so $h$ is strictly concave. Since $h'(1/9)=-3/4$, its tangent gives $H_2(x)\le H_2(1/3)+3[x(1-x)-2/9]$. Substituting in $D_2(x\Vert1/3)=\log_2(3/2)+x-H_2(x)$ proves \eref{sm:eq:entropyconstant}, with equality only at $\gamma=1/3$ in the stated range.

Consequently, for every $0<\gamma<2/3$,
\begin{equation}
 S(n,\gamma)\le\left\lceil\frac{n}{D_2(1/3+\gamma\Vert1/3)}\right\rceil\le\left\lceil\frac{n}{3\gamma^2}\right\rceil .
 \label{sm:eq:entropyupper}
\end{equation}
Combining this with the exact optimum cap in \thref{thm:worst} proves \eref{eq:threshold}. At $\gamma=1/6$, this existence argument gives $S(n,1/6)\le12n$ (the entropy bound gives $\lceil2n/\log_2(9/8)\rceil$); at $\gamma=1/3$, it gives $S(n,1/3)\le3n$.

For the lower bounds, suppose $0<\gamma<1/6$, so the desired gap exceeds $1/2$. Put $b=9\gamma/(2-3\gamma)$. By \pref{pro:ghztradeoff}, a GHZ protocol of this gap requires a longitudinal test and $k$ transverse masks carrying a probability distribution $p$ of Fourier bias at most $b<1$. Its support must affinely span $\F^d$, so $k\ge d+1=n$. Parseval's identity and Cauchy--Schwarz give
\begin{equation}\label{sm:eq:parsevalnew}
 k\ge\frac{2^d}{1+(2^d-1)b^2}.
\end{equation}
Since $b<6\gamma$, \eref{sm:eq:parsevalnew} also gives
\begin{equation}
 k\ge\frac1{2^{-d}+36\gamma^2}\ge\frac{\min\{2^d,\gamma^{-2}\}}{37}.
\end{equation}
The lower bound $S(n,\gamma)\ge n+1$ and the rate formula in \eref{eq:thresholdrate} now follow: the upper and lower bounds differ from $\min\left\{2^d,\gamma^{-2}\right\}$ by at most polynomial factors in $n$, uniformly in $\gamma<1/6$. This restriction is essential to the GHZ argument: at any positive gap at most $1/2$, two settings already suffice for GHZ states (\pref{sm:pro:ghzdeficit}).

For the exact plateau, $\gamma=0$ is covered by \thref{thm:worst}. For positive $\gamma$ in the stated plateau interval, one has $\gamma<1/6$ and hence the same GHZ bias representation. If one mask is absent, Fourier inversion at that mask forces the largest nontrivial absolute coefficient to be at least $1/\left(2^d-1\right)$, attained by the uniform distribution on the remaining masks. Thus all $2^d$ masks remain necessary when $b<1/\left(2^d-1\right)$, equivalent to the deficit interval in \thref{thm:threshold}. Every non-GHZ state has optimal support at most $2^d$ by \pref{sm:thm:ghzmaxsupport}, which also proves uniqueness in this interval.
\end{proof}

The same sampling argument also bounds the local cover number $\widetilde\chi(G)$~\cite{Dangniam}, the minimum setting count at any positive gap, for every graph of order $n\ge2$. With $\lceil n/\log_2 3\rceil$ independent draws from an optimal protocol, the union probability that some nonzero syndrome passes every test is at most $\left(2^n-1\right)3^{-\lceil n/\log_2 3\rceil}<1$. Therefore a list of that many settings with positive gap exists.

\subsection{Sharper finite-deficit bounds for GHZ states}

Write $s(\rmGHZ_n,\nu)$ for the minimum number of Pauli measurement settings attaining gap at least $\nu$ on $\ket{\rmGHZ_n}$.

\begin{proposition}[Finite-deficit GHZ bounds]\label{sm:pro:ghzdeficit}
Let $n\ge2$ and $b=9\gamma/(2-3\gamma)$ for $0<\gamma<1/6$. Then
\begin{equation}
 \max\left\{n,\min\left(2^{n-2},\frac{n-1}{6b^2\log_2(2/b)}\right)\right\}
 \le s\left(\rmGHZ_n,\frac23-\gamma\right)-1
 \le\min\left\{2^{n-1},\left\lceil\frac{2n\ln2}{b^2}\right\rceil\right\}.
 \label{sm:eq:ghzplot}
\end{equation}
If $(n-2)/n\le b<1$, the minimum is exactly $n+1$. For every positive gap at most $1/2$, two settings are necessary and sufficient.
\end{proposition}
\begin{proof}[Proof of \pref{sm:pro:ghzdeficit}]
By \pref{pro:ghztradeoff}, a transverse distribution of bias at most $b$ suffices. The full uniform mask distribution has bias zero. Alternatively, take independent uniform mask samples and apply the two-sided Hoeffding bound to the empirical mean of each of the $2^d-1$ nontrivial characters. With $\lceil2n\ln2/b^2\rceil$ samples, the union failure bound is strictly less than one. This proves the upper bound in \eref{sm:eq:ghzplot}.

Bias below one requires the support to affinely span $\F^d$, hence at least $d+1$ masks. A distribution on $d+1$ affinely independent masks has least possible absolute bias $(d-1)/(d+1)$: after mapping the support to $0,e_1,\ldots,e_d$, its largest absolute nontrivial coefficient is $1-2\min_i p_i$, minimized by uniform weights. The exact value follows. At gap $1/2$, a single longitudinal and a single transverse setting with equal weights suffice, and one setting cannot yield a positive gap on an entangled target.

For the refined lower bound, let $p$ be an admissible transverse distribution of bias at most $b$ and write $k=\abs{\supp p}$. \Eref{sm:eq:parsevalnew} gives $k>2^{d-1}$ for $b<2^{-d/2}$. For larger $b$, the $t$-fold convolution $p^{*t}$ has all nontrivial Fourier coefficients bounded in magnitude by $b^t$. By Parseval and Cauchy--Schwarz, its support has size at least $2^d/[1+(2^d-1)b^{2t}]$. Since this support consists of sums of $t$ of the $k$ masks, with repetition allowed, we obtain
\begin{equation}
 \binom{k+t-1}{t}\ge\frac{2^d}{1+(2^d-1)b^{2t}}.
 \label{sm:eq:tensornew}
\end{equation}
Suppose $2^{-d/2}\le b\le1/4$. Write $\ell=\log_2(1/b)$ and $d/(2\ell)=t+f$ with $t=\lfloor d/(2\ell)\rfloor\ge1$ and $0\le f<1$. By the arithmetic--geometric mean inequality, $\binom{k+t-1}{t}\le[k+(t-1)/2]^t/t!$. In \eref{sm:eq:tensornew}, the right-hand side is at least $b^{-2t}/\left(1+b^{2f}\right)$. Using $t!\ge\rme(t/\rme)^t$ and taking the $t$th root, followed by $\rme^x\ge1+x$, gives
\begin{equation}
 kb^2\ge t\left(\rme^{-1}-\frac{b^2}{2}\right)+
 \frac{1-\ln(1+b^{2f})}{\rme}+\frac{b^2}{2}.
\end{equation}
The first coefficient exceeds $1/3$. The function $\left[1-\ln\left(1+b^{2f}\right)\right]/\rme-f/3$ is concave in $f$ and nonnegative at both endpoints of $[0,1]$ (use $b^2\le1/16$). Hence $k\ge d/\left[6b^2\log_2(1/b)\right]$.

For $b\ge1/4$, the affine-span bound suffices since $6b^2\log_2(2/b)\ge9/8$. Together with the previous ranges this proves \eref{sm:eq:ghzplot}.
\end{proof}

In the upper panel of \fref{fig:deficit}, the upper and lower envelopes use \eref{sm:eq:ghzplot}, with the upper envelope refined by the exact endpoint regimes and the lower envelope by \eref{sm:eq:parsevalnew} and rounding up to the nearest integer. The dashed curve uses \eref{eq:threshold}, bounding the worst case over all graphs.

\section{Sharp typical gap--setting tradeoff}\label{sm:sec:typical}
To prove \thref{thm:square}, we first study random Lagrangians and then condition on having trivial intersection with the all-$Z$ space (transversality), an event of probability bounded below by a constant. Removing diagonal entries of the resulting symmetric graph matrix by local phase gates preserves the compatible ranks and gaps of Pauli protocols. We write $d(w)$ for the minimum physical Pauli weight of a representative of syndrome $w$, including $d(0)=0$.

The lower bound follows from the upper tail of the largest compatible rank. For the upper bound, fix the rank coefficient $c<\sqrt{2\log_2 3}$, its slack $\Delta$, the moment cutoff $J$, the block size $b$, and the separation $\theta$, in that order, before taking $n\to\infty$. We control short stabilizers and coset sizes, establish asymptotic rank independence for distant words, and use balanced blocks to detect single-site errors exactly. Character estimates and a moment bound control joint acceptance of other errors, yielding the desired gap by a union bound.

\subsection{Minimum stabilizer weight and coset list sizes}

Write $F(a)\coloneqq H_2(a)+a\log_2 3$ for $0\le a\le1$; this function controls the volume of Pauli-weight balls.

\begin{lemma}[Distance and list-size bounds]\label{sm:lem:typicaldistance}
For a uniform binary Lagrangian $\caL$ on $n$ sites, with probability $1-2^{-\Omega(n)}$, no nonzero stabilizer has weight at most $n/6$, and every coset $e+\caL$ has at most
\begin{equation}
 2^{n\{\max[0,H_2(k/n)+(k/n)\log_2 3-1]+1/32\}}
 \label{sm:eq:sublinearlistdec}
\end{equation}
representatives of weight at most $k$, simultaneously for integers $0\le k\le3n/4$.
\end{lemma}
\begin{proof}[Proof of \lref{sm:lem:typicaldistance}]
A nonzero vector belongs to $\caL$ with probability $1/\left(2^n+1\right)$, and $H_2(1/6)+(1/6)\log_2 3<1$. For the second assertion, the ball of radius $k\le3n/4$ has at most $(n+1)2^{nF(k/n)}$ elements. For an ordered $(r+1)$-tuple of affinely independent points in the ball to lie in one coset, its $r$ independent differences must belong to $\caL$. The expected number of such tuples is therefore at most
\begin{equation}
 \left[(n+1)2^{nF(k/n)}\right]^{r+1}
 2^{-rn+r(r-1)/2}.
 \label{sm:eq:cosetmom}
\end{equation}
If a coset has more than the right-hand side of \eref{sm:eq:sublinearlistdec}, denoted by $M$, it supplies at least $(M/2)^{r+1}$ such tuples for large $n$: each successive choice excludes at most $2^r$ points in the affine span of the previous choices, while $M\ge2^{n/32}$. Taking fixed $r=100$, Markov's inequality and a union bound over $k$ give an exponentially small failure probability.
\end{proof}

\subsection{Joint and maximum compatible ranks}
To control how many independent stabilizers random measurement settings can determine, work with a uniform binary Lagrangian $\caL$ in symplectic dimension $2m$. The probability $P_{m,j}$ that $\caL$ contains a prescribed isotropic $j$-space and the probability $t_m$ of transversality to a fixed Lagrangian are
\begin{equation}
 P_{m,j}=\prod_{i=0}^{j-1}\left(2^{m-i}+1\right)^{-1},
 \quad
 t_m=\prod_{i=1}^{m}\left(1+2^{-i}\right)^{-1}.
 \label{sm:eq:lagcontain}
\end{equation}
The former follows by successive quotients by prescribed independent lines; the latter follows because transverse spaces are graphs of symmetric matrices (there are $2^{m(m+1)/2}$ of them). Both follow from the count $\prod_{i=1}^{m}\left(2^i+1\right)$ of Lagrangians. Consequently the probability of rank $k$ for a fixed word is
\begin{equation}
 p_{m,k}=\genfrac{[}{]}{0pt}{}{m}{k}_{\!2} P_{m,k}t_{m-k},
 \label{sm:eq:fieldranklaw}
\end{equation}
where Gaussian binomial coefficients count the indicated subspaces over $\F$: choose the $k$-space of intersection, require its containment, then impose transversality in the quotient by it. Write $t_\infty=\prod_{i\ge1}\left(1+2^{-i}\right)^{-1}>0$ for the limiting transversality probability. In particular,
\begin{equation}
 p_{m,k}=2^{-k(k+1)/2+\caO(1)}
 \label{sm:eq:rankmarginal}
\end{equation}
uniformly for $0\le k\le m$. For $k=o(m)$ a bounded change of ambient order changes the exact formula by a factor $1+\caO\left(2^{-\Omega(m)}\right)$. We need a joint version of these estimates for different words.

\begin{lemma}[Joint intersection counts of distant Lagrangians]\label{sm:lem:symshiftcounts}
Fix an integer $t\ge2$ and $\theta>0$. In a binary symplectic space of dimension $2m$, let $\caT_1,\ldots,\caT_t$ be fixed Lagrangians with $m-\dim(\caT_j\cap \caT_l)\ge\theta m$ for $j\ne l$. Draw a uniform Lagrangian $\caL$. Let $\Lambda_{a_j}(\caL,\caT_j)$ count the $a_j$-spaces in $\caL\cap \caT_j$ and put
\begin{equation}
 \widetilde\Lambda_{m,b}\coloneqq\genfrac{[}{]}{0pt}{}{m}{b}_{\!2}
 \prod_{i=0}^{b-1}\left(2^{m-i}+1\right)^{-1}.
 \label{sm:eq:jointlagmean}
\end{equation}
There are constants $c_0,c_1>0$, depending only on $t,\theta$, such that whenever $a=\sum_j a_j\le c_0m$,
\begin{equation}
 \E_{\caL}\prod_{j=1}^t \Lambda_{a_j}(\caL,\caT_j)
 =\left(\prod_{j=1}^t\widetilde\Lambda_{m,a_j}\right)
  \left[1+\caO_{t,\theta}\left(2^{-c_1m}\right)\right].
 \label{sm:eq:symshiftmom}
\end{equation}
The same estimate holds when counting only tuples of the $a_j$-spaces that form a direct sum.
\end{lemma}

The marginal mean \eref{sm:eq:jointlagmean} counts subspaces using the containment probability of any given isotropic space. Unlike a bound quadratic in the total dimension of the proposed kernel vectors, \eref{sm:eq:symshiftmom} makes the relative error exponentially small even for $a=o(m)$ with $a^2/m$ unbounded.

\begin{proof}[Proof of \lref{sm:lem:symshiftcounts}]
\textit{Cross equations.} Choose $a_j$ columns independently and uniformly in $\caT_j$ and write $U_j$ for the resulting frame (initially allowing dependencies). Concatenate the frames into a linear map $U$ whose domain is the direct sum of the column blocks of total dimension $a$. Put $h=\sum_{j<l}a_j a_l$. The cross equations
\begin{equation}
 [U_{j,r},U_{l,s}]=0\quad(j<l,\ 1\le r\le a_j,\ 1\le s\le a_l)
 \label{sm:eq:jointcross}
\end{equation}
are necessary and sufficient for the span of all columns to be isotropic.

For a nontrivial additive character of $\F$, a quadratic form whose polar matrix has rank $r$ has absolute character mean at most $2^{-r/2}$. This follows by squaring its absolute mean, translating one variable, and averaging the resulting linear character in the other variable; only translating vectors in the polar kernel can contribute. Restricting the variables to a subspace of codimension $z$ lowers the polar rank by at most $2z$.

Use character orthogonality on the $h$ cross equations. A collection of coefficient blocks $E_{jl}$ for these equations defines a quadratic form on the frame coordinates. The pairing matrix between $\caT_j$ and $\caT_l$ has rank $m-\dim(\caT_j\cap \caT_l)\ge\theta m$. If the largest rank among the blocks of coefficients is $r>0$, the principal polar submatrix for the corresponding pair has rank at least $2\theta mr$, since its off-diagonal block is a Kronecker product of that coefficient block and the pairing matrix. The number of collections in which every block has rank at most $r$ is at most $2^{(t-1)ar}$, by factoring each block through an $r$-dimensional space. Consequently the probability of the cross equations is $2^{-h}\left[1+\caO\left(2^{-\theta m/2}\right)\right]$ when $(t-1)a\le\theta m/2$. More generally, conditional on any homogeneous linear constraints of codimension at most $2md$, for $d\ge1$, the ratio of this probability to $2^{-h}$ is at most
\begin{equation}
 2^{\caO_{t,\theta}(ad)} .
 \label{sm:eq:jointrestrictedcross}
\end{equation}
Indeed the terms with $r\le\lceil4d/\theta\rceil$ are bounded by one, and the other terms have absolute mean at most $2^{-\theta mr/2}$ after restriction. The rank-sensitive count controls their sum when $a$ is a sufficiently small fixed fraction of $m$.

\textit{Full-rank frames.} For a fixed nonzero vector $v$ of column coefficients, the constraint $Uv=0$ has probability at most $2^{-m}$: the image of this map of the random columns contains at least one of the $\caT_j$. Its codimension is at most $2m$. Applying \eref{sm:eq:jointrestrictedcross} with $d=1$ and a union bound over $v$ shows that rank deficiency of $U$ contributes at most $2^{-h-m+\caO(a)}$ to the probability of the cross equations. If $U$ has full rank and the cross equations hold, the probability that $\caL$ contains its isotropic span is
\begin{equation}
 P_{m,a}=\prod_{i=0}^{a-1}\left(2^{m-i}+1\right)^{-1}
       =2^{-ma+\binom a2}\left[1+\caO\left(2^{a-m}\right)\right].
 \label{sm:eq:jointlagcontain}
\end{equation}
The full-rank contribution, relative to the product of the marginal prescription probabilities, is therefore $1+\caO\left(2^{-c_1m}\right)$ for a suitable $c_1>0$. Here we used $\binom a2=h+\sum_j\binom{a_j}2$ and the fact that every individual frame has full rank with probability $1-\caO\left(2^{a-m}\right)$.

\textit{Dependent-column kernels.} To bound the contribution of dependent columns, fix a possible kernel $\caN$ of $U$, of dimension $d\ge1$, intersecting every individual coefficient block trivially. Let $R_j\subseteq \caN^*$ be the span of the coordinate functionals of block $j$ restricted to $\caN$. The linear map of the random frame entries given by $U|_{\caN}$ has image
\begin{equation}
 \caW =\sum_j \caT_j\otimes R_j\subseteq V\otimes \caN^*,
\end{equation}
where $V$ is the physical symplectic space. The equality follows because each column of block $j$ is an arbitrary vector of $\caT_j$ multiplied by its coordinate functional on $\caN$. We claim
\begin{equation}
 \dim\caW \ge md+\frac{\theta md}{t(t-1)} .
 \label{sm:eq:jointdependency}
\end{equation}
To prove it, choose a basis of $\caN^*$ from the union of the $R_j$, assigning each basis vector to a block containing it. Let $d_j$ count the vectors assigned to $j$. The direct sum that uses $\caT_j$ on the coefficient directions assigned to $j$ is contained in $\caW $ and has dimension $md$. Choose a block $j$ with $d_j\ge d/t$. Since $\caN$ has no nonzero vector supported in block $j$, projection of $\caN$ onto the other blocks is injective, and the $R_l$ with $l\ne j$ span $\caN^*$. When projected onto the $d_j$ coefficient directions of $j$, at least one of them, say $R_l$, thus has rank at least $d_j/(t-1)$. In the quotient by the preceding direct sum, projection onto these $d_j$ directions modulo $\caT_j$ maps $\caT_l\otimes R_l$ onto the product of that projected coefficient space and $(\caT_l+\caT_j)/\caT_j$. The latter has dimension at least $\theta m$. This proves \eref{sm:eq:jointdependency}.

In particular,
\begin{equation}
 \Pr\{U|_{\caN}=0\}\le 2^{-md-\theta md/[t(t-1)]}.
\end{equation}
These linear constraints have codimension at most $2md$, so \eref{sm:eq:jointrestrictedcross} bounds the conditional cross probability. If the kernel is precisely $\caN$ and the span is isotropic, the containment probability is $P_{m,a-d}$. Multiplying these bounds and dividing by the product of the marginal prescription probabilities yields at most
\begin{equation}
 2^{-\theta md/[t(t-1)]+\caO_{t,\theta}(ad)} .
\end{equation}
We used $\binom{a-d}2\le\binom a2$. The number of possible $d$-spaces $\caN$ is at most $\caO(1)2^{d(a-d)}$. Summing over $d\ge1$ is exponentially small when $a\le c_0m$ for sufficiently small $c_0$. Counting ordered bases in each full-rank block cancels their frame multiplicities in the ratio of the joint and marginal moments. This proves \eref{sm:eq:symshiftmom}; the dependent tuples contribute only an exponentially small fraction, so the direct-sum version follows as well.
\end{proof}

\begin{corollary}[Joint prescribed ranks and nullities]\label{sm:cor:jointexactnullities}
Under the assumptions of \lref{sm:lem:symshiftcounts}, prescribed intersection ranks $k_j=o(m)$ are asymptotically independent with exponentially small relative error:
\begin{equation}
 \Pr_{\caL}\{\dim(\caL\cap \caT_j)=k_j\text{ for all }j\}
 =\left(\prod_j p_{m,k_j}\right)\left[1+\caO_{t,\theta}\left(2^{-c_2m}\right)\right].
 \label{sm:eq:jointexactnullities}
\end{equation}
Here $p_{m,k}$ is the single-intersection probability in \eref{sm:eq:fieldranklaw}. The same estimate holds if the event also requires the intersections $\caL\cap \caT_j$ to form a direct sum.
\end{corollary}
\begin{proof}[Proof of \coref{sm:cor:jointexactnullities}]
For an intersection of dimension $l$, Gaussian-binomial inversion gives
\begin{equation}
 \indic_{\{l=k\}}=\sum_{i\ge0}(-1)^i 2^{\binom i2}
 \genfrac{[}{]}{0pt}{}{k+i}{k}_{\!2}\Lambda_{k+i},
 \label{sm:eq:nullityinclusion}
\end{equation}
where $\Lambda_b$ counts $b$-spaces of the intersection. Terms above $l-k$ vanish. The partial sum through an even index $s$ is an upper bound on the indicator, with excess bounded by the absolute value of the next term. Indeed, after extracting $\genfrac{[}{]}{0pt}{}{l}{k}_{\!2}$, the Gaussian binomial recurrence gives the partial sum through $s<l-k$ as
\begin{equation}
 (-1)^s 2^{\binom{s+1}{2}}\genfrac{[}{]}{0pt}{}{l-k-1}{s}_{\!2}.
 \label{sm:eq:qbinompart}
\end{equation}

The complete sum is zero for $l>k$; the other cases are immediate.

From \eref{sm:eq:jointlagmean}, $\widetilde\Lambda_{m,k}=2^{-k(k+1)/2+\caO(1)}$ uniformly for $k\le m$. The Gaussian binomial factor is at most $\caO(1)2^{ki}$. Multiplying these estimates by $2^{\binom i2}$ shows that the expectation of the absolute $i$th term is at most $\caO(1)2^{-i}\widetilde\Lambda_{m,k}$. Moreover, $p_{m,k}/\widetilde\Lambda_{m,k}=t_{m-k}\ge t_\infty>0$ by \eqsref{sm:eq:fieldranklaw}{sm:eq:jointlagmean}. Choose an even $s$ equal to a sufficiently small fixed multiple of $m$, so that all products of at most $t$ terms with $i\le s+1$ meet the dimension cutoff of \lref{sm:lem:symshiftcounts}. That lemma and the summable absolute marginal bounds compare the expectation of the product of the upper partial sums to the product of their expectations, with error $\caO\left(2^{-c_1m}\right)\prod_j\widetilde\Lambda_{m,k_j}$. The products dominate the desired indicator products. Their difference is at most a sum with one factor replaced by the first omitted absolute term and the others by their upper sums. Applying the joint bound again makes its expectation $\caO\left(2^{-s}\right)\prod_j\widetilde\Lambda_{m,k_j}$. These estimates prove \eref{sm:eq:jointexactnullities}. By the direct-sum version of \lref{sm:lem:symshiftcounts} with $a_j=k_j$, the expected number of dependent tuples is exponentially small relative to the product of marginal moments. Every exact-rank event with dependent intersections contributes one such tuple, and the exact-rank probabilities are within constant factors of the marginal moments. This proves the direct-sum assertion as well.

\end{proof}

\begin{lemma}[Upper tail of the maximum compatible rank]\label{sm:thm:typicalmaxrank}
For $G\sim G(n,1/2)$ and $1\le k\le n$,
\begin{equation}
 \Pr\{r_{\max}(G)\ge k\}\le7\times3^n\times2^{-k(k+1)/2-1}.
 \label{sm:eq:rankthresh}
\end{equation}
\end{lemma}
\begin{proof}[Proof of \lref{sm:thm:typicalmaxrank}]
A word with non-$Z$ positions $S$ reads the kernel of $A[S]+\diag(y)$, where $A[S]$ is the principal adjacency submatrix and the ones of $y$ mark the $Y$ positions. Summing over $y$ gives a uniform symmetric binary matrix of order $m=|S|$. For such a matrix a prescribed $k$-space lies in its kernel with probability $2^{-mk+\binom k2}$, by a congruence change of basis. The Gaussian binomial coefficient counts at most $(7/2)2^{k(m-k)}$ such spaces, since
\begin{equation}
 \prod_{i\ge1}\left(1-2^{-i}\right)\ge\left(1-2^{-5}\right)\prod_{i=1}^5\left(1-2^{-i}\right)>\frac27.
\end{equation}
 The number of words is $\sum_{m=0}^n\binom nm2^m=3^n$, giving \eref{sm:eq:rankthresh} by the first moment bound.
\end{proof}
In particular, $r_{\max}(G)\le[1+o(1)]\sqrt{2n\log_2 3}$ with probability tending to one.

Recall the syndrome $w(g)=[e,g]$ on the binary Lagrangian $\caL$; write $d(w)=\min_{e'\in e+\caL}\wt(e')$ for its minimum representative weight. For a product word $\caT$ its compatible group is $\caL\cap\caT$. Its acceptance probability for a syndrome is $2^{-\dim(\caL\cap\caT)}\sum_{g\in\caL\cap\caT}(-1)^{w(g)}$, by character orthogonality. We use the convention $0^0=1$. All probabilities in the block construction below refer initially to uniform binary Lagrangians; we condition on transversality at the end. The proof replaces triples by larger balanced blocks so that the readable rank of each setting can approach $\sqrt{2n\log_2 3}$; only the joint acceptance estimates of sufficiently high order are needed.

\begin{lemma}[A rank bound on setting complexity]\label{sm:lem:ranksetting}
For every graph $G$ of order $n\ge1$ and $0<\nu\le2/3$,
\begin{equation}
 (1-\nu)s(G,\nu)\ge\left\lceil\frac{n}{r_{\max}(G)}\right\rceil-1 .
 \label{sm:eq:ranksetting}
\end{equation}
\end{lemma}
\begin{proof}[Proof of \lref{sm:lem:ranksetting}]
Put $h=\lceil n/r_{\max}(G)\rceil-1$. No $h$ settings can span the $n$-dimensional stabilizer-label space. A list attaining $s(G,\nu)$ therefore has more than $h$ settings, and its $h$ heaviest settings have total weight at least $h/s(G,\nu)$. Some nonzero syndrome passes all these settings, so this weight is at most $1-\nu$.
\end{proof}

A large compatible rank in a single setting does not guarantee a large verification gap; the settings must jointly reject every nonzero syndrome with sufficient probability.

\subsection{Balanced blocks and a collision bound}

For the upper bound on typical setting complexity we build blocks of settings with balanced local axes and large compatible ranks. Fix $0<c<\sqrt{2\log_2 3}$ and put $\Delta=\log_2 3-c^2/2>0$. Choose a sufficiently large integer $J$ depending only on $\Delta$, and then a multiple $b=3m_0$ of three sufficiently large compared with $J$. These quantities are fixed as $n$ increases. A \emph{balanced block} consists of $b$ ordered words, selected by independently permuting at each site a multiset of $m_0$ copies of each axis $X,Y,Z$. Write $k=\left\lfloor c\sqrt{n}\lsp\right\rfloor$, $p=p_{n,k}$, and take a small fixed $\theta>0$ (depending on $b,J,c$). Retain a block if the pairwise Hamming distances between its words are at least $2\theta n$, all compatible ranks are $k$, and their compatible groups form a direct sum. Write $p_{\rm ret}(\caL)$ for the probability of retention. The direct-sum requirement simplifies the incidence calculation below; it is satisfied at exponentially small relative cost for distant words (\coref{sm:cor:jointexactnullities}).

At a single site let $\alpha_1,\ldots,\alpha_b$ be the balanced axes, represented by the nonzero vectors of $\F^2$. For any $j$ selected positions, choose independent fair bits $\epsilon_i$, and let $a_i=\epsilon_i\alpha_i$ on those positions. Their sum has probability $q_j^{(1)}(0)=(1+3\ell_j)/4$ at zero and $q_j^{(1)}(u)=(1-\ell_j)/4$ at each nonzero $u$, where
\begin{equation}
 \ell_j=\frac{(m_0)_j}{(b)_j}\le3^{-j}.
 \label{sm:eq:qj}
\end{equation}
The falling factorial $(m_0)_j=m_0(m_0-1)\cdots(m_0-j+1)$ is zero for $j>m_0$. Indeed the character of a nonzero axis has mean zero on a random bit times any distinct axis; its mean on its own axis is one. Thus the nontrivial Fourier coefficients of the sum are all $\ell_j$. Write $q_j=(q_j^{(1)})^{\otimes n}$ for the resulting probability distribution on physical labels on $n$ sites.

We need a bound on rare overlaps of two initially independent blocks. A \emph{matching of size $r$} specifies $r$ pairs of axis positions, one in each block, with all positions distinct within each block. At one site the pairs are matched if their axes agree. For the selected $j$ labels in the two blocks, denoted by $a_i$ and $a'_i$, consider the relations $Ua=Va'$ with $U,V$ full-row-rank $h\times j$ binary matrices, $1\le h\le j$, each with first row all ones. In particular, the sums of the selected labels agree. Matrix operations on the labels are over $\F$, with the two coordinates carried along.

\begin{lemma}[Suppression of overlaps of large balanced blocks]\label{sm:lem:collision}
For $J$ and then $b$ sufficiently large as specified above, there is $\omega>0$ such that the following holds uniformly over $J\le j\le b$ and the specified relations and matchings. If $E$ is the event that the $h$ relations and $r$ axis matches hold at one site and $(h,r)\ne(1,0)$, then
\begin{equation}
 2^{h-1+rc^2/2}\sum_{u\in\F^2}q_j^{(1)}(u)\Pr\{E\mid\textstyle\sum a_i=\sum a'_i=u\}\le1-\omega.
 \label{sm:eq:collision}
\end{equation}
For axis matches alone, without selecting any labels, their one-site probability multiplied by $2^{rc^2/2}$ is also at most $1-\omega$ whenever $r\ge1$.
\end{lemma}

\begin{proof}[Proof of \lref{sm:lem:collision}]
First bound the unconditional probability of $E$. By Cauchy--Schwarz applied to the two distributions of the joint variable consisting of the matched axes and the linear combinations of the selected labels, it suffices to bound self-collisions: use $U=V$ and match identical position sets $R$ in the two independent arrays. The choices of $U$ and $R$ may be arbitrary.

Temporarily sample all axes independently and uniformly. The $r$ matches have probability $3^{-r}$. Conditional on these matches, the differences $a_i+a'_i$ are independent, with nontrivial Fourier coefficients $1/3$ on matched positions and $1/9$ on unmatched positions. Put $t_i$ equal to the corresponding coefficient. Fourier inversion on $\left(\F^2\right)^h$ gives the relation probability
\begin{equation}
 4^{-h}\sum_{y\in(\F^2)^h}\prod_{i=1}^j t_i^{\indic_{\{y\cdot U_i\ne0\}}},
 \label{sm:eq:collisionfourier}
\end{equation}
where $U_i$ is the $i$th column of $U$. Choose $h$ pivot columns that form a basis and let $p_0$ be the number of unmatched pivots. Dropping the factors from all other columns and summing the pivot characters yields
\begin{equation}
 2^{h+1}\Pr\{E\}\le 2\left(\frac23\right)^{p_0}\times3^{-r}.
 \label{sm:eq:pivotbound}
\end{equation}
We will also use this inequality with some additional column factors retained.

For balanced sampling the density with respect to the independent sampling is at most $(b+1)^2$ per array, since the balanced multinomial count is modal among at most $(b+1)^2$ counts. For just $d\le b/2$ specified positions the density is at most $b^d/(b)_d\le\exp\left(d^2/b\right)$, by sampling without replacement. Thus the two-array comparison costs at most $(b+1)^4$, or $\exp\left(2d^2/b\right)$ if only $d$ positions are used. The Fourier sum remains an upper bound when factors for nonpivot columns are dropped before averaging over axes: after averaging their fair label bits, those factors are zero or one and hence nonnegative.

If $r\ge[4\log_2(b+1)+3]/\Delta$, or $p_0\ge[4\log_2(b+1)+3]/\log_2(3/2)$, the full density comparison in \eref{sm:eq:pivotbound} shows that $2^{h+1+rc^2/2}\Pr\{E\}\le1/4$. Otherwise $r,p_0=\caO_\Delta(\log b)$ and $h\le r+p_0$. The pivot and matched positions use only $\caO_\Delta(\log b)$ coordinates: the partial comparison factor tends to one as $b$ increases. If $p_0\ge2$, \eref{sm:eq:pivotbound} gives
\begin{equation}
 2^{h+1+rc^2/2}\Pr\{E\}\le\frac89\exp\left[\caO_\Delta\left(b^{-1}\log^2 b\right)\right].
\end{equation}
If $r\ge R_0=\lceil2/\Delta\rceil$, it gives at most $(1/2)\exp\left[\caO_\Delta\left(b^{-1}\log^2 b\right)\right]$.

It remains to consider $r<R_0$, $p_0\le1$, $h\le R_0$. In this case $r\ge1$, since $(h,r)=(1,0)$ was excluded. Every nonpivot column of $U$ is nonzero, because the row space contains the all-ones vector. For $j\ge J$ with $J$ sufficiently large, some nonzero column occurs at least $\ell_0$ times outside the pivots, where $\ell_0$ can be any prescribed constant. Retain these $\ell_0$ factors in \eref{sm:eq:collisionfourier}. Under the normalized pivot weights, the pivot character values are independent, each having largest atom $1/2$ if matched and $3/4$ otherwise. For any nonzero linear combination of them the probability of being zero is at most $1/2$ if the combination uses a matched pivot, and $3/4$ otherwise (convolution cannot increase the largest atom). Therefore the extra factor from the $\ell_0$ repeated columns is at most $\left(1+3^{-\ell_0}\right)/2$ for $p_0=0$, and $\left(3+3^{-\ell_0}\right)/4$ for $p_0=1$. Multiplying the pivot bound by this factor gives at most $\left(1+3^{-\ell_0}\right)2^{-r\Delta}$ for $2^{h+1+rc^2/2}\Pr\{E\}$ under independent axes. Choose $\ell_0$ so large that this is strictly below one for $r\ge1$. The partial density comparison, now with at most $2R_0+\ell_0$ positions, preserves a fixed slack. For example, one can first choose $J>R_0+2^{R_0}\ell_0$ and then choose $b$ arbitrarily large.

Finally, since $E$ includes equality of sums,
\begin{equation}
 \sum_u q_j^{(1)}(u)\Pr\{E\mid\textstyle\sum a_i=\sum a'_i=u\}
 \le \frac{4}{1-\ell_j}\Pr\{E\}.
\end{equation}
The factor $(1-\ell_j)^{-1}$ is arbitrarily close to one as $J$ increases. This proves \eref{sm:eq:collision}. For axis matches alone the independent probability is $3^{-r}$; use the same full and partial density comparisons, without pivot factors. Both estimates hold for all sufficiently large fixed choices of $b$.
\end{proof}

We will apply the collision bound with nearly matching words, meaning that the two words differ on fewer than $\theta n$ sites. Because each retained block has inner pairwise distances at least $2\theta n$, the close cross-block pairs form a matching. For a prescribed matching of size $r$, all exact matches hold outside at most $r\theta n$ exceptional sites. A union bound over these sites incurs a factor $2^{[H_2(b\theta)+o(1)]n}$. For the leading exponential factors, if the normalized local bound is $f_{\rm ov}p_{\rm ov}\le1-\omega$, with $p_{\rm ov}$ the (possibly averaged) one-site overlap factor and $f_{\rm ov}=2^{h-1+rc^2/2}$ (or $2^{rc^2/2}$ for axes alone), then omitting $\ell\le b\theta n$ sites gives $f_{\rm ov}^np_{\rm ov}^{n-\ell}\le f_{\rm ov}^\ell(1-\omega)^{n-\ell}$. Since $f_{\rm ov}$ is bounded for fixed $b$, the cost $f_{\rm ov}^\ell$ is at most $2^{\caO_b(\theta)n}$. Choosing $\theta$ sufficiently small absorbs both losses.

\subsection{Retention probability and incidence moments}

\begin{lemma}[Retention probability of balanced blocks]\label{sm:lem:normalizer}
With probability $1-\exp[-\Omega(n)]$ over a uniform binary Lagrangian,
\begin{equation}
 p_{\rm ret}(\caL)=p^b[1+\caO(\exp[-\Omega(n)])].
 \label{sm:eq:normalizer}
\end{equation}
Except with the same exponential probability of failure, the probability that two independent retained blocks have any common word is exponentially small.
If the axis at one fixed site of one fixed word of the initial block is shifted cyclically, the probability of the modified pattern of ranks $(k+1,k,\ldots,k)$ (with the raised rank at that word) and inner separation at least $3\theta n/2$ is at most $2p_{n,k+1}p^{b-1}$, with the same confidence over $\caL$.
\end{lemma}

\begin{proof}[Proof of \lref{sm:lem:normalizer}]
Two positions in a balanced array differ in axis with a fixed positive probability. Concentration implies that the inner separation condition holds with probability $1-\exp[-\Omega(n)]$. Conditional on any such array, \coref{sm:cor:jointexactnullities} gives the joint rank and direct-sum probability $p^b[1+\caO(\exp[-\Omega(n)])]$ over $\caL$. Averaging these uniform estimates establishes the first moment of $p_{\rm ret}(\caL)$.

For the second moment draw two blocks. If all $2b$ words are distant, the joint-rank estimate gives $p^{2b}[1+\caO(\exp[-\Omega(n)])]$, also for retention (the direct-sum condition on all $2b$ groups is sufficient). If $r\ge1$ close pairs occur, omit one word from each pair and bound the probability of the remaining ranks by $(1+o(1))p^{2b-r}$. This costs $p^{-r}=2^{rc^2 n/2+\caO_b(\sqrt{n})}$ relative to $p^{2b}$. The axis-only bound in \lref{sm:lem:collision} and the near-match estimate make these contributions exponentially small. There are only a constant number of possible matchings. The second moment is therefore $p^{2b}[1+\caO(\exp[-\Omega(n)])]$; Markov's inequality applied to $\left(p_{\rm ret}(\caL)/p^b-1\right)^2$ proves \eref{sm:eq:normalizer}. The contribution from close pairs also bounds the mean, weighted by $p_{\rm ret}(\caL)^2/p^{2b}$, of the probability of a common word between retained blocks. A further application of Markov's inequality gives the second assertion.

For the modified distribution the other $n-1$ site arrays remain independent and balanced. The first moment and the distant part of the second moment have the product form for the new ranks, by \coref{sm:cor:jointexactnullities}. In the close-pair part use cross-distance threshold $\theta/2$ (so pairs still form a matching). At the exceptional site bound the overlap factor by one. The ratio $p_{n,k+1}/p_{n,k}$ in \eref{sm:eq:fieldranklaw} is of order $2^{-k}$, so the increase in rank by one costs at most $2^{\caO_b(k)}$ in the relative estimate. Both losses are absorbed by the strict exponential margin of \lref{sm:lem:collision}. The same moment estimates therefore bound the modified probability by twice its product scale outside an exponentially small exceptional set; no direct-sum restriction is needed here.
\end{proof}

Conditional on a retained block, draw independently a uniform nonzero element from each of any $j$ selected compatible groups. Let $\pi_j$ denote the distribution of their sum on $\caL$. Exchange symmetry makes the distribution independent of which positions are selected. Our main estimate is
\begin{lemma}[Character estimates for large sums]\label{sm:lem:sumlaw}
Except with probability $\exp[-\Omega(n)]$ over $\caL$, for every $J\le j\le b$ and every syndrome $w$,
\begin{equation}
 \widehat\pi_j(w):=\sum_{g\in \caL}\pi_j(g)(-1)^{w(g)}
 =\ell_j^{d(w)}+\caO(\exp[-\Omega(n)]),
 \label{sm:eq:sumlaw}
\end{equation}
where $\ell_j$ is defined in \eref{sm:eq:qj}. We take $0^0=1$. All exponential constants may depend on $b,J,c,\theta$, but not on $n$ or $w$.
\end{lemma}

\begin{proof}[Proof of \lref{sm:lem:sumlaw}]
We detail the incidence argument because an independent-rank estimate alone does not imply joint acceptance bounds. Choose an initial balanced block together with independent uniform labels in the selected product spaces (zero labels allowed at this stage). Given that their sum equals a specified $g\ne0$, let $p_j^{\rm inc}(g,\caL)$ be the probability that the block is retained and that all $j$ selected labels are nonzero members of their respective compatible groups. On this event these labels are linearly independent, since each is nonzero and the compatible groups form a direct sum. Define
\begin{equation}
 z_j=2^{-\binom j2}P_{n-1,j-1}p_{n,k-1}^{j}p_{n,k}^{b-j}.
 \label{sm:eq:zj}
\end{equation}
By \eqsref{sm:eq:lagcontain}{sm:eq:fieldranklaw}, $2^{-\binom j2}P_{n-1,j-1}=2^{-n(j-1)}[1+\caO_b(2^{-n})]$ and $p_{n,k-1}/p_{n,k}=(2^k-1)/(1-2^{-(n-k+1)})$. Hence
\begin{equation}
 z_j=2^n p^b\left[\frac{2^k-1}{2^n}\right]^j
 [1+\caO(\exp[-\Omega(n)])].
 \label{sm:eq:zasymptotic}
\end{equation}

\paragraph{Rank probabilities conditional on a few labels.}
Fix an isotropic planted subspace $U$ of dimension $r_{\rm pl}=\caO_b(1)$. Conditional on $U\subseteq \caL$, the quotient $\caL/U$ is uniform in $U^\perp/U$. A product space $\caT$ reduces to $\bigl((\caT\cap U^\perp)+U\bigr)/U$, a Lagrangian whose intersection rank with $\caL/U$ is the original rank minus $\dim(\caT\cap U)$. Two such reduced spaces have intersection distance at least their original distance minus $2r_{\rm pl}$: adjoining $U$ to the original spaces increases their intersection dimension by at most $2r_{\rm pl}$, and quotienting by $U$ then subtracts $r_{\rm pl}$ from that dimension, while each space has dimension $n-r_{\rm pl}$. Thus for a fixed number of distant words all rank probabilities conditional on the planted labels have product form, with exponentially small relative error, by \coref{sm:cor:jointexactnullities}. In particular, if there are $B_0$ distinct distant words, the joint probability of the prescribed ranks is at most $p^{B_0}2^{\caO_b(k)}$. When the only planted intersections have the expected dimensions zero or one, we may replace $p_{n-r_{\rm pl},k}$ and $p_{n-r_{\rm pl},k-1}$ by $p_{n,k}$ and $p_{n,k-1}$ at exponentially small relative cost.

\paragraph{Integrated first moment.}
For every $\caL$, retention gives the exact identity
\begin{equation}
 \sum_{g\ne0}q_j(g)p_j^{\rm inc}(g,\caL)=p_{\rm ret}(\caL)\left[\frac{2^k-1}{2^n}\right]^j,
\end{equation}
since each of the $j$ compatible groups has $2^k-1$ nonzero labels and their sum is nonzero. On the typical-distance and retention-probability event of \lsref{sm:lem:typicaldistance}{sm:lem:normalizer}, every nonzero $g\in \caL$ has weight at least $n/6$ and $p_{\rm ret}(\caL)=p^b[1+\caO(\exp[-\Omega(n)])]$. As $p_j^{\rm inc}(g,\caL)=0$ for $g\notin \caL$ and $\Pr(g\in \caL)=1/(2^n+1)$ for $g\ne0$, the integrated conditional first moment satisfies
\begin{equation}
 \sum_{\wt(g)\ge n/6}q_j(g)\E[p_j^{\rm inc}(g,\caL)\mid g\in \caL]
 \ge z_j[1-\caO(\exp[-\Omega(n)])],
 \label{sm:eq:firstmoment}
\end{equation}
by restricting the expectation to that typical event and using \eref{sm:eq:zasymptotic}.

\paragraph{Generic second moment.}
Take two independent conditional arrays with selected-label spans $U,V$ containing a fixed $g$ of weight at least $n/6$. The generic case has $U\cap V=\langle g\rangle$, distant cross-block words, and no extra intersections of $U+V$ with the words beyond their own planted lines. At a nonzero site of $g$, any one or two of the free variables in each array, $a_1,\ldots,a_{j-1}$ and $a'_1,\ldots,a'_{j-1}$, can be assigned arbitrary local factors, setting the others to zero and adjusting the final label in each array to get sum $g$. These assignments require at most three nonzero labels per array, including the adjusted final label, and are possible because $m_0\ge3$. Each assignment has probability bounded below by a positive constant for fixed $b$. For a nonzero linear combination of the commutation bits, assigning all free variables zero gives zero. If a nonzero coefficient pairs a free variable with $g$, choose that variable to anticommute with the nonzero local factor of $g$. Otherwise choose two variables with a nonzero pairing coefficient to have symplectic pairing one. These assignments show that the character takes both signs with probabilities bounded away from zero. The sites remain independent after conditioning on the prescribed sum, so Fourier inversion gives uniform commutation bits up to exponential error.

When the intersection has dimension one and the cross-block words are distant, extra intersections can occur only if one of finitely many unwanted combinations lies in a product word. For a first-array word, a combination involving free second-array variables can be varied outside that word's axis. Otherwise express it in the first selected labels: place the nonzero factor $g$ on a position with nonzero coefficient other than the specified word, and give that word a different axis. A second-array word is treated identically. Each unwanted combination thus fails with constant probability at each nonzero site; there are only finitely many combinations for fixed $b$.

The conditional containment and quotient-rank estimates above bound the generic contribution by
\begin{equation}
 2^{-\binom{2j-1}{2}}P_{n-1,2j-2}p_{n,k-1}^{2j}p_{n,k}^{2b-2j}
 [1+\caO(\exp[-\Omega(n)])].
\end{equation}
Dividing by $z_j^2$ gives $1+\caO(\exp[-\Omega(n)])$ using $\binom{2j-1}{2}-2\binom j2=(j-1)^2$ and
\begin{equation}
 \frac{P_{n-1,2j-2}}{P_{n-1,j-1}^2}=2^{(j-1)^2}[1+\caO_b(2^{-n})].
\end{equation}

\paragraph{Rare overlaps.}
On the retention events let $h=\dim(U\cap V)$ and let $r$ count close cross-block pairs. If $(h,r)\ne(1,0)$, there are $h$ independent common label combinations represented by full-row-rank $h\times j$ matrices with first rows all ones. These specify relations of the form used in \lref{sm:lem:collision}; there are only a fixed number of such matrices and possible matchings. The combined span now has dimension $2j-h$. Its conditional containment probability is at most $P_{n-1,2j-h-1}$, because $g$ is already contained. Compared with $P_{n-1,j-1}^2$ in $z_j^2$, this costs $2^{(h-1)n+\caO_b(1)}$. Omitting one word from every close pair removes $r$ rank constraints, costing $p^{-r}$ up to the $2^{\caO_b(k)}$ factors for planted intersections. The total factor relative to $z_j^2$, before the overlap probability is included, is at most
\begin{equation}
 2^{(h-1)n+rk(k+1)/2+\caO_b(k)}.
 \label{sm:eq:overlapfactor}
\end{equation}
Average this bound times the overlap probability over $g$ with the product distribution $q_j(g)$. The local factors are now exactly the averaged conditional probabilities in \eref{sm:eq:collision}. On the omitted sites of the near matching we can bound the conditional probability by one. The strict slack in \eref{sm:eq:collision}, the union bound over omitted sites, and $k=\left\lfloor c\sqrt{n}\lsp\right\rfloor$ suppress all these terms exponentially in $n$. For $(h,r)=(1,0)$ with extra intersections the generic local bounds just given cost an exponential factor, absorbing the $2^{\caO_b(k)}$ rank overhead.

Thus the integrated second moment over $\wt(g)\ge n/6$, divided by $z_j^2$, is at most $1+\exp[-\Omega(n)]$. Expanding the square and using the first-moment lower bound \eref{sm:eq:firstmoment} and $\sum_g q_j(g)=1$ gives
\begin{equation}
 \sum_{\substack{g\ne0:\wt(g)\ge n/6}}q_j(g)
 \E\left[\left.\abs{\frac{p_j^{\rm inc}(g,\caL)}{z_j}-1}^2\,\right|g\in \caL\right]
 \le\exp[-\Omega(n)].
 \label{sm:eq:integrated}
\end{equation}
Notice that the estimate of the rare overlaps is averaged over $g$; no uniform conditional bound on rare overlaps within a single weight shell is required.

\paragraph{Normalization and characters.}
By the one-vector containment probability and Markov's inequality, \eref{sm:eq:integrated} makes the corresponding weighted deviation sum on $\caL$ exponentially small, with weights $2^n q_j(g)$. Low nonzero weights are absent on the event of \lref{sm:lem:typicaldistance}. The zero sum is impossible for a retained block and its nonzero selected labels, and $2^n q_j(0)=[(1+3\ell_j)/2]^n$ is exponentially small. On the same typical-distance and coset event, for $0\le\ell\le1/9$ fixed,
\begin{equation}
 \sum_{g\in e+\caL}\ell^{\wt(g)}
 =\ell^{d(w)}+\caO(\exp[-\Omega(n)])
 \label{sm:eq:smallmass}
\end{equation}
uniformly over all cosets. Indeed there is at most one representative of weight at most $n/12$. For weights above $n/12$ and at most $3n/4$, use \eref{sm:eq:sublinearlistdec}: when $F(a)\le1$ the exponent is at most $1/32-(\log_2 9)/12<0$, and when $F(a)>1$ it is at most $\log_2(1+3\ell)-1+1/32<0$. Larger weights contribute at most $2^n\ell^{3n/4}$. This also proves the estimate if there is no short representative, or $\ell=0$.

The normalization of $2^nq_j(g)$ on $\caL$ is $1+\caO(\exp[-\Omega(n)])$ by character orthogonality and \eref{sm:eq:smallmass} for $w=0$. Cauchy--Schwarz in the weighted deviation sum therefore makes the weighted mean absolute deviation exponentially small. The conditional distribution of sums from the retained blocks is exactly
\begin{equation}
 \pi_j(g)=\frac{q_j(g)p_j^{\rm inc}(g,\caL)}
 {p_{\rm ret}(\caL)[(2^k-1)/2^n]^j}.
\end{equation}
By \eqsref{sm:eq:zasymptotic}{sm:eq:normalizer}, $z_j$ is $2^n$ times this denominator with exponentially small relative error.
It follows that $\pi_j$ differs in total absolute mass from $2^nq_j(g)$ restricted to $\caL$ by an exponentially small amount. The symplectic Fourier transform of $q_j$ on the full physical space has values $\ell_j^{\wt(e)}$. Applying character orthogonality on $\caL=\caL^\perp$ yields
\begin{equation}
 2^n\sum_{g\in \caL}q_j(g)(-1)^{w(g)}
 =\sum_{e'\in e+\caL}\ell_j^{\wt(e')}.
\end{equation}
\Eref{sm:eq:smallmass} proves \eref{sm:eq:sumlaw}.
\end{proof}

\subsection{From balanced blocks to verification lists}

\begin{lemma}[Activity and joint acceptance]\label{sm:lem:activeblocks}
With the choices of $c,k,J,b,\theta$ above, except on a set of Lagrangians of probability $\exp[-\Omega(n)]$, at least a fraction $1-8bn2^{-k}$ of retained blocks are active at every site. Condition on activity. For a syndrome $w$ with $d(w)\ge2$, put $p_w=2^{-k}+3^{-d(w)}$. The probability that any $j$ specified words of a block all accept $w$ obeys
\begin{equation}
 p_j^{\rm act}(w)\le C_b p_w^{(j-J+1)_+},\quad C_b=2(b^J+2),
 \label{sm:eq:subsetpass}
\end{equation}
where $x_+=\max\{x,0\}$. Every distance-one syndrome passes exactly $b/3$ words.
\end{lemma}

\begin{proof}[Proof of \lref{sm:lem:activeblocks}]
A word is active at a site when some compatible stabilizer is nonidentity there. Fix the axes at the other $n-1$ sites and let $\caT$ be their product subspace with identity at the remaining site. If $d=\dim(\caL\cap \caT)$, symplectic duality gives $\dim\left(\caL\cap \caT^\perp\right)=d+1$. Its image in the symplectic plane $\caT^\perp/\caT$ is therefore a line. Of the three completions exactly one has rank $d+1$ and is active at the site. The other two have rank $d$ and are inactive there.

Fix a word in a retained block and a site. If the word is inactive there, one of the two cyclic axis changes raises its rank from $k$ to $k+1$. The inner separation remains at least $3\theta n/2$ for sufficiently large $n$. \lref{sm:lem:normalizer} bounds the mass of the resulting modified blocks by $2p_{n,k+1}p^{b-1}$.

There are $2bn$ modified distributions. Their union bound still costs $\exp[-\Omega(n)]$. By \eref{sm:eq:fieldranklaw},
\begin{equation}
 \frac{p_{n,k+1}}{p_{n,k}}=\frac{1-2^{-(n-k)}}{2^{k+1}-1}\le2^{-k}.
\end{equation}
Dividing the preceding bounds by \eref{sm:eq:normalizer}, the fraction of retained blocks with any inactive site is at most $8bn2^{-k}$ on this same event. Conditioning on full activity thus increases any nonnegative expectation by at most $1+o(1)$. This step keeps exponentially high confidence in the input graph, even though the inactive fraction itself decays on the scale $\sqrt{n}$.

A distance-one syndrome passes exactly $b/3$ words by activity and local axis balance. Before activity conditioning, the character expansion for $j$ specified words gives joint acceptance
\begin{equation}
 p_j^{\rm pass}(w)=2^{-jk}\sum_{l=0}^j\binom jl(2^k-1)^l\widehat\pi_l(w),
 \label{sm:eq:jointpass}
\end{equation}
where $\widehat\pi_0=1$. For $l<J$, bound the character by one, giving at most $2^{-k(j-J+1)_+}b^J$. For $l\ge J$, \eref{sm:eq:sumlaw} and $\ell_l\le3^{-l}$ bound the sum by $p_w^j+\exp[-\Omega(n)]\le2p_w^j$ for sufficiently large $n$ ($j\le b$ is fixed). Conditioning on activity costs at most a factor two, proving \eref{sm:eq:subsetpass}.
\end{proof}

\begin{lemma}[Verification by independent balanced blocks]\label{sm:lem:blocklist}
Fix $\epsilon'>0$. Take $J$ as above and $b$ sufficiently large compared with $J$. Outside a set of Lagrangians of probability $\exp[-\Omega(n)]$, for every $q\in[1/3,1)$ there exists an equally weighted list of $bN_b$ words of gap at least $1-q$, where
\begin{equation}
 N_b=\left\lceil\frac{(1+\epsilon')n}{(bq-J+1)k}\right\rceil .
 \label{sm:eq:nblocks}
\end{equation}
Repeated words, if any, may be merged.
\end{lemma}

\begin{proof}[Proof of \lref{sm:lem:blocklist}]
On the good event of \lref{sm:lem:activeblocks}, take $N_b$ independent active blocks and put $s=bN_b$. If $w$ passes more than $qs$ words, there is a subset of $\lfloor qs\rfloor+1$ words that all pass. If $j_i$ are the numbers selected in the blocks, $\sum_i(j_i-J+1)_+\ge(bq-J+1)N_b$. By independence and \eref{sm:eq:subsetpass}, the union over at most $2^s$ subsets bounds the failure probability for $w$ by
\begin{equation}
 2^s C_b^{N_b}p_w^{(bq-J+1)N_b}.
 \label{sm:eq:subsetfailure}
\end{equation}
For $d(w)\ge k/\log_2 3$, $p_w\le2^{1-k}$, so this is at most $2^{-(1+\epsilon'/2)n}$ for sufficiently large $n$. The union over all such syndromes is exponentially small. For $2\le d(w)<k/\log_2 3$, fix $\kappa<1$ with $\kappa\log_2 3/3>1/2$. Uniformly in this range $p_w\le3^{-\kappa d(w)}$ for large $n$: use $p_w\le2\times3^{-d(w)}$ for sufficiently large distances and $2^{-k}\to0$ for the finitely many smaller distances. As $q\ge1/3$ and $(\log_2 C_b)/b\to0$ as $b\to\infty$ for fixed $J$, \eref{sm:eq:subsetfailure} is at most $2^{-c_0d(w)s}$ for sufficiently large fixed $b$ and some $c_0>0$. The union over at most $(3n)^{d(w)}$ syndromes per distance costs $\exp[-\Omega(\sqrt n)]$. Distance-one syndromes already pass one third of the words.

These bounds tend to zero uniformly in $q$, and the good-input event is independent of $q$. Moreover distinct blocks have no word in common with probability tending to one by \lref{sm:lem:normalizer}, even after activity conditioning. Thus on every good input a distinct equally weighted list exists for every $q\in[1/3,1)$.
\end{proof}

\subsection{Proof of \thref{thm:square}: typical setting complexity}

\begin{proof}[Proof of \thref{thm:square}]
After conditioning on transversality, \lref{sm:lem:blocklist} gives $s(G,\nu)\le bN_b$ for every $q=1-\nu\in[1/3,1)$ on a common good event. With $k=\left\lfloor c\sqrt{n}\lsp\right\rfloor$, it follows that
\begin{equation}
 \sup_{0<\nu\le2/3}\frac{(1-\nu)s(G,\nu)}{\sqrt{n}}
 \le\frac{1+\epsilon'}{[1-3(J-1)/b]c}+o(1).
\end{equation}
Put $a=a_*/3$ and consider $0<\tau\le a$ (larger tolerances follow from $\tau=a$). For example, take $c=(a+\tau/4)^{-1}$, $\epsilon'=\tau/(16a)$, and choose $J$ as required and $b$ sufficiently large with $b\ge48a(J-1)/\tau$. Then the leading upper coefficient is at most $a+5\tau/12$. These parameters are fixed before taking $n\to\infty$.

By \pref{sm:pro:lowerconfidence} below, the lower side of \eref{eq:square} holds for $n\ge4/\tau^2$ except with probability at most $7\times2^{-2\tau n-1}$.

The exceptional input events concern the minimum stabilizer weight and coset sizes, balanced-block retention, and the character and activity estimates (\lref{sm:lem:typicaldistance}, \lref{sm:lem:normalizer}, \lref{sm:lem:sumlaw}, and \lref{sm:lem:activeblocks}). Their union has exponentially small probability. The estimates for good inputs in \lref{sm:lem:blocklist} give an exponentially small probability that the upper bound fails, with exponent determined by the fixed block parameters above and the separation parameter $\theta$. The weaker conditional failure probability for sampling the list is sufficient for existence on each good input. Transversality has probability bounded below by a positive constant, so after conditioning and removing the diagonal phases the same rates hold for $G(n,1/2)$. For $0<\tau\le a$, let the upper-side failure be at most $\exp(-d_\tau n)$ for $n\ge n_\tau\ge4/\tau^2$, absorbing constant prefactors by reducing $d_\tau>0$ if necessary. We can therefore take $c_\tau=\min\{d_\tau,2\tau\ln2\}$ and $C_\tau=\max\{9/2,\exp(c_\tau n_\tau)\}$. The block estimates have not been evaluated numerically to determine $d_\tau$ and $n_\tau$. This proves \thref{thm:square}, including the equally weighted construction.
\end{proof}

A uniform failure bound $C\exp(-c\tau n)$ is impossible: choose $q\in[1/3,1)$ so that $a_*\sqrt n/(3q)$ is a half-integer. Since $s(G,1-q)$ is integer-valued, the deviation in \eref{eq:square} is at least $1/(6\sqrt n)$. Taking $\tau=1/(12\sqrt n)$ yields a contradiction as $n$ grows. A quadratic exponent avoids this obstruction but requires tighter upper estimates.

\subsection{Finite-size bounds and the limiting gap}

\begin{proposition}[Finite-size lower bound on the minimum setting count]\label{sm:pro:oldsquare}
For $G\sim G(n,1/2)$ and $n\ge2$, with probability at least $1-2^{2-\sqrt{n\log_2 3/2}}$,
\begin{equation}
 s(G)\ge3\sqrt{\frac{n}{2\log_2 3}}\lsp-3.
 \label{sm:eq:oldsquare}
\end{equation}
\end{proposition}
\begin{proof}[Proof of \pref{sm:pro:oldsquare}]
By \lref{sm:thm:typicalmaxrank}, except with probability at most $7\times2^{-\sqrt{n\log_2 3/2}-1}\le2^{2-\sqrt{n\log_2 3/2}}$, $r_{\max}(G)\le\sqrt{2n\log_2 3}$. The claimed lower bound follows from \lref{sm:lem:ranksetting} at $\nu=2/3$.
\end{proof}

\begin{proposition}[Uniform lower-tail bound]\label{sm:pro:lowerconfidence}
For $G\sim G(n,1/2)$, $n\ge2$, and every $\tau>0$,
\begin{equation}
 \Pr\left\{\inf_{0<\nu\le2/3}\frac{(1-\nu)s(G,\nu)}{\sqrt n}<\frac{1}{\sqrt{2\log_2 3}}-\tau\right\}\le3^{1-n\tau^2}.
 \label{sm:eq:lowerconfidence}
\end{equation}
If $n\tau^2\ge4$, the right-hand side can be replaced by $7\times2^{-2\tau n-1}$.
\end{proposition}
\begin{proof}[Proof of \pref{sm:pro:lowerconfidence}]
Put $a=1/\sqrt{2\log_2 3}$. Since at least one setting is required and $1-\nu\ge1/3$, the event is empty if $(a-\tau)\sqrt{n}\le1/3$. For $n\tau^2\le1$ the bound is trivial. We may therefore assume $(a-\tau)\sqrt{n}>1/3$ and $\tau\sqrt{n}>1$. By \lref{sm:lem:ranksetting}, the event implies $r_{\max}(G)>\sqrt n/u$, where $u=a-\tau+1/\sqrt n\in(0,a)$.

Take $k=\lfloor\sqrt n/u\rfloor+1$ in \eref{sm:eq:rankthresh} (if $k>n$, the event is empty). By convexity of $x\mapsto1/\left(2x^2\right)$, and using $a^2<2$ and $\tau<a$,
\begin{equation}
 \frac{k(k+1)}2-n\log_2 3\ge\frac{n}{a^3}\left(\tau-\frac1{\sqrt n}\right)+\frac{\sqrt n}{2a}\ge\frac{n\tau}{2a}.
 \label{sm:eq:lowerrankexp}
\end{equation}
Moreover, $n\tau/(2a)-n\tau^2\log_2 3=n\tau(a-\tau)\log_2 3>(\log_2 3)/3$ by the two inequalities for $\tau\sqrt{n}$ and $(a-\tau)\sqrt{n}$. Since $(7/2)3^{-1/3}<3$, substitution in \eref{sm:eq:rankthresh} gives \eref{sm:eq:lowerconfidence}. For $n\tau^2\ge4$, the first bound in \eref{sm:eq:lowerrankexp} is at least $n\tau/\left(2a^3\right)>2n\tau$.
\end{proof}

The lower-bound coefficients in \eref{sm:eq:oldsquare} and \eref{sm:eq:lowerconfidence} are $a_*$ and $a_*/3$, respectively, consistent with the sharp asymptotic law in \thref{thm:square}.

The sharp convergence law of \thref{thm:square} and the lower-tail bound of \pref{sm:pro:lowerconfidence} also hold for uniformly random pure qubit stabilizer states, using the setting counts in any graph-state representation. The upper-side proof already applies to uniform unsigned Lagrangians. For the lower side, write $r_{\max}$ for the maximum compatible rank over all local Pauli settings. The union bound over the $3^n$ product Lagrangians gives $\Pr\{r_{\max}\ge k\}\le3^n\widetilde\Lambda_{n,k}$, which by \eref{sm:eq:jointlagmean} is at most the right-hand side of \eref{sm:eq:rankthresh}. Stabilizer signs merely relabel the required outcome parities, so the same arguments establish both results for the uniform stabilizer-state ensemble.

The proposal fraction for rank-$k$ balanced blocks is $2^{-bk(k+1)/2+\caO_b(1)}$. The construction thus does not imply efficient search for exactly optimal lists of order $\sqrt n$.

\begin{proof}[Proof of \eref{eq:budgetlimit}]
Let $\nu(G,s)$ be the maximum gap attainable with at most $s$ settings, including gap zero. If $s/\sqrt{n}\to a>0$, \eref{eq:square} implies that any fixed $\nu\in(0,2/3]$ with $(1-\nu)a>a_*/3$ is attainable with probability tending to one, whereas a strict reverse inequality excludes it with probability tending to one. By bracketing the limiting gap and using $0\le\nu(G,s)\le2/3$ on graphs with an edge, we obtain \eref{eq:budgetlimit}. For $a<a_*/3$, the uniform lower bound in \eref{eq:square} gives $s(G,\nu)/\sqrt n\ge a_*/3-\tau$ for every $\nu>0$ up to $2/3$, for any fixed tolerance $0<\tau<a_*/3-a$. Thus even a positive gap is unattainable at this budget with probability tending to one. At $a=a_*$ the limiting gap is $2/3$, but convergence alone does not ensure exact attainment at finite order.
\end{proof}

For each finite graph, the local cover number $\widetilde\chi(G)$ is the minimum setting count over all positive gaps, since any list distinguishing the target from all orthogonal states has positive gap when assigned strictly positive weights. Using $1-\nu\le1$ in the lower bound in \thref{thm:square} and letting $\nu$ decrease to zero in the upper bound gives $\widetilde\chi(G)/\sqrt{n}\to a_*/3$ in probability.

\begin{corollary}[Typical maximum compatible rank]\label{sm:cor:ranklimit}
For $G\sim G(n,1/2)$, $r_{\max}(G)/\sqrt n$ converges in probability to $\sqrt{2\log_2 3}$. The same conclusion holds for uniformly random pure qubit stabilizer states.
\end{corollary}
\begin{proof}[Proof of \coref{sm:cor:ranklimit}]
By \lref{sm:lem:ranksetting} at $\nu=2/3$, $r_{\max}(G)\ge n/[s(G)/3+1]$. Since $s(G)/\sqrt n$ converges to $a_*$ by \thref{thm:square}, the lower bound follows; the upper bound follows from \lref{sm:thm:typicalmaxrank}. The discussion on uniform stabilizer states above supplies the same estimates for the uniform stabilizer ensemble.
\end{proof}

The largest squared overlap with a product of single-qubit stabilizer states equals $2^{r_{\max}(G)-n}$ by the uniform distribution of outcomes in \sref{sm:sec:model}. Consequently the logarithmic geometric entanglement~\cite{HayashiGeometric}, defined by $E_g(G)\coloneqq-\log_2\max_{\phi\text{ product}}\abs{\braket{\phi|G}}^2$, satisfies $E_g(G)\le n-r_{\max}(G)$. Together with \lref{sm:lem:ranksetting}, this gives the universal bound $(1-\nu)s(G,\nu)\ge n/[n-E_g(G)]-1$. For every fixed $\epsilon>0$, with probability tending to one, $E_g(G)\le n-\left(\sqrt{2\log_2 3}-\epsilon\right)\sqrt n$. The exact value $n-r_{\max}(G)$ concerns the restricted stabilizer-product maximization; general product states may give larger overlaps.

For comparison with Ref.~\cite{Ascoli}, $r_{\max}(G)$ is also the largest order of an edgeless vertex-minor (obtained by local complementations and vertex deletions), using the graph-state correspondence between Pauli measurements with qubit removal and these graph operations. Indeed, for a compatible group of rank $r$, choose $r$ pivot sites in its binary support vectors. Measuring the other sites leaves these $r$ qubits in a product of Pauli eigenstates because the compatible stabilizers determine their individual eigenvalues. Conversely, in any local Pauli measurement branch leaving $r$ unmeasured qubits in a product stabilizer state, their $r$ independent single-site stabilizers lift to compatible original checks, with local Clifford changes of basis absorbed into the setting. Hence \coref{sm:cor:ranklimit} matches the upper coefficient of Ref.~\cite{Ascoli}. Our proof is independent of this result.

\section{Optimal protocols for arbitrary graph states}\label{sm:sec:exactsampler}
We construct an optimal distribution and sample it exactly without enumerating its settings. An exact draw outputs one setting with precisely its probability in the optimal distribution. A connected stabilizer state here means one that does not factor across any nontrivial bipartition; equivalently, a graph in its LC class is connected. Let $C_\mu$ be the binary support code of $\caL\cap \caT_\mu$, obtained by recording one at each nonidentity site and zero elsewhere. For a binary code $C$ on sites $V$, let $r_C(S)$ be its rank after restriction to $S$, and put
\begin{align}
 \beta(C)&=(-1)^{\dim C}\sum_{S\subseteq V}(-1)^{|S|}r_C(S),\label{alg:eq:beta}\\
 W(\mu)&=2^{r_\mu-1}\beta(C_\mu)\quad(r_\mu>0),\quad W(\mu)=0\quad(r_\mu=0),\label{alg:eq:weights}\\
 b(\caL)&=\sum_\mu W(\mu).\label{alg:eq:mass}
\end{align}
The alternating rank sum is the usual matroid beta invariant~\cite{isotropic}; the following elementary identities suffice here.

\subsection{Exact setting probabilities and conditional sampling}
\begin{lemma}[Weights and conditional masses]\label{alg:lem:law}
For a connected pure qubit stabilizer state, $1\le b(\caL)\le3^{n-1}$. The probability distribution $W/b(\caL)$ attains gap $2/3$ for $n\ge2$ and gap one for $n=1$. A product across two nonempty sets has $b(\caL)=0$. If $\caL_P$ is the child stabilizer at any entangled site after provisional measurement along $P$, then $b(\caL)=\sum_P b(\caL_P)$; sample branch $P$ with probability $b(\caL_P)/b(\caL)$ and refine its setting as in \lref{lem:refinement}.
\end{lemma}
\begin{proof}[Proof of \lref{alg:lem:law}]
At length at least two, cancellation in \eref{alg:eq:beta} gives zero for a code with a zero column, a column whose deletion reduces rank, or a nontrivial direct sum. At a nonzero column whose deletion preserves rank, splitting the sum according to membership of that column gives $\beta(C)=\beta(C\setminus v)+\beta(C/v)$, where deletion punctures and contraction first imposes zero at $v$ and then punctures. The one-site nonzero code has $\beta=1$. These facts also imply nonnegativity and the product assertion.

Fix a suffix $t$. As in \lref{lem:refinement}, exactly one parent axis $Q(t)$ is active at the removed site. Its code has rank $k\ge1$ and a nonzero column there; it has no check supported solely on that site because the site is entangled. The child codes are its deletion in branch $Q(t)$ and its contraction in the other two. Their ranks are $k,k-1,k-1$, respectively (the zero-rank cases have weight zero). Deletion--contraction therefore gives
\begin{equation}
 W(Q(t),t)=\sum_P W_{\caL_P}(t).
 \label{alg:eq:push}
\end{equation}
The other two parent words with suffix $t$ have zero weight. This proves the mass recurrence and the refinement rule. Positivity follows by removing noncut vertices in a connected graph-state representation, and $b(\caL)\le3^{n-1}$ by induction.

The gap follows by induction, with the single-site protocol selecting its stabilizer eigenbasis. For a nonzero syndrome on a connected state of order at least two, if some site has no single-site Pauli representative, use \eref{alg:eq:push} at that site: every restriction is nonzero, and each positive-mass child distribution has acceptance at most $1/3$ by induction, which refinement cannot increase. Otherwise rotate the local representatives at all sites to $Z$. As they represent the same syndrome, the stabilizer contains every $Z_1Z_i$. Commutation with these $n-1$ independent checks forces the $X$ components of the remaining generator to be either all zero or all one. The first choice would give a product state, so the generator can be converted to all-$X$ by local phase rotations. This is a GHZ stabilizer. Its positive-weight words are the repetition word and the $2^{n-1}$ transverse words, with codes the even-weight and repetition codes, respectively. Both beta invariants are one: for the repetition code $r_C(S)=1$ on nonempty $S$; for the even-weight code $r_C(S)=|S|$ on proper subsets and $r_C(V)=n-1$. Substitution in \eref{alg:eq:beta} gives one in each case. Thus the weights are $2^{n-2}$ and one. The syndrome represented by local $Z$ passes only the repetition word, with probability $1/3$. This proves the gap.
\end{proof}

\subsection{Proof of \pref{pro:exactsynthesis}: exact sampling and list construction}
A provisional history consists of axes at the first $n-1$ sites in a fixed order; it is successful if every conditional state before the final singleton is connected. The mass recurrence implies that there are exactly $b(\caL)$ successful histories, and their uniform distribution, with backward refinement, gives $W/b(\caL)$. All connectivity tests and refinements take polynomial time by stabilizer elimination.

\begin{proposition}[Exact first draw on arbitrary graphs]\label{alg:thm:universal}
For a connected graph on $n\ge2$ sites, the exact sampler uses polynomial space and expected $3^{n-1}\poly(n)/b(\caL)\le(3/2)^{n-2}\poly(n)$ bit operations per draw.
\end{proposition}
\begin{proof}
At least two of the three local Pauli projections at any entangled site of a connected stabilizer state leave connected children. To see this, work in a graph-state representation and suppose the $Z$ child $G-v$ is disconnected. Each component contains a neighbor of $v$, and local complementation at $v$ connects all neighbors from different components. Every nonneighbor still reaches a neighbor through a path with only nonneighbors internally, so the $Y$ child is connected. Local complementation at any neighbor of $v$ preserves the $Z$ line at $v$, interchanges $X,Y$ there, and changes edges of $G-v$ only inside that component. Hence the other transverse child is also connected. Any disconnected axis can be converted to $Z$ by local complementations at $v$ and a neighbor. All three children of a connected two-site state are singletons. Thus $b(\caL)\ge3\times2^{n-2}$ and a uniform provisional history is successful with probability at least $(2/3)^{n-2}$. Rejection sampling until success proves the time bound; the tableaux and history need only polynomial space.
\end{proof}

\begin{proof}[Proof of \pref{pro:exactsynthesis} and its list-construction bound]
\pref{alg:thm:universal} gives the per-draw bound. Enumerating all $3^{n-1}$ provisional histories, retaining the successful ones and counting their backward-refined words, constructs the exact distribution deterministically; the counts have $\caO(n)$ bits. On disconnected inputs take products of the component distributions, using the eigenbasis at isolated sites. A nonzero syndrome is then nonzero on at least one component. The product support is at most $3^{n-1}$, and the total bit complexity is as stated.

For the average-case claim consider uniform $m$-site Lagrangians. Define $R(\caL)=3^{m-1}/b(\caL)$ on connected inputs and zero otherwise. For a cut of sizes $j,m-j$, the probability of a product stabilizer is $N_jN_{m-j}/N_m\le3\times2^{-j(m-j)}$, where $N_m=\prod_{i=1}^m(2^i+1)$. Summing over cuts gives disconnected probability $\caO(m^2 2^{-m})$. For a prescribed axis and an outcome with nonzero target probability, the unsigned child $\caL_P$ is well defined and independent of the outcome. It is uniform on the remaining sites for uniform $\caL$, since conditional projection is equivariant under all symplectic transformations on those sites, which act transitively on their Lagrangians.

On a connected input with all three children connected, the mass recursion and the harmonic--arithmetic mean inequality give $R(\caL)=3/\sum_P R(\caL_P)^{-1}\le\sum_P R(\caL_P)/3$. Otherwise use the worst-case bound in \pref{alg:thm:universal} (or $R(\caL)=0$ on a disconnected input). Averaging and bounding the probability of any disconnected child by $\caO(m^2 2^{-m})$ gives
\begin{equation}
 \E R(\caL)\le\E R(\caL_P)+\caO\left(m^2(3/4)^m\right).
\end{equation}
Summing over $m$ yields $\E R(\caL)=\caO(1)$. Transversality costs a factor less than three and removing diagonal phases preserves the number of successful histories. Disconnected graphs have probability $\caO(n^2 2^{-n})$ and their component samplers use at most $n(3/2)^n$ trials in expectation, so the total mean is bounded uniformly. Each trial takes polynomial bit time. The expectation includes both the input graph, including atypical and disconnected graphs, and the internal randomness of the sampler.
\end{proof}

\section{Efficient construction of optimal protocols for uniform random graphs}\label{sm:sec:algorithms}

\subsection{Construction with exact local repair}

For the Monte Carlo construction of optimal protocols in \pref{pro:typicalsampler}, we sample a primary list that rejects nonlocal syndromes (nonzero syndromes not represented by any single-site Pauli error) with probability above $2/3$, then add a small repair list to make all local-axis probabilities exactly $1/3$.

For each of $s_0$ independent primary settings, draw $T$ successive uniform compatible checks (including the identity) and assign their nonidentity axes. A previously assigned axis remains fixed. Complete the unassigned sites using the balanced distribution of \lref{sm:lem:repairhull} if the residual state has no product sites, or any fully active completion otherwise. This preserves earlier checks, makes the completed word fully active, and gives uniform marginals on good residual states. To sample the rational completion distribution exactly, write the probabilities as integer weights divided by their total and draw a uniform integer below that total by rejection of out-of-range bit strings. Each trial succeeds with probability at least $1/2$; capping at $2n$ trials adds failure at most $2^{-2n}$ per completion draw. Uniform binary subspace draws require only fair bits and binary elimination. Repair uses at most $2n$ settings with weight at most a chosen budget $\alpha$. If the primary acceptance of nonlocal syndromes is at most $(1/3-\alpha)/(1-\alpha)$, the repaired protocol is optimal.

We first work with a uniform $n$-site binary Lagrangian $\caL$. Conditioning on transversality to the all-$Z$ word costs a probability factor less than three, as in \sref{sm:sec:typical}; removing the diagonal of its symmetric graph matrix by phase gates gives $G(n,1/2)$. The estimates depend only on preservation of the sampled checks and uniform marginals of the good completions. These properties are invariant under local Clifford axis permutations. In a sampling round the compatible subgroup projects onto the pure conditional stabilizer on the unassigned sites, and a uniform member projects to a uniform check. For uniform $\caL$, this child stabilizer is uniform given the history of projected checks: all past projected checks have trivial factors on the still-unassigned sites, so arbitrary symplectic transformations on these sites preserve the history and act transitively on the child Lagrangians. With $m$ remaining sites, the next check is zero with probability $2^{-m}$ and otherwise uniform on the $4^m-1$ nonzero physical labels. Its distribution differs from independent uniform four-label choices by total variation at most $2^{-m}$. Couple these draws to independent thinning by survival probability $1/4$ at each round, up to the first divergence. The coupling decision uses only the history of projected checks and fresh randomness, not additional information about the residual stabilizer. Thus conditioning on agreement up to that point leaves the same uniform child distribution.

\subsection{Acceptance of the initial list}

\begin{lemma}[Finite conditional-stabilizer estimates]\label{sm:lem:finitechildren}
For a uniform $m$-site Lagrangian with $m\ge1536$, except with probability $2^{-m/20}$:
\begin{enumerate}
\item no nonzero stabilizer has weight at most $m/6$;
\item every error coset has at most $2^{m\{\max[0,F(k/m)-1]+1/16\}}$ representatives of weight at most $k$, for $k\le3m/4$, where $F(a)=H_2(a)+a\log_2 3$;
\item the subgroup $\caL[S]$ supported on any $S$ of size at most $m/2$ has dimension at most $\lceil3\sqrt{m}/2\rceil$.
\end{enumerate}
\end{lemma}
\begin{proof}[Proof of \lref{sm:lem:finitechildren}]
The first property fails with probability at most $2^{-0.08m}(m+1)$ since $F(1/6)<0.92$. For the second, use the affine-tuple count in \eref{sm:eq:cosetmom} with $r=32$. A coset containing more than the stated threshold $M\ge2^{m/16}>2^{33}$ supplies at least $(M/2)^{33}$ tuples. Markov and the union over radii give failure at most $2^{34\log_2(m+1)+529-(33/16-1)m}$. For the third, count all $r$-spaces on $2|S|$ binary coordinates, at most $4\times2^{r(2|S|-r)}$; each isotropic one is contained in $\caL$ with probability at most $2^{-rm+r(r-1)/2}$. At $r=\lceil3\sqrt{m}/2\rceil$ the union bound over $S$ is at most $4\times2^{m-r(r+1)/2}$. Each of these bounds is below $2^{-m/16}$ at $m=1536$ and thereafter (divide the logarithmic inequalities by $m$). Their sum is at most $2^{-m/20}$.
\end{proof}

\begin{lemma}[Downward syndrome-distance transitions]\label{sm:lem:fintransition}
Suppose the initial stabilizer has the properties in \lref{sm:lem:finitechildren}. Fix a positive integer $d_{\rm cut}<m/12$ and draw a uniform check $g$. Survival means that the syndrome vanishes on every compatible check supported entirely on the newly assigned sites, so that it defines a character of the conditional stabilizer. The joint probability of survival and inducing a child syndrome of distance below $d_{\rm cut}$, including zero, is at most $2^{-d_{\rm cut}}+\zeta_m$ when the initial distance is at least $d_{\rm cut}$. If the initial distance is below $d_{\rm cut}$ and its unique short representative conflicts with a newly assigned axis, the joint probability of this conflict, survival, and a child syndrome of distance below $d_{\rm cut}$ is at most $\zeta_m$. Here the remainder probability $\zeta_m\le2^{-m/128}$ for $d_{\rm cut}=9$, $m\ge1536$, and also for $d_{\rm cut}=\caO(\log m)$ at sufficiently large $m$. For $d_{\rm cut}=10$ and $m\ge1536$ we have $\zeta_m\le2^{-14}$.
\end{lemma}
\begin{proof}[Proof of \lref{sm:lem:fintransition}]
Let $\caT_S$ be the binary span of the single-site Pauli factors of $g$ on $S=\supp(g)$. The compatible subgroup is $\caL\cap\caT_S^\perp$, whose symplectic orthogonal complement is $\caL+\caT_S$ by symplectic duality. A surviving syndrome vanishes on $\caL\cap \caT_S$, the kernel of restriction of $\caL\cap\caT_S^\perp$ to the unassigned sites. Therefore a child representative of weight below $d_{\rm cut}$, extended by identities on $S$, induces the original character on $\caL\cap\caT_S^\perp$. Its difference from an original representative, using the same extension, belongs to $\caL+\caT_S$, so that original coset contains a representative $E$ which agrees with local factors of $g$ or is trivial on $S$. Adding $g\in\caL$ interchanges the matching and identity factors on $S$, so one of these two representatives has at most $|S|/2$ nonidentity factors there; hence $E$ can be chosen of weight $h\le m/2+d_{\rm cut}$. On its support fewer than $d_{\rm cut}$ factors of $g$ are identities, and all other factors match $E$.

For a fixed representative of weight $h$ and support $S$, every specified restriction of $g$ to $S$ has probability at most $2^{-2h+\dim \caL[S]}$, by symplectic duality for the projection. When $h\le m/12$, the projection is full and there is at most one such representative in the coset, by the distance property. If the original distance is at least $d_{\rm cut}$, the probability of this short witness is at most $2^{-h}\le2^{-d_{\rm cut}}$, allowing identity or matching axes. In the conflicting short-error case its unique short representative cannot be a witness.

For $m/12<h\le m/2+d_{\rm cut}$, at most $(m+1)^{d_{\rm cut}-1}$ projection patterns occur. Write $a=h/m$. For $h\le m/6$, the supported subgroup is trivial, and the exponent of the coset count times the projection probability is at most $m(1/16-1/6)$, since $F(a)<1$. For $h>m/6$, remove at most $d_{\rm cut}$ extra sites to obtain $\dim \caL[S]\le\lceil3\sqrt{m}/2\rceil+2d_{\rm cut}$. On these shells the exponent before this supported-rank contribution is at most $m[1/16+\log_2(7/8)]$: when $F(a)\le1$ use $2a>1/3$, otherwise use $F(a)-1-2a\le\log_2(7/8)$. Thus after counting the patterns and summing over all $m+1$ radii, the total probability of a long witness is at most
\begin{equation}
 2^{-(1/6-1/16)m+d_{\rm cut}\log_2(m+1)}
 +2^{-[\log_2(8/7)-1/16]m+\lceil3\sqrt{m}/2\rceil+2d_{\rm cut}+d_{\rm cut}\log_2(m+1)} .
\end{equation}
For $d_{\rm cut}=9$ at $m=1536$, both exponents are below $-m/64$, even with the ceiling replaced by $3\sqrt m/2+1$. The normalized upper bounds decrease with $m$, so the sum is below $2^{-m/128}$ on this range. For $d_{\rm cut}=10$ at $m=1536$, the exponents are less than $-54$ and $-14.04$ using $\lceil3\sqrt m/2\rceil\le3\sqrt m/2+1<60$; the sum of the powers is below $2^{-14}$ and the smooth exponents decrease thereafter. For $d_{\rm cut}=\caO(\log m)$ the overheads are $o(m)$, giving $\zeta_m\le2^{-m/128}$ eventually.
\end{proof}

\begin{lemma}[Two-check acceptance]\label{sm:lem:pairbound}
For a uniform $m$-site Lagrangian, $m\ge384$, except with probability $2^{-m/20}$, every nonzero error of distance $d$ passes two successive compatible uniform checks with probability at most
\begin{equation}
 \frac14+\frac12\left(4^{-d}+2^{-11}\right).
 \label{sm:eq:pairbound}
\end{equation}
This event also entails the absence of nonzero stabilizers of weight at most $m/6$.
\end{lemma}
\begin{proof}[Proof of \lref{sm:lem:pairbound}]
As in \lref{sm:lem:finitechildren}, the minimum-weight condition and the supported-rank bound $\dim \caL[S]\le r\coloneqq\lceil3\sqrt m/2\rceil$ for $|S|\le m/2$ fail with probabilities at most $2^{-0.08m}(m+1)$ and $4\times2^{-m/8}$. For a given first check $g$, the second check is uniform in the subgroup compatible with its nonidentity axes. It passes a nonzero error with probability $1/2$, unless the error character vanishes on this subgroup. As in \lref{sm:lem:fintransition}, the annihilator of the subgroup $\caL\cap \caT_S^\perp$ is $\caL+\caT_S$, with $\caT_S$ spanned by the local factors of the first check. Hence in the exceptional case the coset contains a restriction of $g$ to a set of sites, and the first check passes as well. Thus the acceptance probability after two checks is $1/4$ plus half the probability of such a restriction.

Adding $g$ if necessary, the restriction has weight at most $m/2$. There is at most one representative of weight at most $m/12$, and its probability of being a restriction is $4^{-d}$ by full local projection. For longer representatives, the probability of a specified restriction of weight $h$ is at most $2^{r-2h}$. Put $f(g)=4^{-\wt(g)}\indic_{\{\wt(g)>m/12\}}$, so its total mass is at most $(7/4)^m$ and its maximum at most $2^{-m/6}$. A coset of mass greater than $v=2^{-r-11}$ supplies affinely independent ordered $17$-tuples of total product mass at least $(v/2)^{17}$, since $2^{16-m/6}\le v$. The tuple differences span a $16$-space, so the probability of lying in one coset of $\caL$ is at most $P_{m,16}\le2^{-16m+120}$ by \eref{sm:eq:lagcontain}, with $\binom{16}{2}=120$ in the exponent. The union bound on cosets from this weighted tuple count is at most
\begin{equation}
 2^{m-17[m\log_2(8/7)-r-12]+120}.
\end{equation}
At $m=384$, $r\le31$ and $2^{16-m/6}\le2^{-r-11}$. Each of the three failure bounds is below $2^{-m/20}/3$ there and the smooth upper bounds, divided by $2^{-m/20}$, decrease thereafter. The probability of a long restriction on every good input is at most $2^rv=2^{-11}$.
\end{proof}

\begin{lemma}[Finite acceptance and marginal estimates]\label{sm:lem:finaccept}
For $n\ge8192$, use four random compatible checks followed by balanced completion. Except on a set of inputs of probability at most $\zeta_{\rm acc}(n)/p_0$, with $p_0=1/1000$ and
\begin{equation}
 \zeta_{\rm acc}(n)=2\times2^{-n/20}+2\rme^{-n/512}+2\times2^{-3n/16}+2\times2^{-3n/1280},
\end{equation}
the acceptance probabilities under the sampling distribution for errors with distances $2$, $3$--$9$, and at least $10$ are bounded by $0.155$, $0.10$, and $0.0657$, respectively. Put $\eta_{\rm ax}=1/2000$. Except on a set of inputs of probability at most $\zeta_{\rm ax}(n)/\eta_{\rm ax}$, where $\zeta_{\rm ax}(n)=2(1+n/128)\exp(-n/512)$, the local-axis marginals of this distribution differ from $1/3$ by at most $\eta_{\rm ax}$.
\end{lemma}
\begin{proof}
Put $d_{\rm cut}=10$. Require \lref{sm:lem:finitechildren} at the first two pre-round states and \lref{sm:lem:pairbound} initially and after two rounds, and require residual orders at least $3n/(4\times4^j)$, $j=1,2$, under thinning. The first two pre-round orders are thus at least 1536 and the order after two checks at least 384. The joint bad probability, averaged over the input and sampling trajectory, is bounded by $\zeta_{\rm acc}(n)$. Initially the two lemma failures cost at most $2\times2^{-n/20}$. The binomial lower-tail bound at fractional deficit $1/4$ costs at most $2\exp(-n/512)$ for the two residual orders. The pre-round orders are at least $3n/16$, so the first two coupling failures cost at most $2\times2^{-3n/16}$. The child-state tests cost at most $2\times2^{-3n/1280}$ because the smallest relevant order is $3n/64$. Markov gives a common good-input event with conditional bad probability at most $p_0$. In bounding acceptance on the remaining trajectories, every survival estimate is applied to the joint event of survival and the required good conditions, not to the distribution conditioned on future good conditions.

Write $b_2(d)=1/4+(4^{-d}+2^{-11})/2$ and $\zeta=2^{-14}$. A high-distance error that stays at distance at least $d_{\rm cut}$ through the first two rounds survives those two fair checks with probability at most $1/4$; the last two checks then have acceptance at most $b_2(d_{\rm cut})$. A downward transition in either of the first two rounds costs at most $2^{-d_{\rm cut}}+\zeta$. By \lsref{sm:lem:fintransition}{sm:lem:pairbound}, its acceptance is at most $b_2(d_{\rm cut})/4+2(2^{-d_{\rm cut}}+\zeta)+p_0<0.0657$.

For a short error, before the first axis conflict its unique representative restricts to its unassigned factors. On good states the projection onto this short support is full, permitting coupling of its factors to independent uniform labels until a conflict or a bad trajectory. After two rounds each factor is correctly resolved with probability $1/4+(1/4)^2=5/16$, or unassigned with probability $1/16$, in the virtual process; the other trajectories have conflicts. Using the prefix acceptance bound $b_2(d)$, the baseline for the last two checks is $b_2(d)/4$. A no-conflict trajectory with all factors resolved adds at most $3(5/16)^d/4$; those with $r\ge1$ remaining add at most $4^{-r}/2+2^{-12}$. The latter binomial sum for the $4^{-r}/2$ terms (choose the $r$ surviving factors among the $d$ initial ones) equals $[(21/64)^d-(5/16)^d]/2$. A conflicting trajectory that survives and has residual distance below $d_{\rm cut}$ after the first two rounds must have undergone a downward transition, with total cost at most $2^{-d_{\rm cut}}+2\zeta$; other conflicting trajectories add at most $4^{-d_{\rm cut}}/2+2^{-12}$ relative to the baseline. Together (count the common $2^{-12}$ only once) this gives
\begin{equation}
 p_d\le\frac{b_2(d)}4+\frac14(5/16)^d+\frac12(21/64)^d+2^{-12}+4^{-d_{\rm cut}}/2+2^{-d_{\rm cut}}+2\zeta+p_0.
\end{equation}
This decreases with $d$ and is below $0.155,0.10$ at $d=2,3$, respectively.

For the marginal estimate the joint probability (averaged over a uniform residual stabilizer) of a coupling failure or a product site at order $m$ is at most $(1+3m)2^{-m}$: coupling costs at most $2^{-m}$, and there are $3m$ possible nonzero single-site stabilizers, each contained with probability $1/(2^m+1)$. At stage $j\ge1$, the ideal order has distribution $\Bin(n,4^{-j})$ and mean $m_j=4^{-j}n$; the binomial generating function bounds this term by $(1+2m_j)\exp(-m_j/2)$. Summing for $j=1,\ldots,4$ and including the initial term gives $\zeta_{\rm ax}(n)$, since the smallest mean is $n/256\ge32$ and consecutive means differ by factors of four. On each good pre-round state the projection onto any single remaining site is full. Thus, for a fixed input, its local labels can be coupled to uniform draws up to the first bad state, and good final completion has uniform marginals. Markov at threshold $\eta_{\rm ax}$ on the whole bad trajectory proves the simultaneous marginal bound.
\end{proof}

\subsection{Efficient repair of local-axis probabilities}

We need a polynomial-time way to find configurations in directions that compensate errors in the local marginal probabilities. The next two lemmas establish this without enumerating all measurement settings.

\begin{lemma}[Weighted response to a list of errors]\label{sm:lem:weightedresponse}
Given a pure qubit stabilizer state and an explicit finite list of nonzero stabilizer characters with nonnegative rational prices, one can construct a fully active word that accepts at most one third of the total price, in polynomial bit time in the state and list sizes.
\end{lemma}
\begin{proof}[Proof of \lref{sm:lem:weightedresponse}]
Use the single-site refinement of \lref{lem:refinement}, following only one branch. At a product site choose its stabilizer axis, discard prices of errors rejected there and restrict the others to the child. At an entangled site let $c_P$ be the total price of the syndrome along local axis $P$, $c^*=\max_P c_P$, and $c_{\rm rem}$ the price of the remaining syndromes. Choose a provisional axis $P$ minimizing $c_P$. Restrict the remaining syndromes to the child (all are nonzero), and add a price $c^*-c_P$ to the child syndrome of a local error transverse to $P$. This probe is nonzero. By induction obtain a child word accepting at most $\left(c_{\rm rem}+c^*-c_P\right)/3$ of the combined price. Refine $P$ to the active axis $Q$. Previously compatible checks are preserved. The local contribution is at most $c_P+\left(c^*-c_P\right)\indic_{\{Q\ne P\}}$, and the probe passes whenever $Q\ne P$. Hence the accepted total is at most
\begin{equation}
 c_P+\frac{c_{\rm rem}+c^*-c_P}{3}\le\frac{c_{\rm rem}+\sum_P c_P}{3}.
\end{equation}
All sites remain active because the child checks lift and the refined site has a nontrivial compatible check. The one-site case is immediate, and each step adds at most one price record. All restrictions, axis choices and refinements use binary elimination and rational sums, so the cost is polynomial.
\end{proof}

Use the rational axis contrasts $z(X)=(1,0)$, $z(Y)=(0,1)$, and $z(Z)=(-1,-1)$ (put $z(I)=0$ for an unassigned site). In the following directional maxima $P$ ranges over $X,Y,Z$. For a setting $\mu$, let $z_\mu\in\R^{2n}$ be the concatenation of its local contrast vectors $z(\mu_i)$. Define $H(u)=\sum_i\max_P u_i\cdot z(P)$ for direction $u=(u_1,\ldots,u_n)$ with two coordinates per site. This is the support function of the product of the local triangles; $H(u)\ge\sum_i\left(\abs{u_{i1}}+\abs{u_{i2}}\right)/3$. The contrast of a uniform local-axis distribution is zero, and conversely.

\begin{lemma}[Uniform directional response on random graphs]\label{sm:lem:repairresponse}
For $n\ge8192$, except with probability $\exp(-n/300)$ over uniform Lagrangians, a randomized polynomial-time response returns a fully active word with $u\cdot z_\mu\ge H(u)/3$ with probability at least $1/64$ per trial, for every rational direction $u$.
\end{lemma}
\begin{proof}
Partition the sites into three fixed sets $S$ of nearly equal size. With failure at most $4\times2^{-n/8}$, the proof of the supported-rank estimate in \lref{sm:lem:finitechildren} gives $\dim \caL[T]\le r_0=\lceil3\sqrt n/2\rceil\le n/32$ for $|T|\le n/2$. Also require $\wt(h|_{S^c})>n/32$ for every $0\ne h\in \caL$ and each of the three sets. Counting physical vectors and using the one-vector containment probability, this fails with probability at most $3\times2^{2-n/12}(n+1)$: indeed $r=|S|\le n/3+1$ and $F(n/[32(n-r)])\le F(1/20)<3/8$. In particular projection onto $S$ and any four further sites is full.

Fix a prescribed nonzero-axis pattern on $S$ and let $\caA$ be its affine fiber in $\caL$, of size $2^{n-2r}$. If the child after measuring the nonzero factors of $g\in\caA$ has a product site $i$, some $h\in \caL$ has $h_i\ne0=g_i$ and all other factors either zero or equal to those of $g$, by lifting the one-site stabilizer. Both $h$ and $h+g$ are witnesses. For fixed $h$, let $T$ be its support outside $S$, of size $t>n/32$. The direction space of $\caA$ is $\caL[S^c]$, of dimension $n-2r$. Its projection onto $T$ has kernel $\caL[(S\cup T)^c]$, hence rank $2t-\dim \caL[S\cup T]\ge\min\{2t,n-2r\}-r_0\ge n/32$, using $\dim \caL[U]=2|U|-n+\dim \caL[U^c]$, which follows by rank-nullity and symplectic duality on the projection onto $U$. Indeed, the orthogonal complement of this projection inside the space of Pauli labels on $U$ is $\caL[U]$, while its kernel is $\caL[U^c]$. For a witnessing $g$, its factors on $T$ equal those of $h$ except at the product site, where the factor is zero. Hence this $h$ witnesses at most a fraction $2^{-n/32}n$ of $\caA$.

If the bad fraction of $\caA$ is at least $1/24$, choose five ordered witness pairs with all ten vectors independent. Given the previous span $W$, exclude $g\in W$ and $g$ having a witness in $W\setminus\{0\}$, at a cost at most $2^{10}[2^{-(n-2r)}+2^{-n/32}n]<1/48$. Since $h+g$ is also a witness, every selected pair adds two dimensions. There are at least $(|\caA|/48)^5$ such tuples. The ambient pair count is at most $3\times2^r7^{n-r-1}n$: two choices for $h$ at each site of $S$, three at the exceptional site, and seven choices for the pair elsewhere. Ten independent vectors have containment probability at most $2^{-10n+45}$. Thus the union over all three sets and patterns costs at most
\begin{equation}
 3\times3^{\lceil n/3\rceil}2^{45}\left[\frac{144n}{7}\left(\frac78\right)^{n-\lceil n/3\rceil}\right]^5
 \le2^{74-n/10}n^5<2^{-n/16}.
\end{equation}
Each preliminary failure is also below $2^{-n/16}$, and their sum is below $\exp(-n/300)$.

Choose the set $S$ maximizing its contribution to $H(u)$, prescribe its maximizing axes, and sample $g$ uniformly in $\caA$. Outside $S$ the contrast summands are centered and four-wise independent. Write $\varphi_i=u_i\cdot z(g_i)$ for the contrast at site $i\notin S$, where $g_i$ is its local Pauli factor. For each $i\notin S$, the four equiprobable values of $\varphi_i$ are $0,a,b,-a-b$, where $a=u_{i1}$ and $b=u_{i2}$. Direct expansion gives $\E \varphi_i^4=2(\E \varphi_i^2)^2$. By four-wise independence and centering, their sum $\varphi=\sum_{i\notin S}\varphi_i$ satisfies
\begin{equation}
 \E \varphi^4=\sum_{i\notin S}\E \varphi_i^4+6\sum_{\substack{i<j\\i,j\notin S}}\E \varphi_i^2\E \varphi_j^2\le3(\E \varphi^2)^2.
\end{equation}
 If $\sigma^2=\E \varphi^2>0$, Hölder gives $\E|\varphi|\ge\sigma/\sqrt3$, and Cauchy--Schwarz gives $\Pr(\varphi>0)\ge(\E \varphi_+)^2/\sigma^2\ge1/12$. At zero variance $\varphi=0$ surely. With probability at least $1/12-1/24$, $\varphi\ge0$ and the child has no product sites. The weighted response of \lref{sm:lem:weightedresponse} on that child assigns price $\max_P u_i\cdot z(P)-u_i\cdot z(P)$ to each local-axis syndrome. If the same syndrome occurs at different sites, add its prices. The three prices at site $i$ sum to $3\max_P u_i\cdot z(P)$, because $\sum_P z(P)=0$. A fully active word accepts exactly the error having its measured axis there. Its accepted price is at most one third of the total, so the completed sites contribute nonnegatively to the contrast. Lifting preserves activity. Thus the full word has contrast at least $H(u)/3$. On a failed trial choose any active completion. All operations take polynomial bit time.
\end{proof}

\begin{lemma}[Exact balancing by directional responses]\label{sm:lem:repairhull}
For any pure qubit stabilizer state with no product sites, one can deterministically construct in polynomial bit time a distribution over fully active settings with uniform local-axis marginals, using at most $2n+1$ settings. On the good inputs of \lref{sm:lem:repairresponse}, the same separation-based construction realizes any rational contrast vector $t$ in $1/3$ times the product of local axis triangles, with failure at most $\exp(-n)$.
\end{lemma}
\begin{proof}[Proof of \lref{sm:lem:repairhull}]
It suffices to have an oracle which, for each rational direction $u$, returns an active word with $u\cdot(z_\mu-t)\ge0$. In the first assertion take $t=0$ and apply \lref{sm:lem:weightedresponse} with prices $\max_P u_i\cdot z(P)-u_i\cdot z(P)$ on the local errors, as in the proof of \lref{sm:lem:repairresponse}. In the second assertion, the response in \lref{sm:lem:repairresponse} satisfies $u\cdot(z_\mu-t)\ge0$ with probability at least $1/64$.

For completeness, recover the convex combination by rational LP feasibility with a separation oracle~\cite{Schrijver}. Put $d_0=2n$ and let $Q_0$ be a common denominator of $t$. For any finite subset of the integer contrast vectors, if $t$ lies outside its convex hull, its distance to that hull is at least $1/\left[Q_0(4d_0)^{d_0}\right]$. Indeed the nearest point is the projection onto its minimal face's affine span; using affinely independent vertices, the determinant of their difference Gram matrix is a positive integer at most $(4d_0)^{d_0}$. This bounds the denominator of each nonzero coordinate difference from $t$.

Thus if the collected hull misses $t$, there is a direction $u$ satisfying $u\cdot(z_\mu-t)\le-1$ for every collected word and $\norms{u}_\infty\le Q_0(4d_0)^{d_0}$ (take the displacement $t-y$ from the nearest point $y$, divided by its squared norm). Consider this bounded rational feasibility system for all active words. At every query inside the box our response oracle supplies a violated constraint; outside the box, return a violated box constraint. Exact separation-based LP feasibility terminates in polynomially many queries in the dimension and coefficient bit lengths. Record the words supplied. Each separating constraint returned by the oracle belongs to the system defined by these words and the box. The same deterministic feasibility procedure with the recorded oracle answers therefore certifies infeasibility of this smaller system. The recorded hull therefore contains $t$. A rational primal LP gives a convex combination with at most $d_0+1$ positive probabilities.

For randomized responses cap each query at $64(n+1+\lceil\log_2 \ell_{\rm qry}\rceil)$ trials, where $\ell_{\rm qry}$ is a polynomial upper bound on the number of feasibility queries. The chance of exhausting any cap is at most $\exp(-n)$ by a union bound, and every computation, even on an unsuccessful input, has polynomial bit time.
\end{proof}

\subsection{Proof of \pref{pro:typicalsampler}: setting count and confidence}
\begin{proposition}[Explicit finite-size construction]\label{sm:pro:typicalfinite}
For $G\sim G(n,1/2)$ and $n\ge9000$, a randomized polynomial-time algorithm constructs an optimal protocol with at most $6n$ settings, with probability at least $1-\exp(-n/4000)$.
\end{proposition}

\begin{proof}[Proof of \pref{pro:typicalsampler} and \pref{sm:pro:typicalfinite}]
\emph{Sparsifying the repair list.} Let $\bar z_0$ be the empirical mean contrast of the primary settings. If $\bar z_0=0$, no repair is needed. Otherwise \lref{sm:lem:repairhull} realizes $t=-(1-\alpha)\bar z_0/\alpha$ for the repair budget $0<\alpha<1/3$. On its finite list maximize $\vartheta\ge0$ subject to $\sum_jp_jz_{\mu_j}=-\vartheta \bar z_0$, $\sum_jp_j=1$, and $p_j\ge0$. The rational LP is bounded since $\bar z_0\ne0$ and feasible at $\vartheta=(1-\alpha)/\alpha>0$. Its $2n+1$ equalities allow at most $2n+1$ positive variables at an optimal vertex; one is $\vartheta$, leaving at most $2n$ settings. The repair weight $\alpha'=1/(1+\vartheta)\le\alpha$ gives zero combined contrast and only improves the bound $q+\alpha(1-q)$ for primary acceptance $q\le1$. This step has polynomial bit complexity.

\emph{Explicit guarantee.} Take $s_0=4n$, $\alpha=107/1000$, $q=(1/3-\alpha)/(1-\alpha)$ and $p_*=1/3+\alpha/[9(1-\alpha)]$. If every primary local-axis frequency $f_P$ (at each site, for each axis $P$) is at most $p_*$, the repair contrast $-(1-\alpha)\bar z_0/\alpha$ lies in one third of the product of the local triangles, so \lref{sm:lem:repairhull} and sparsification apply. Indeed the corresponding barycentric coordinates after scaling by three are $1/3-3(1-\alpha)(f_P-1/3)/\alpha\ge0$.

On the good input of \lref{sm:lem:finaccept}, the high-distance Chernoff margin $4(\ln2)D_2(q\Vert0.0657)-\ln2$ exceeds $1/256$. The short-distance unions $(3n)^2\exp[-8n(q-0.155)^2]$ and $(3n)^{10}\exp[-8n(q-0.10)^2]$ are below $\exp(-n/300)$, as is the high-distance union. For local-axis frequencies put $p=1/3+\eta_{\rm ax}$, so $p<p_*<1/2$. The entropy lower bound $(\ln2)D_2(p_*\Vert p)\ge(p_*-p)^2/[2p_*(1-p_*)]$ gives
\begin{equation}
 3n\exp\left[-\frac{4n(p_*-p)^2}{2p_*(1-p_*)}\right]<0.56\exp(-n/4000).
\end{equation}
This bound is conditional on a good input. Allowing a factor three for transversality, the remaining normalized failure bounds are
\begin{equation}
 3\zeta_{\rm acc}(n)/p_0<0.029\rme^{-n/4000},\quad
 3\zeta_{\rm ax}(n)/\eta_{\rm ax}<0.19\rme^{-n/4000},\quad
 18\rme^{-n/300}<0.001\rme^{-n/4000}.
\end{equation}
The last term includes the two sampling bounds for short errors, the sampling bound for errors of large distance, the failure bound for the directional response, the caps on repair trials, and the cap on rational sampling $4\times2^{-2n}n$. These inequalities follow by direct evaluation using rational logarithm bounds at $n=9000$ and monotonicity of the normalized bounds thereafter. The total failure is below $\exp(-n/4000)$. On success all local errors pass with probability $1/3$, and the other acceptances are at most $(1-\alpha')q+\alpha'\le1/3$. The setting count is at most $4n+2n=6n$.

\emph{Asymptotic guarantee.} Take $s_0=\lceil25n/\lceil\log_2 n\rceil\rceil$, $\alpha=1/\max\{4,\lceil\log_2 n\rceil\}$, $T=\lfloor(\log_2 n)/8\rfloor$, and $d_{\rm cut}=\lceil\log_2 n\rceil$. The ideal residual order has mean at least $n^{3/4}$ through these rounds, and stays above $n^{3/4}/2$ except with probability $\exp\left[-\Omega\left(n^{3/4}\right)\right]$. Coupling, minimum-distance and coset conditions, and Markov transfer cost $\exp\left[-\Omega\left(n^{3/4}\right)\right]$. By \lref{sm:lem:fintransition}, the acceptance probability for errors of large distance is at most $2^{-T}+2^{-d_{\rm cut}}T$ plus exponentially small errors, and hence is $\caO\left(n^{-1/8}\right)$. For short nonlocal errors the no-conflict probability is at most $\left(1/3+2\times4^{-T}/3\right)^2$: the single-factor probability is $4^{-T}+\sum_{j=1}^T4^{-j}$, and there are at least two factors. A first conflict at round $j\ge2$ requires that a factor remain unassigned and that no factor conflicted in the first $j-1$ rounds. In the independent trials this probability is at most $4^{1-j}d\left(1/3+2\times4^{1-j}/3\right)^{d-1}\le4^{1-j}$, since $2^{1-d}d\le1$; for $j=1$ use one. The remaining high-distance fair checks pass with probability at most $2^{j-T}$, apart from downward transitions. Hence the conflicting contribution is at most $4\times2^{-T}+2^{1-d_{\rm cut}}T$ plus exponentially small errors. The acceptance probability for short nonlocal errors is thus at most $1/9+o(1)$. Balanced completion yields marginal deviations $\exp\left[-\Omega\left(n^{3/4}\right)\right]$.

The primary threshold is $q=(1/3-\alpha)/(1-\alpha)=1/3-o(1)$; the high-distance Chernoff exponent per draw in bits is at least $(1/24-o(1))\log_2 n$, sufficient for the union over $2^n$ syndromes. The short-distance count is $2^{\caO(\log^2 n)}$, giving sampling error $\exp[-\Omega(n/\log n)]$. Marginal deviations of order $\alpha$ suffice for repair, with sampling error $\exp\left[-\Omega\left(n/\log^3 n\right)\right]$. Repair as above gives at most $2n+s_0$ settings with the claimed asymptotic probability. Since $\lceil\log_2 n\rceil\ge\log_2 n$, this is at most $2n+\lceil25n/\log_2 n\rceil$, as stated in \pref{pro:typicalsampler}. All computations involve polynomially many stabilizer eliminations, rational feasibility and capped random draws. Failed marginal tests, empty affine sets, or exhausted caps cause an abort. The success probability is over the random graph and internal randomness. Feasibility alone does not certify the gap on an arbitrary graph. The spanning criterion in \aref{app:readout} can certify an output a posteriori by testing subsets whose total weight exceeds $1/3$, but in general this check can require exponentially many subsets.
\end{proof}

The same asymptotic proof with $T=\lfloor\beta\log_2 n\rfloor$, $0<\beta<1/2$, gives high-distance acceptance $\caO(n^{-\beta})$ and a common good-input failure $\exp[-\Omega(n^{1-2\beta})]$, because the smallest residual order is of order $n^{1-2\beta}$. The Chernoff exponent per draw is at least $(\beta/3-o(1))\log_2 n$. Hence for any fixed $C>3/\beta$ one obtains $2n+\lceil Cn/\log_2 n\rceil$ settings with failure $\exp[-\Omega(n^{1-2\beta})]$. The other sampling and repair errors are smaller on this scale; the confidence in \pref{pro:typicalsampler} is retained by taking $\beta=1/8$ and $C=25$.

\section{Deterministic construction of nearly optimal linear-setting protocols}\label{alg:sec:arbitrary}
A binary linear code of dimension $n$ specifies a list of stabilizer parity tests: its generator columns are the labels $x$, and the syndrome $w$ is encoded as the list of bits $w\cdot x$. With equal probabilities, the spectral gap of these parity tests is their code's relative minimum distance. Canonical completion can only increase the gap. The explicit $2\xi$-biased construction of Ta-Shma~\cite{TaShma} uses $\caO\left(n/\xi^{2+o(1)}\right)$ columns as $\xi\to0$, giving the $\caO_\xi(n)$ bound; the following systematic construction gives a simple numerical bound at gap $1/3$.

\subsection{Grouping jointly measurable stabilizers}

\begin{lemma}[Partition of a stabilizer basis]\label{alg:lem:groups}
For any integer $h\ge1$, a basis of the stabilizer of an $n$-qubit pure stabilizer state can be partitioned in polynomial time into $M_h(n)$ groups of at most $h$ jointly readable independent checks, where
\begin{equation}
 M_h(0)=0,\quad M_h(j)=1+M_h\left(j-\min\left\{h,\left\lceil\log_2\left(1+\frac j2\right)\right\rceil\right\}\right)\quad(j\ge1).
 \label{alg:eq:blocks}
\end{equation}
In particular $M_h(n)=n/h+\caO_h(1)$ for fixed $h$.
\end{lemma}
\begin{proof}[Proof of \lref{alg:lem:groups}]
On $j$ remaining sites, start with any product setting and compute a basis of its compatible subgroup by binary elimination. If the subgroup is trivial on a site, change its local axis to the unique active choice given by \eref{eq:refineaxis}, whose rank argument holds also at product sites. All old checks are preserved and an additional independent check is gained. Repeating until all sites are active gives a compatible subgroup of rank $k$. Rotate the subgroup's local axes to $Z$. A generator matrix for its support code has nonzero binary columns, one for each of the $j$ sites. If a column occurs on a set of at least three sites, the hyperplane of checks annihilating that column is trivial on those sites. Condition on the other sites in their specified bases. The resulting pure stabilizer on at least three sites has two independent compatible checks: in a graph-state representation, choose two nonadjacent vertices and their generators (use local complementation first if the graph is complete). These two checks lift with the fixed outside axes by the conditional-stabilizer correspondence. Their restrictions to the repeated-column sites are independent, whereas the hyperplane is trivial there. Together they form a compatible subgroup of rank at least $k+1$. After each enlargement compute the full compatible subgroup of the new word, fill any inactive sites by the same rank-increasing refinement, and rotate the new axes to $Z$. Repeat until every column is nonzero and occurs at most twice. It follows that $j\le2\left(2^k-1\right)$. At most $j$ enlargements are required.

Retain any $d\le\lceil\log_2(1+j/2)\rceil$ independent checks (in particular $d=\min\{h,\lceil\log_2(1+j/2)\rceil\}$ for the stated recursion), rotate their axes to $Z$, and choose $d$ pivot columns on which their generator matrix is invertible. Measuring $X$ at those pivots imposes $d$ independent commutation constraints on the stabilizer (the chosen checks have an invertible matrix of $Z$ labels there). The commuting subgroup is complementary to the chosen checks and has dimension $j-d$. Its restriction to the remaining sites is injective: a nonzero check supported on the pivots along $X$ would anticommute with some chosen check. The restricted subgroup is therefore the conditional stabilizer of dimension $j-d$. Any compatible group on the remaining sites lifts with $X$ on the pivots. Iteration gives the required partition and recurrence. All operations are binary elimination or conditional stabilizer calculations. For fixed $h$, every step removes $h$ sites once $j$ is sufficiently large, proving the asymptotic count.
\end{proof}

With $h=n$, the lemma gives a deterministic local cover with at most $M_n(n)=(1+o(1))n/\log_2 n$ settings. Indeed step sizes are at most $\log_2 n+\caO(1)$ and at least $\log_2 n-\caO(\log\log n)$ until the residual order falls below $n/(\log_2 n)^2$; the remaining steps are negligible. Equal weights give gap at least $1/M_n(n)$.

More generally, set $h=\lceil\log_2 n\rceil$ and $k=M_h(n)$. For an integer $1\le r\le k$, regard the padded group syndromes $w_i$ as symbols in $\FF_{2^h}$ and choose distinct elements $a_i$ in this field. The map $w\mapsto(\sum_i a_i^j w_i)_{j=0}^{r-1}$ is nonzero on any nonzero syndrome supported on at most $r$ groups by the Vandermonde determinant. Encode the resulting $rh$ bits with a binary linear code of relative distance at least $1/3$ from Ref.~\cite{TaShma} (take $\xi=1/6$), giving $\caO(rh)$ stabilizer parity tests. Mix their uniform distribution and the uniform distribution on the $k$ group tests with equal weights. Syndromes on at most $r$ groups are rejected with probability at least $1/6$; all others with probability greater than $r/(2k)$. Taking $r=\lceil2\nu k\rceil$ gives deterministic protocols with gap at least $\nu$, for $0<\nu\le1/6$, using $\caO(n/\log n+\nu n)$ settings. Since $2^h=\caO(n)$, the field can be constructed deterministically by testing degree-$h$ irreducible polynomials. In particular, $\caO(n/\log n)$ settings suffice for gap $\Omega(1/\log n)$.

\subsection{Proof of \pref{pro:prlgrouped}: explicit linear-setting protocols}\label{alg:sec:packed}

\begin{proposition}[Explicit $12n$-setting construction at gap $\nu=1/3$]\label{alg:thm:third}
For every graph $G$ of order $n\ge2$, a deterministic polynomial-time algorithm constructs a canonical protocol with at most $12n$ settings and gap at least $1/3$.
\end{proposition}

\begin{proof}[Proof of \pref{pro:prlgrouped} and \pref{alg:thm:third}]
The $\caO_\xi(n)$ bound follows from Ref.~\cite{TaShma}, as explained at the start of this section. For the numerical bound choose an inner binary code of length $\ell$, dimension $h$, and distance $d>\ell/3$, and put $k=M_h(n)$. Partition a stabilizer basis as in \lref{alg:lem:groups} and pad the group syndromes to $h$ bits. If $k\le2$, then $n\le3$ and the uniform stabilizer protocol suffices. The recurrence gives $hk\le n+\sum_{j=1}^{h-1}(h-j)\lceil2^j/j\rceil$, since a step removing $j<h$ sites occurs at most $\lceil2^j/j\rceil$ times. For $h=12$ the extra term is 1003.

\paragraph{Systematic encoding.} Suppose a curve over $\FF_{2^h}$ has $M$ designated rational points, a further point $P_\infty$, and genus at most $g_0$. Put $m=k+g_0-1$ and
\begin{equation}
 L=\max\left\{k,\left\lceil\frac{(4d-\ell)k+3d(g_0-1)}{3d-\ell}\right\rceil\right\}\le M.
\end{equation}
Algebraic-geometric codes encode symbols by evaluating functions on algebraic curves over finite fields. In the choices below $L>m$. Riemann--Roch gives at least $k$ independent functions with pole order at most $m$ only at $P_\infty$. Choose a $k$-dimensional subspace of these functions. Evaluation at $L$ designated points is injective, since a nonzero function in this space has at most $m$ zeros. Gaussian elimination selects $k$ independent evaluation coordinates as an information set, giving a systematic code of dimension $k$ and distance at least $L-m$. The systematic symbols are the padded group syndromes. Use their joint tests with weight $d$; at nonsystematic coordinates use the $\ell$ inner-code parity tests with unit weights. Each nonzero symbol gives rejection weight at least $d$, and each parity can be read as a stabilizer check. Canonical completion cannot reduce rejection. Thus
\begin{equation}
 \nu\ge\frac{d(L-m)}{dk+\ell(L-k)}\ge\frac13,\quad s\le k+\ell(L-k).
 \label{alg:eq:systematicgap}
\end{equation}

\paragraph{Code and curve choices.}
For $n\le3000$ use $[20,8,8]$, obtained from the extended binary Golay code by shortening four independent coordinates. Its generator can be specified by the shifts of the cyclic polynomial $x^{11}+x^9+x^7+x^6+x^5+x+1$, extending by even parity and setting the first four bits to zero before puncturing. The exact enumeration verifies the length, dimension and distance. In this field use the first admissible pair $(M,g_0)=(256,0),(1024,24),(4096,120)$. The latter two are the curves $y^t+y=x^{17}$ for $t=4,16$ over $\FF_{256}$. Each $x^{17}\in\FF_{16}$ has trace zero to $\FF_t$ from $\FF_{256}$, giving $t$ solutions. To justify the genus bound, at any place over infinity the equation forces $t\,v(y)=17\,v(x)$ for the normalized valuation $v$. Coprimality implies that the ramification index is divisible by $t$; as the extension degree is at most $t$, infinity is totally ramified and the pole orders of $x,y$ are $t,17$. The numerical semigroup generated by these two orders has $8(t-1)$ gaps. The Weierstrass gap count (by Riemann--Roch) therefore bounds the genus by this number. The affine curve is nonsingular because the derivative of its defining equation with respect to $y$ is one. The unique point at infinity and nonsingular affine curve identify the functions regular away from infinity with the affine coordinate ring. Its monomials $x^a y^b$, $a\ge0$, $0\le b<t$, of pole order at most $m$ form a one-point basis. For $n\le5$ uniform stabilizer tests suffice.

For $n>3000$ use the fixed $[74,12,32]$ binary code of Kohnert and Zwanzger~\cite{Code74}, with its minimum distance verified by enumerating the nonzero codewords. Use $(M,g_0)=(4096,0)$ if sufficient, otherwise $M=4032\times2^j$, $g_0=M/63$, with the smallest $j\ge0$ such that $1290M\ge63(54k-96)$. The threshold exceeds the first tower level when the rational curve is insufficient, hence $g_0<2(54k-96)/1290$, also true in the rational case. Therefore
\begin{equation}
 s<\frac{320861}{2365}k-\frac{702334}{2365}
 \le\frac{320861}{28380}(n+1003)-\frac{702334}{2365}<12n
 \label{alg:eq:systematiccount}
\end{equation}
for $n\ge16000$. For $2\le n<16000$ direct integer checks verify the availability of the curves, $m<L\le M$, and $s\le12n$.

In the tower over $\FF_{4096}$~\cite{tower,encoder}, let $Q=64$. Full level $e=1+\lceil j/6\rceil$ has $4032Q^{e-1}$ split points and genus $(Q^{\lfloor e/2\rfloor}-1)(Q^{\lceil e/2\rceil}-1)$. Take the fixed field of a subgroup of order $D=Q^{e-1}/2^j\le Q$ of the translations of the last tower variable by elements in the kernel of $a\mapsto a^Q+a$, or the full level if $D=1$. Riemann--Hurwitz gives genus at most $M/63$ and split points descend in orbits of size $D$. For an intermediate quotient compute the one-point space in the full tower with pole bound $Dm$ using the polynomial-time encoder of Ref.~\cite{encoder}, and impose equality of evaluations within each orbit. Because $DM>Dm$, evaluation is injective and these conditions impose invariance of the functions. Total ramification at infinity gives the descended pole bound $m$. All these operations and binary encoding have polynomial bit cost.
\end{proof}

\end{document}